\ifdefined\pdfoutput\pdfoutput=1\fi
\documentclass[10pt,twocolumn]{article}
\usepackage[utf8]{inputenc}
\usepackage[T1]{fontenc}
\usepackage{lmodern}
\usepackage[margin=0.85in]{geometry}
\usepackage{amsmath}
\usepackage{graphicx}
\usepackage{booktabs}
\usepackage{array}
\usepackage{microtype}
\DisableLigatures[-]{encoding = T1, family = tt*}  
\usepackage{xcolor}
\usepackage{caption}
\usepackage{tikz}
\usepackage{pgfplots}
\usepackage[hidelinks]{hyperref}
\usepackage{url}
\hypersetup{pdftitle={Hiding the MoE All-Reduce Behind the CPU Experts: Early Reduction for Multi-GPU Tensor-Parallel Hybrid Inference},pdfauthor={Siju Samuel}}
\pgfplotsset{compat=1.17}
\usetikzlibrary{arrows.meta,positioning,calc}

\definecolor{gpu}{HTML}{0068B5}
\definecolor{cpu}{HTML}{E96115}
\definecolor{host}{HTML}{808080}
\definecolor{ok}{HTML}{548235}

\newcommand{\us}{\,\textmu s}
\newcommand{\ms}{\,ms}
\newcommand{\code}[1]{\texttt{#1}}
\newcommand{\AblEarlyFifty}{70.8}
\newcommand{\AblEarlyZero}{46.1}

\newcommand{\AblJoinFifty}{69.0}
\newcommand{\AblJoinZero}{54.4}
\newcommand{\AblNoRedFifty}{73.2}
\newcommand{\AblNoRedZero}{53.8}
\newcommand{\AblPairedFifty}{91.4}
\newcommand{\AblPlainZero}{60.6}

\newcommand{\AblTodayFifty}{78.8}
\newcommand{\AblTodayZero}{48.0}
\newcommand{\AccEarly}{95.5}

\newcommand{\AccFourEarly}{95.0}
\newcommand{\AccFourGiar}{95.0}
\newcommand{\AccGiar}{96.0}

\newcommand{\AccJoin}{95.5}

\newcommand{\AccSAdapt}{95.5}
\newcommand{\AccSEarly}{95.5}
\newcommand{\AccSToday}{95.0}
\newcommand{\AltBcastGpuLongMax}{25.8}
\newcommand{\AltBcastGpuLongMin}{11.7}
\newcommand{\AltBcastSaveMax}{1.1}
\newcommand{\AltBcastSaveMin}{$-$1.8}

\newcommand{\AltCopyOneMax}{3.8}
\newcommand{\AltCopyOneMin}{3.0}
\newcommand{\AltCopySameSocketOne}{1.7}
\newcommand{\AltCopySameSocketSixteen}{13.0}
\newcommand{\AltCopySixteenMax}{30.6}
\newcommand{\AltCopySixteenMin}{23.7}

\newcommand{\AltFourSixteenHelpSave}{15.1}

\newcommand{\AltFourSixteenPullOverEarly}{23.2}
\newcommand{\AltFourSixteenPullSave}{17.9}

\newcommand{\AltNoAttnBcastSaveMax}{1.1}
\newcommand{\AltNoAttnBcastSaveMin}{$-$1.6}
\newcommand{\AltNoAttnPullOverEarlyOneMax}{3.0}
\newcommand{\AltNoAttnPullOverEarlyOneMin}{0.8}

\newcommand{\AltPullCopyWinsHelp}{0}
\newcommand{\AltPullOverEarlyOneMax}{2.6}
\newcommand{\AltPullOverEarlyOneMin}{1.4}

\newcommand{\AltSixSixteenHelpSave}{17.9}

\newcommand{\AltSixSixteenPullOverEarly}{35.5}
\newcommand{\AltSixSixteenPullSave}{20.5}

\newcommand{\AltTwoSixteenPullOverEarly}{8.5}

\newcommand{\ArBoundTokens}{1 and 4}
\newcommand{\ArEagerMax}{48}
\newcommand{\ArEagerMin}{20}
\newcommand{\ArGraphMax}{11}
\newcommand{\ArGraphMin}{8}
\newcommand{\BigClkKtDiffMax}{5}

\newcommand{\BigClkUncDiffMax}{16}
\newcommand{\BigCpuDiffMax}{22.5}

\newcommand{\BigEightEarlyRestPctRMed}{0.6}

\newcommand{\BigFourEarlyRestPctRMed}{1.3}

\newcommand{\BigOneArCostMed}{16.9}

\newcommand{\BigOneCpuSharePct}{63}

\newcommand{\BigOneEarlyMed}{3.2}

\newcommand{\BigOneEarlyPos}{6}
\newcommand{\BigOneEarlyPushUs}{1.5}

\newcommand{\BigOneEarlyRestMed}{18.1}

\newcommand{\BigOneEarlyRestPctRMed}{3.3}

\newcommand{\BigOnePxDiff}{$-$631}
\newcommand{\BigOneRecoverPairMax}{121}
\newcommand{\BigOneRecoverPairMed}{107}
\newcommand{\BigOneRecoverPairMin}{89}

\newcommand{\BigOneTodayCpu}{340}

\newcommand{\BigOneTodayMs}{50.97}

\newcommand{\BigPxLowEarly}{5}
\newcommand{\BigPxLowToday}{2}
\newcommand{\BigPxNEarly}{6}
\newcommand{\BigPxNToday}{6}

\newcommand{\BigSixteenEarlyPushUs}{34.3}

\newcommand{\BigSixteenEarlyRestPctRMed}{$-$0.2}

\newcommand{\BigTwoEarlyRestPctRMed}{2.1}

\newcommand{\CheckEarly}{57{,}600}
\newcommand{\CheckSecond}{153{,}600}
\newcommand{\CheckTotal}{460{,}800}

\newcommand{\CoAheadClaimed}{15}
\newcommand{\CoAheadNoAttnFour}{13}

\newcommand{\CoAheadNoAttnSixteen}{8}

\newcommand{\CoAheadWaits}{230{,}400}
\newcommand{\CoCheckDeliv}{921{,}600}
\newcommand{\CoCheckFinal}{460{,}800}
\newcommand{\CoCheckNoAttn}{460{,}800}
\newcommand{\CoCheckSixteen}{460{,}800}

\newcommand{\CoFenceOneLossMax}{4.0}

\newcommand{\CoFinalOneAbsMax}{1.1}

\newcommand{\CoFinalSleepAOneCores}{1.83}

\newcommand{\CoFourSerialSixteenLongLossMax}{5.9}
\newcommand{\CoFourSerialSixteenLongLossMin}{5.4}

\newcommand{\CoFourSerialSixteenMax}{4.8}
\newcommand{\CoFourSerialSixteenMin}{3.6}

\newcommand{\CoFourSleepASixteenLongMax}{15.0}
\newcommand{\CoFourSleepASixteenLongMin}{14.6}
\newcommand{\CoFourSleepASixteenMax}{12.9}
\newcommand{\CoFourSleepASixteenMin}{12.2}

\newcommand{\CoFourWrSixteen}{16.6}
\newcommand{\CoFourWrSixteenLong}{27.7}
\newcommand{\CoIdleJoin}{0.83}

\newcommand{\CoIdleOldSleepA}{1.35}

\newcommand{\CoIdleSleepA}{0.17}

\newcommand{\CoIdleToday}{0.12}

\newcommand{\CoLockOneLossMax}{5.3}

\newcommand{\CoNoAttnSpinASixteenMax}{22.7}
\newcommand{\CoNoAttnSpinASixteenMin}{17.4}
\newcommand{\CoNoAttnSpinOneSixteenMax}{22.5}
\newcommand{\CoNoAttnSpinOneSixteenMin}{17.4}
\newcommand{\CoParGapMax}{5.7}
\newcommand{\CoParGapMin}{1.3}
\newcommand{\CoPlAnchorLongMax}{0.9}
\newcommand{\CoPlAnchorMax}{0.5}
\newcommand{\CoPlSerialLongMax}{2.1}
\newcommand{\CoPlSerialMax}{1.0}
\newcommand{\CoPlTodayLongMax}{3.2}
\newcommand{\CoPlTodayMax}{0.2}
\newcommand{\CoRepMax}{12.5}
\newcommand{\CoRepMed}{0.12}
\newcommand{\CoRepPninety}{1.1}
\newcommand{\CoRpFourHelpWr}{8.2}
\newcommand{\CoRpFourHelpWrLong}{8.8}

\newcommand{\CoRpFourSerialLongLossMax}{15.5}
\newcommand{\CoRpFourSerialLongLossMin}{4.2}

\newcommand{\CoRpFourSleepALongMax}{15.1}
\newcommand{\CoRpFourSleepALongMin}{11.7}

\newcommand{\CoRpFourWr}{16.5}
\newcommand{\CoRpFourWrLong}{28.1}
\newcommand{\CoRpFourWrSleep}{7.0}
\newcommand{\CoRpFourWrSleepLong}{7.5}
\newcommand{\CoRpSixHelpWr}{8.2}
\newcommand{\CoRpSixHelpWrLong}{18.3}
\newcommand{\CoRpSixRuns}{8}
\newcommand{\CoRpSixSerialLongLossMax}{32.9}
\newcommand{\CoRpSixSerialLongLossMin}{25.9}

\newcommand{\CoRpSixSerialMax}{3.3}
\newcommand{\CoRpSixSerialMin}{1.6}
\newcommand{\CoRpSixSleepALongMax}{12.1}
\newcommand{\CoRpSixSleepALongMin}{5.0}
\newcommand{\CoRpSixSleepAMax}{18.1}
\newcommand{\CoRpSixSleepAMin}{17.3}

\newcommand{\CoRpSixWr}{25.0}
\newcommand{\CoRpSixWrLong}{54.9}
\newcommand{\CoRpSixWrSleep}{6.4}
\newcommand{\CoRpSixWrSleepLong}{15.0}
\newcommand{\CoSixJoinCores}{7.00}

\newcommand{\CoSixSerialSixteenLongLossMax}{14.5}
\newcommand{\CoSixSerialSixteenLongLossMin}{11.6}

\newcommand{\CoSixSerialSixteenMax}{2.6}
\newcommand{\CoSixSerialSixteenMin}{1.4}
\newcommand{\CoSixSleepACores}{2.11}
\newcommand{\CoSixSleepACoresLong}{1.76}
\newcommand{\CoSixSleepACoresSixteen}{2.17}

\newcommand{\CoSixSleepASixteenLongMax}{17.7}
\newcommand{\CoSixSleepASixteenLongMin}{16.8}
\newcommand{\CoSixSleepASixteenMax}{18.2}
\newcommand{\CoSixSleepASixteenMin}{16.4}
\newcommand{\CoSixSleepHelperLongPct}{15}
\newcommand{\CoSixSleepHelperNoCpuPct}{29}
\newcommand{\CoSixSleepHelperPct}{22}

\newcommand{\CoSixWrFour}{9.0}

\newcommand{\CoSixWrSixteen}{24.9}
\newcommand{\CoSixWrSixteenLong}{40.0}

\newcommand{\CoStSpinWrSixteenLong}{40.0}

\newcommand{\CoStTouchWrSixteenLong}{40.1}

\newcommand{\CoTwoWrSixteen}{8.2}
\newcommand{\CoTwoWrSixteenLong}{8.5}

\newcommand{\CoVqESerialFourMax}{10.7}
\newcommand{\CoVqESerialFourMin}{9.8}

\newcommand{\CoVqESerialSixteenMax}{6.8}
\newcommand{\CoVqESerialSixteenMin}{4.6}

\newcommand{\CoVqESleepASixteenLongMax}{15.0}
\newcommand{\CoVqESleepASixteenLongMin}{13.8}
\newcommand{\CoVqESleepASixteenMax}{15.2}
\newcommand{\CoVqESleepASixteenMin}{11.4}

\newcommand{\CoVqETodaySixteen}{180.7}
\newcommand{\CoVqEWrSixteen}{16.8}
\newcommand{\CoVqRepMax}{7.4}
\newcommand{\CoVqRepMed}{0.26}

\newcommand{\CoVqVSerialFourMax}{11.5}
\newcommand{\CoVqVSerialFourMin}{10.8}

\newcommand{\CoVqVSerialSixteenLossMax}{3.4}
\newcommand{\CoVqVSerialSixteenLossMin}{1.9}

\newcommand{\CoVqVSleepASixteenLongMax}{10.2}
\newcommand{\CoVqVSleepASixteenLongMin}{8.2}
\newcommand{\CoVqVSleepASixteenMax}{16.9}
\newcommand{\CoVqVSleepASixteenMin}{9.2}

\newcommand{\CoVqVSpinASixteenMax}{17.0}
\newcommand{\CoVqVSpinASixteenMin}{13.1}
\newcommand{\CoVqVTodaySixteen}{151.9}
\newcommand{\CoVqVWrSixteen}{26.8}
\newcommand{\CoVqWrSixteenLong}{26.7}
\newcommand{\CoWrLongRatioMax}{2.2}
\newcommand{\CrossBehindCpu}{200}
\newcommand{\CrossBehindUs}{4.9}
\newcommand{\CrossBehindWriteUs}{13.3}
\newcommand{\CrossEarlyGainMax}{8.8}
\newcommand{\CrossEarlyGainMin}{3.0}

\newcommand{\CrossGpuUs}{79}
\newcommand{\CrossJoinWriteUs}{8.8}
\newcommand{\CrossNormWriteMax}{8.6}
\newcommand{\CrossNormWriteMin}{8.2}

\newcommand{\CrossRuleErrMax}{4}

\newcommand{\DiagCrossDiffMax}{15}
\newcommand{\DiagCrossDiffMin}{14}
\newcommand{\DiagEarlyCpuMax}{879}
\newcommand{\DiagEarlyCpuMin}{871}
\newcommand{\DiagPciEarly}{0.6}
\newcommand{\DiagPciToday}{63}
\newcommand{\DiagRdMax}{433}
\newcommand{\DiagRdMin}{431}
\newcommand{\DiagTodayCpuMax}{908}
\newcommand{\DiagTodayCpuMin}{904}
\newcommand{\DiagWithinDiffMax}{11}
\newcommand{\DiagWithinDiffMin}{10}
\newcommand{\DraftNote}{}

\newcommand{\EAGiarRest}{6.12}

\newcommand{\EARounds}{8}

\newcommand{\EATpOneRest}{8.43}
\newcommand{\EATwoGpuPct}{12.7}
\newcommand{\EBEarlyMs}{14.21}
\newcommand{\EBEarlyPct}{2.2}

\newcommand{\EBEarlyRestUs}{8.4}
\newcommand{\EBGiarMs}{14.53}

\newcommand{\EBJoinRestUs}{8.6}

\newcommand{\EBRounds}{4}

\newcommand{\ECEarlyFourMs}{12.73}
\newcommand{\ECEarlyFourPct}{5.9}

\newcommand{\ECEarlyFourRestUs}{13.0}

\newcommand{\ECGiarFourMs}{13.52}

\newcommand{\ECRounds}{3}

\newcommand{\EDEStepEightMax}{1.9}

\newcommand{\EDEStepEightMin}{$-$1.2}

\newcommand{\EDEStepEightShorter}{9}
\newcommand{\EDEStepOneMax}{7.5}

\newcommand{\EDEStepOneMin}{1.6}
\newcommand{\EDEStepOneN}{11}

\newcommand{\EDEStepSixteenMax}{1.0}

\newcommand{\EDEStepSixteenMin}{$-$1.6}

\newcommand{\EDEStepSixteenShorter}{4}

\newcommand{\EDRounds}{2}

\newcommand{\EEEarlyHSixteenCards}{1.8}

\newcommand{\EFRestCtlEightMed}{1.0}

\newcommand{\EFRestCtlSixteenMed}{1.3}

\newcommand{\EGStepVecEightMax}{3.1}

\newcommand{\EGStepVecEightMin}{2.3}

\newcommand{\EGStepVecOneMax}{1.0}

\newcommand{\EGStepVecSixteenMax}{5.0}

\newcommand{\EGStepVecSixteenMin}{3.4}

\newcommand{\ERestEightMax}{11.7}
\newcommand{\ERestEightMin}{11.0}
\newcommand{\ESAaAbsMax}{3.7}
\newcommand{\ESAaAbsMed}{1.4}
\newcommand{\ESAaN}{36}
\newcommand{\ESAaRestAbsMax}{3.6}
\newcommand{\ESAaRestAbsMed}{0.35}
\newcommand{\ESAaRestAbsOverOne}{5}
\newcommand{\ESAaRestAbsSecond}{1.5}

\newcommand{\ESAdaptFallMax}{0.1}
\newcommand{\ESAdaptFallMin}{$-$0.5}

\newcommand{\ESAdaptFallRestMax}{$-$0.06}
\newcommand{\ESAdaptFallRestMin}{$-$0.26}
\newcommand{\ESClkKtDiffMax}{188}
\newcommand{\ESClkPxDiffMax}{45}
\newcommand{\ESClkUncDiffMax}{149}
\newcommand{\ESCpuSpreadBigMax}{23}
\newcommand{\ESCpuSpreadBigMin}{13}
\newcommand{\ESEightRestMax}{1.8}
\newcommand{\ESEightRestMin}{1.2}

\newcommand{\ESFourHighEightEarlyMed}{1.2}

\newcommand{\ESFourHighFourEarlyCpuShortMed}{4.9}

\newcommand{\ESFourHighFourEarlyMed}{4.2}

\newcommand{\ESFourHighOneEarlyMed}{2.8}

\newcommand{\ESFourHighOneEarlyRestMed}{10.8}

\newcommand{\ESFourHighOneEarlyRestPctRMed}{4.0}

\newcommand{\ESFourHighOneTodayCpu}{155}

\newcommand{\ESFourHighTwoEarlyCpuShortMed}{7.5}

\newcommand{\ESFourHighTwoEarlyMed}{6.7}

\newcommand{\ESFourLowFourEarlyRestPctRMed}{2.2}

\newcommand{\ESFourLowFourRecoverPairMed}{78}

\newcommand{\ESFourLowOneArCostMed}{12.3}

\newcommand{\ESFourLowOneEarlyCi}{2.3}

\newcommand{\ESFourLowOneEarlyMed}{4.4}

\newcommand{\ESFourLowOneEarlyPos}{6}
\newcommand{\ESFourLowOneEarlyPushUs}{1.1}

\newcommand{\ESFourLowOneEarlyRestMed}{12.0}

\newcommand{\ESFourLowOneEarlyRestPctRMed}{4.3}

\newcommand{\ESFourLowOneRecoverPairMax}{117}
\newcommand{\ESFourLowOneRecoverPairMed}{91}
\newcommand{\ESFourLowOneRecoverPairMin}{88}
\newcommand{\ESFourLowOneRecoverPairN}{3}

\newcommand{\ESFourLowOneTodayCpu}{174}

\newcommand{\ESFourLowOneTodayKtMhz}{3128}

\newcommand{\ESFourLowSixteenArCostMed}{18.1}

\newcommand{\ESFourLowSixteenEarlyCpuLongMed}{9.7}

\newcommand{\ESFourLowSixteenEarlyCpuShortPos}{2}

\newcommand{\ESFourLowSixteenEarlyMed}{$-$1.1}

\newcommand{\ESFourLowSixteenEarlyPushUs}{21.0}

\newcommand{\ESFourLowSixteenEarlyRestMed}{$-$2.0}

\newcommand{\ESFourLowSixteenEarlyRestPctRMed}{$-$0.2}

\newcommand{\ESFourLowSixteenRecoverPairMed}{$-$11}

\newcommand{\ESFourLowTwoEarlyRestPctRMed}{3.9}

\newcommand{\ESKtCorr}{$-$0.02}
\newcommand{\ESKtCorrN}{90}
\newcommand{\ESPipeBigMax}{2}

\newcommand{\ESPipeTwoMax}{17}
\newcommand{\ESPxCorr}{$-$0.09}
\newcommand{\ESPxCorrN}{90}
\newcommand{\ESRepeatText}{four launches}

\newcommand{\ESTwoEightEarlyMed}{1.2}

\newcommand{\ESTwoOneEarlyMed}{3.0}

\newcommand{\EXAaAbsMax}{2.3}
\newcommand{\EXAaAbsMed}{0.5}
\newcommand{\EXAaN}{36}
\newcommand{\EXAaRestAbsMax}{1.7}
\newcommand{\EXAaRestAbsMed}{0.23}
\newcommand{\EXAaRestAbsOverOne}{4}

\newcommand{\EXAdaptCpuLongMax}{3.6}
\newcommand{\EXAdaptCpuLongMin}{1.5}

\newcommand{\EXAdaptFallMax}{$-$0.2}
\newcommand{\EXAdaptFallMin}{$-$0.6}

\newcommand{\EXAdaptFallRestMax}{$-$0.04}
\newcommand{\EXAdaptFallRestMin}{$-$0.10}
\newcommand{\EXClkKtDiffMax}{40}
\newcommand{\EXClkPxDiffMax}{599}
\newcommand{\EXClkUncDiffMax}{16}
\newcommand{\EXCpuSpreadBigMax}{9}
\newcommand{\EXCpuSpreadBigMin}{3}
\newcommand{\EXEightRestMax}{3.2}
\newcommand{\EXEightRestMin}{1.7}

\newcommand{\EXFourHighEightEarlyMed}{3.1}

\newcommand{\EXFourHighFourEarlyMed}{4.3}

\newcommand{\EXFourHighOneEarlyMed}{2.2}

\newcommand{\EXFourHighOneEarlyRestMed}{3.0}

\newcommand{\EXFourHighOneTodayCpu}{61}

\newcommand{\EXFourHighTwoEarlyMed}{6.0}

\newcommand{\EXFourLowFourEarlyCpuShortMed}{4.6}

\newcommand{\EXFourLowFourEarlyCpuShortPos}{5}

\newcommand{\EXFourLowFourEarlyRestPctRMed}{3.0}

\newcommand{\EXFourLowFourRecoverPairMed}{86}

\newcommand{\EXFourLowOneArCostMed}{15.1}

\newcommand{\EXFourLowOneEarlyCi}{0.9}

\newcommand{\EXFourLowOneEarlyMed}{5.5}

\newcommand{\EXFourLowOneEarlyPos}{6}
\newcommand{\EXFourLowOneEarlyPushUs}{0.8}

\newcommand{\EXFourLowOneEarlyRestMed}{14.1}

\newcommand{\EXFourLowOneEarlyRestPctRMed}{5.9}

\newcommand{\EXFourLowOneRecoverPairMax}{106}
\newcommand{\EXFourLowOneRecoverPairMed}{98}
\newcommand{\EXFourLowOneRecoverPairMin}{93}

\newcommand{\EXFourLowOneTodayCpu}{132}

\newcommand{\EXFourLowOneTodayKtMhz}{2964}

\newcommand{\EXFourLowSixteenArCostMed}{20.7}

\newcommand{\EXFourLowSixteenEarlyCpuShortMax}{31.3}

\newcommand{\EXFourLowSixteenEarlyCpuShortMin}{21.7}

\newcommand{\EXFourLowSixteenEarlyMed}{2.8}

\newcommand{\EXFourLowSixteenEarlyPushUs}{20.2}

\newcommand{\EXFourLowSixteenEarlyRestMed}{1.9}

\newcommand{\EXFourLowSixteenEarlyRestPctRMed}{0.2}

\newcommand{\EXFourLowSixteenRecoverPairMed}{11}

\newcommand{\EXFourLowTwoEarlyRestPctRMed}{4.6}

\newcommand{\EXKtCorr}{$-$0.06}
\newcommand{\EXKtCorrN}{90}
\newcommand{\EXPipeBigMax}{14}
\newcommand{\EXPipeBigN}{9}
\newcommand{\EXPipeBigSmallN}{5}
\newcommand{\EXPipeTwoMax}{32}
\newcommand{\EXPxCorr}{$-$0.06}
\newcommand{\EXPxCorrN}{90}
\newcommand{\EXRepeatText}{no launch}

\newcommand{\EXTwoEightEarlyMed}{1.6}

\newcommand{\EXTwoFourEarlyCpuShortMed}{5.9}

\newcommand{\EXTwoFourEarlyCpuShortPos}{6}

\newcommand{\EXTwoOneEarlyMed}{4.5}

\newcommand{\EagerCclFastMax}{6.8}
\newcommand{\EagerCclFastMin}{2.0}
\newcommand{\EagerCclFastN}{12}
\newcommand{\EagerCclPrefillMs}{0.5}
\newcommand{\EagerCclSlowMax}{9.9}
\newcommand{\EagerCclSlowMin}{1.8}
\newcommand{\EagerCclSlowN}{6}

\newcommand{\EagerEarlyZero}{85.0}
\newcommand{\EagerTodayZero}{45.4}
\newcommand{\EagerWinMax}{23}
\newcommand{\EagerWinMin}{4}

\newcommand{\EarlyArPctMax}{23}
\newcommand{\EarlyArUsMax}{7.1}
\newcommand{\EarlyArUsMin}{2.8}
\newcommand{\EarlyCpuUsMax}{8.7}
\newcommand{\EarlyCpuUsMin}{6.2}
\newcommand{\EarlyGapMax}{3.5}
\newcommand{\EarlyGpuTdErrMax}{1.2}
\newcommand{\EarlyGpuUsMax}{4.0}
\newcommand{\EarlyGpuUsMin}{0.4}
\newcommand{\EarlyGpuWinMax}{2.8}
\newcommand{\EarlyGpuWinMin}{0.4}
\newcommand{\EarlyJoinGapMax}{0.7}
\newcommand{\EarlyWinMax}{15}
\newcommand{\EarlyWinMin}{5}

\newcommand{\GRepMax}{4.2}
\newcommand{\GRepMed}{0.07}
\newcommand{\GRepPninety}{0.8}
\newcommand{\GiArOverGiUs}{8--12}

\newcommand{\HFourHostMs}{30.1}

\newcommand{\HFourHostTwoMs}{23.8}

\newcommand{\HFourTodayMs}{13.1}

\newcommand{\HRatioMax}{1.27}
\newcommand{\HRatioMin}{1.03}

\newcommand{\HTwoHostMs}{34.2}

\newcommand{\HTwoHostTwoMs}{22.7}

\newcommand{\HTwoTodayMs}{14.4}

\newcommand{\JoinOverEarlyMax}{47}
\newcommand{\LoseMax}{34}

\newcommand{\ModelAllErrMax}{1.9}
\newcommand{\ModelCpuErrMax}{1.3}
\newcommand{\ModelGpuErrMax}{0.1}
\newcommand{\NoWorkEarly}{23.3}
\newcommand{\NoWorkHand}{22.1}
\newcommand{\NoWorkToday}{30.4}
\newcommand{\NtCopyUs}{2.1}

\newcommand{\NumCfg}{18}
\newcommand{\NumEarlyCpu}{10}
\newcommand{\NumJoinHidden}{6}
\newcommand{\PlainCopyUs}{9.1}

\newcommand{\PxOneMax}{2975}
\newcommand{\PxOneMin}{1749}
\newcommand{\RepAdaptEarlyGapMax}{0.2}
\newcommand{\RepClkKtDiffMax}{10}

\newcommand{\RepClkUncDiffMax}{9}
\newcommand{\RepCpuDiffMax}{4.2}

\newcommand{\RepEarlyCpuDiffAbsMax}{2.1}

\newcommand{\RepEightAdaptMed}{0.7}

\newcommand{\RepEightEarlyMed}{0.7}

\newcommand{\RepEightEarlyRestPctRMed}{0.7}

\newcommand{\RepEightRecoverPairWholeMed}{53}

\newcommand{\RepFourAdaptMed}{1.6}

\newcommand{\RepFourEarlyMed}{1.5}

\newcommand{\RepFourEarlyRestPctRMed}{1.5}

\newcommand{\RepFourRecoverPairWholeMed}{72}

\newcommand{\RepGpuExperts}{40}

\newcommand{\RepOneAdaptMed}{3.8}

\newcommand{\RepOneArCostWholeMed}{19.0}

\newcommand{\RepOneArSharePctWhole}{3.8}
\newcommand{\RepOneCpuSharePct}{58}
\newcommand{\RepOneCpuVsBig}{14}

\newcommand{\RepOneEarlyCpuAbsMax}{3.5}

\newcommand{\RepOneEarlyMax}{3.7}

\newcommand{\RepOneEarlyMed}{3.6}
\newcommand{\RepOneEarlyMin}{3.4}

\newcommand{\RepOneEarlyPushUs}{1.5}

\newcommand{\RepOneEarlyUsMed}{17.9}

\newcommand{\RepOnePxDiff}{$-$331}

\newcommand{\RepOneRecoverPairWholeMax}{104}
\newcommand{\RepOneRecoverPairWholeMed}{92}
\newcommand{\RepOneRecoverPairWholeMin}{83}

\newcommand{\RepOneTodayCpu}{291}

\newcommand{\RepOneTodayMs}{47.23}

\newcommand{\RepOneUnrecRestUs}{1.6}

\newcommand{\RepPrevOneEarlyMed}{3.7}

\newcommand{\RepPrevOneRecoverMed}{92}
\newcommand{\RepPrevRounds}{4}
\newcommand{\RepPxLowEarly}{3}
\newcommand{\RepPxLowToday}{2}
\newcommand{\RepPxNEarly}{4}
\newcommand{\RepPxNToday}{4}

\newcommand{\RepSixteenAdaptCpuShort}{4.2}

\newcommand{\RepSixteenAdaptMed}{0.1}

\newcommand{\RepSixteenAdaptRestPctRMed}{0.0}

\newcommand{\RepSixteenEarlyMed}{$-$0.1}

\newcommand{\RepSixteenEarlyPushUs}{34.9}

\newcommand{\RepSixteenEarlyRestPctRMed}{$-$0.2}

\newcommand{\RepSixteenRecoverPairWholeMed}{$-$14}

\newcommand{\RepSixteenUnrecRestUs}{31.1}

\newcommand{\RepSmokeQMs}{14.50}
\newcommand{\RepSmokeSMs}{14.42}

\newcommand{\RepTwoAdaptMed}{2.4}

\newcommand{\RepTwoEarlyMed}{2.5}

\newcommand{\RepTwoEarlyPushUs}{2.7}

\newcommand{\RepTwoEarlyRestPctRMed}{2.7}

\newcommand{\RepTwoRecoverPairWholeMed}{77}

\newcommand{\RepeatMaxPct}{2}
\newcommand{\RepeatPairedPct}{5}
\newcommand{\RestMeanCells}{30}
\newcommand{\RestMeanDiffMax}{0.28}
\newcommand{\RestMeanDiffOneMax}{0.21}

\newcommand{\SAllTwoEarlyMax}{6.7}
\newcommand{\SAllTwoEarlyMin}{2.1}

\newcommand{\SEightEightAdaptRestMed}{1.2}

\newcommand{\SEightEightEarlyRestMed}{1.3}

\newcommand{\SEightSixteenAdaptRestMed}{$-$0.2}

\newcommand{\SEightSixteenEarlyRestMed}{$-$0.2}

\newcommand{\ScBreakEven}{6.4}
\newcommand{\ScBreakEvenNext}{seven}
\newcommand{\ScCheckTotal}{2{,}304{,}000}

\newcommand{\ScJoinLossMax}{88}

\newcommand{\ScModelErr}{2.1}
\newcommand{\ScModelErrFixed}{3.7}
\newcommand{\ScModelErrFixedN}{1}
\newcommand{\ScModelErrFixedSave}{16.2}
\newcommand{\ScModelErrRelMed}{10}
\newcommand{\ScNumCfg}{72}

\newcommand{\ScRepMed}{0.06}
\newcommand{\ScRepPninety}{0.5}

\newcommand{\ScSaveFourOneMax}{11.8}
\newcommand{\ScSaveFourOneMin}{10.5}

\newcommand{\ScSaveSixOneMax}{15.1}
\newcommand{\ScSaveSixOneMin}{13.6}
\newcommand{\ScSaveSixSixteenMax}{2.4}
\newcommand{\ScSaveSixSixteenMin}{1.9}

\newcommand{\ScSaveTwoOneMax}{7.9}
\newcommand{\ScSaveTwoOneMin}{7.4}
\newcommand{\ScSaveTwoSixteenMax}{8.8}
\newcommand{\ScSaveTwoSixteenMin}{7.8}
\newcommand{\ScStrongEarlyFour}{111.5}
\newcommand{\ScStrongEarlySix}{112.2}

\newcommand{\ScStrongEarlyTwo}{110.8}

\newcommand{\ScStrongTodayFour}{122.6}
\newcommand{\ScStrongTodaySix}{126.4}

\newcommand{\ScStrongTodayTwo}{118.7}

\newcommand{\ScTaFourOne}{12.6}

\newcommand{\ScTaSixOne}{17.6}
\newcommand{\ScTaSixSixteen}{21.4}

\newcommand{\ScTaTwoOne}{8.2}
\newcommand{\ScTaTwoSixteen}{11.1}

\newcommand{\ScToSixSixteen}{25.8}

\newcommand{\ScTrSixSixteen}{117}

\newcommand{\ScTwFour}{1.6}
\newcommand{\ScTwOne}{0.4}
\newcommand{\ScTwSixteen}{4.2}

\newcommand{\SepCoreGiUs}{78.2}
\newcommand{\SepCoreJoinUs}{68.8}
\newcommand{\SharedCoreCpuUs}{7.3}
\newcommand{\SharedCoreGiUs}{82.3}
\newcommand{\SharedCoreJoinUs}{81.0}
\newcommand{\StandFour}{5.8}
\newcommand{\StandOne}{1.5}
\newcommand{\StandSixteen}{23.1}
\newcommand{\TaFour}{10}

\newcommand{\TaOne}{8}
\newcommand{\TaSixteen}{11}

\newcommand{\ThrCrossLong}{11}
\newcommand{\ThrSaveFour}{10.1}
\newcommand{\ThrSaveSixteen}{3.9}
\newcommand{\ThrSaveSixteenLong}{$-$7.7}
\newcommand{\ToFour}{4.2}
\newcommand{\ToMarginMin}{6.9}
\newcommand{\ToOne}{1.7}
\newcommand{\ToSixteen}{9.1}

\newcommand{\TrFour}{25}
\newcommand{\TrMinusTaFour}{15}
\newcommand{\TrMinusTaOne}{3}
\newcommand{\TrMinusTaSixteen}{56}
\newcommand{\TrOne}{11}
\newcommand{\TrSixteen}{67}

\newcommand{\VAccAdapt}{95.2}

\newcommand{\VAccEarly}{95.8}

\newcommand{\VAccSe}{1.6}
\newcommand{\VAccToday}{94.8}

\newcommand{\VGsmTputAdaptDiffMax}{1.8}

\newcommand{\VGsmTputAdaptDiffMin}{$-$1.9}

\newcommand{\VGsmTputEarlyDiffMax}{0.9}

\newcommand{\VGsmTputEarlyDiffMin}{$-$1.3}

\newcommand{\VLowInflight}{2}

\newcommand{\VLowItlAdaptDiffMed}{5.3}

\newcommand{\VLowItlEarlyDiffMax}{6.4}
\newcommand{\VLowItlEarlyDiffMed}{5.3}
\newcommand{\VLowItlEarlyDiffMin}{4.5}

\newcommand{\VLowItlPEarlyDiffMax}{$-$1.3}

\newcommand{\VLowItlPEarlyDiffMin}{$-$17.6}

\newcommand{\VLowItlPEarlyLongerMed}{3.8}

\newcommand{\VLowItlPToday}{240}

\newcommand{\VLowTpotAdaptDiffMed}{2.9}

\newcommand{\VLowTpotEarlyDiffMax}{4.4}
\newcommand{\VLowTpotEarlyDiffMed}{3.4}
\newcommand{\VLowTpotEarlyDiffMin}{3.2}

\newcommand{\VLowTtftEarlyDiffMax}{3.6}

\newcommand{\VLowTtftEarlyDiffMin}{$-$4.4}

\newcommand{\VLowTtftToday}{616}
\newcommand{\VMidInflight}{13}

\newcommand{\VMidItlEarlyDiffMax}{4.0}
\newcommand{\VMidItlEarlyDiffMed}{2.7}
\newcommand{\VMidItlEarlyDiffMin}{$-$0.5}

\newcommand{\VMidItlPEarlyDiffMax}{2.8}

\newcommand{\VMidItlPEarlyDiffMin}{$-$5.5}

\newcommand{\VMidTpotEarlyDiffMax}{5.2}

\newcommand{\VMidTpotEarlyDiffMin}{$-$8.0}

\newcommand{\VMidTtftEarlyDiffMax}{4.6}

\newcommand{\VMidTtftEarlyDiffMin}{$-$36.7}

\newcommand{\VMidTtftToday}{203}

\newcommand{\VRoundsWord}{three}
\newcommand{\VcCheck}{76,800}
\newcommand{\VcEarlySaveEMax}{8.2}
\newcommand{\VcEarlySaveEMin}{7.2}
\newcommand{\VcEarlySaveVMax}{4.3}
\newcommand{\VcEarlySaveVMin}{3.0}
\newcommand{\VcEarlySixteenE}{148.6}
\newcommand{\VcEarlySixteenV}{123.9}
\newcommand{\VcHandFourE}{14.3}
\newcommand{\VcHandFourV}{6.8}
\newcommand{\VcHandOneE}{7.2}
\newcommand{\VcHandOneV}{5.4}
\newcommand{\VcHandSixteenE}{43.4}
\newcommand{\VcHandSixteenV}{13.0}
\newcommand{\VcRepMax}{2.4}
\newcommand{\VcRepMed}{0.14}
\newcommand{\VcSixteenGainMax}{29}
\newcommand{\VcSixteenGainMin}{24}
\newcommand{\VcTodaySixteenE}{156.8}
\newcommand{\VcTodaySixteenV}{128.2}
\newcommand{\VcWrSixteenE}{8.2}
\newcommand{\VcWrSixteenVMax}{16.1}
\newcommand{\VcWrSixteenVMin}{13.1}

\newcommand{\VdRepMax}{0.4}
\newcommand{\VdRepMed}{0.09}
\newcommand{\VdSaveAMax}{8.4}
\newcommand{\VdSaveAMin}{7.5}
\newcommand{\VdSaveDMax}{3.8}
\newcommand{\VdSaveDMin}{3.0}
\newcommand{\VdSaveEMax}{8.2}
\newcommand{\VdSaveEMin}{7.2}
\newcommand{\VdSaveVMax}{4.3}
\newcommand{\VdSaveVMin}{3.2}
\newcommand{\VdTodayA}{156.6}
\newcommand{\VdTodayD}{127.0}
\newcommand{\VdTodayE}{156.4}
\newcommand{\VdTodayV}{127.4}
\newcommand{\VdWrA}{8.2}
\newcommand{\VdWrD}{13.3}
\newcommand{\VdWrE}{8.2}
\newcommand{\VdWrV}{13.2}

\newcommand{\XEightEightAdaptRestMed}{1.8}

\newcommand{\XEightEightEarlyRestMed}{1.8}

\newcommand{\XEightRoundsWord}{three}

\newcommand{\XEightSixteenAdaptRestMed}{$-$0.1}

\newcommand{\XEightSixteenEarlyRestMed}{0.2}

\title{Hiding the MoE All-Reduce Behind the CPU Experts:\\ Early Reduction for Multi-GPU Tensor-Parallel Hybrid
Inference}
\author{Siju Samuel\\ Intel Corporation\\ \texttt{siju.samuel@intel.com}}
\date{December 2026\DraftNote}

\begin{document}
\raggedbottom
\maketitle

\begin{abstract}
Hybrid CPU--GPU inference serves a Mixture-of-Experts (MoE) model too large for GPU memory by computing
some experts on the host CPU.
With tensor parallelism, one GPU adds the CPU experts' output to its partial before the all-reduce of the partials,
so the all-reduce waits for the CPU, the slowest party in small-batch decode; no hybrid system we know of takes it
off that path without changing the layer's function.
We all-reduce the GPU partials first, while the CPU experts run, and let the host write the CPU output and a
completion word into each GPU's memory, where each GPU waits for and adds it; the decode step still records into one
device graph, and an adaptive switch keeps today's order for large batches.
In SGLang on four Intel Arc Pro B60 GPUs, decoding with Qwen3-235B-A22B in FP8 with 40 of each layer's 128 experts
on the GPUs and recorded expert choices replayed so that every arm does the same expert work at every batch size,
early reduction shortens the time per output token at batch size 1 by \RepOneEarlyMed\% in four balanced rounds,
recovering \RepOneRecoverPairWholeMed\% of the MoE all-reduce's cost, and the decode step with 2 and 4 requests by
\RepTwoEarlyMed{} and \RepFourEarlyMed\%; with 24 GPU experts and the model's own routing it shortens the token by
\BigOneEarlyMed\%.
For Qwen3-30B-A3B with 24 of 128 experts on four GPUs (an emulated split) on two Xeon hosts, it saves
\ESFourLowOneEarlyRestPctRMed\% and \EXFourLowOneEarlyRestPctRMed\% of the token outside the CPU expert step.
In a microbenchmark on two to six GPUs it saves \ScSaveTwoOneMin--\ScSaveSixOneMax\us{} per MoE layer for one token,
while a broadcast of the CPU output between the GPUs saves nothing.
Serving at 0.5 requests per second, early reduction shortens the median inter-token latency by
\VLowItlEarlyDiffMed\% (\VLowItlEarlyDiffMin--\VLowItlEarlyDiffMax\% over three rounds), while its 99th percentile
was longer in each (by a median of
\VLowItlPEarlyLongerMed\%) for a reason we have not found; GSM8K scores are unchanged within the resolution of three runs.
\end{abstract}

\section{Introduction}
\label{sec:intro}

A Mixture-of-Experts (MoE) model activates a few experts per token but needs all of them resident.
Hybrid CPU--GPU inference~\cite{fiddler,ktransformers,hybrimoe,daop} keeps attention, the router and some experts
on the GPU and computes the rest on the host CPU, which has the memory and, on recent Xeons, AMX matrix units.
Every MoE layer then contains a CPU hand-off.
Moving that hand-off into GPU kernels removes host callbacks from the decode step and lets it record into one
device graph~\cite{ostinato,gioffload}; on one Intel Arc Pro B60 with Qwen3-30B-A3B~\cite{qwen3} the CPU expert
step becomes the critical path~\cite{gioffload}.

More GPUs help such a deployment through memory and through speed: with tensor parallelism (TP)~\cite{megatron}
each of $R$ GPUs holds and computes $1/R$ of the attention and of the GPU experts, which frees room for the key--value
cache or for more experts and shortens every layer's GPU work (in our first session, TP on two GPUs cut the time per
token outside the CPU expert step from \EATpOneRest{} to \EAGiarRest\ms; Appendix~\ref{app:earlier}), where a split
of the layers across GPUs~\cite{llamacpp,ostinato} keeps one GPU's time per layer.
But each TP layer ends with an all-reduce of the ranks' partial outputs, twice per transformer layer.
In SGLang's hybrid MoE layer, as in AdaOffload's~\cite{adaoffload}, one rank adds the CPU experts' output to its
partial before the MoE all-reduce, so the all-reduce starts only after the CPU has returned and sits on the critical
path behind the slowest party of the layer.
For Qwen3-235B-A22B in FP8 on four GPUs that hold 40 of each layer's 128 experts, with the routing held fixed across
the arms, it costs \RepOneArCostWholeMed\us{} per MoE layer at batch size 1, \RepOneArSharePctWhole\% of the time per
token (Section~\ref{sec:e2e}); this cost, with today's read of the CPU output from host memory, bounds what any
reordering of the sum can save.
No hybrid system we know of takes it off that path without changing the layer's function
(Table~\ref{tab:related}): systems on one GPU have no reduction across GPUs, TP systems add the CPU's term first,
Alcor~\cite{alcor}, concurrent with this work, adds it after the collective in expert-parallel serving, where each CPU
result is needed on one GPU only, and KTransformers' expert deferral~\cite{ktransformers} adds some CPU experts'
outputs in the next layer, which changes the function (it was off in all our runs).
Overlap of collectives with computation~\cite{t3,flux,coconet} overlaps them with GPU work, but here the GPUs are idle,
waiting for the CPU.
Two micro-batches, one's GPU work and all-reduce overlapping the other's CPU
step~\cite{nanoflow,sglangsrc,deepseekv3,domino,klotski}, need at least two requests and pay every hand-off and CPU
step twice; where the CPU dominates they would hide the all-reduce too (Appendix~\ref{app:e2edet}), so early reduction's
case is batch size 1, which a pipeline cannot split; at 2 requests an ideal pipeline would save more
(Appendix~\ref{app:e2edet}).

The layer's output is a sum of $R+1$ terms: the GPUs' partials and the CPU's output.
Addition does not prescribe an order, and only the CPU's term arrives late.
We therefore reduce the GPU terms first, while the CPU experts run, and add the CPU's term last, on every GPU; the
host writes the CPU output into each GPU's memory, followed by a completion word that each GPU waits on in its own
memory.
We call this \emph{early reduction}.
The reordering itself is the obvious one: partial collectives reduce the terms that have arrived~\cite{eagersgd},
and Alcor adds the CPU's term after the collective where it is needed on one GPU.
What TP adds, and what this paper builds and measures, is the delivery: one host thread must place a term that
appears late in host memory into the memory of every GPU, each owned by another process, while every rank's decode
step stays one recorded device graph with no host callbacks, and the cost of those writes must stay below the
all-reduce it hides as GPUs and tokens are added.
When the CPU step is the longer branch, the all-reduce leaves the critical path; when it is not, the layer saves only
the time that today's add spends reading the CPU output from host memory.
We also built the obvious alternative, \emph{host reduction}, in which a host thread sums the GPUs' partials while the
experts run: it hides the reduction as well when the CPU step is long, but is slower than the GPUs' all-reduce when the
GPU work is the longer branch, as earlier work on CPU reductions found~\cite{thunderep}.

More GPUs change both sides of the trade: the all-reduce for one token grows from \ScTaTwoOne{} to \ScTaSixOne\us{}
from two to six GPUs on our host, but one core writing the CPU output into every GPU in turn takes \ScTwSixteen\us{}
per GPU for 16 tokens, which with six GPUs absorbs most of the saving.
Helper threads that claim GPUs one at a time and sleep until the CPU step is about to end share the writes and, in
the microbenchmark, bring back the saving for a fraction of a core each; and since the saving is bounded while the
writes grow with the tokens, an adaptive switch takes early reduction for small batches and today's order above a
token threshold.

\paragraph{Contributions.}
\begingroup\csname @beginparpenalty\endcsname=10000
\begin{itemize}\itemsep 1pt
\item Early reduction for tensor-parallel hybrid MoE layers (Sections~\ref{sec:design} and~\ref{sec:impl}): the GPU
      partials are all-reduced during the CPU step, and one host thread writes the CPU experts' output and a
      completion word into every rank's GPU memory, which every GPU waits for and adds, while the decode step still
      records into one device graph; an adaptive switch keeps today's order above a token threshold.
\item An end-to-end evaluation in SGLang~\cite{sglang,sglangsrc} with kt-kernel's CPU experts~\cite{ktsrc} on two
      dual-socket Xeon hosts with up to four Arc Pro B60 GPUs, in balanced rounds against today's order with tuned
      copies (Section~\ref{sec:e2e}): Qwen3-235B-A22B in FP8, which needs the CPU, with recorded expert choices
      replayed in every arm, where early reduction shortened the token at batch size 1 by \RepOneEarlyMed\% and
      recovered \RepOneRecoverPairWholeMed\% of the MoE all-reduce's cost; Qwen3-30B-A3B on two and four GPUs on both
      hosts; and serving and GSM8K.
\item An analysis of where the saving comes from and where it ends (Sections~\ref{sec:model}--\ref{sec:scale}): a
      critical-path model whose terms, measured in the same sessions, account for the measured saving within
      \ScModelErrFixed\us{} per layer on two to six GPUs and, end to end, for the part of the all-reduce early
      reduction does not recover at every batch size; the host's writes, which grow with the tokens and the GPUs,
      and the helpers that share them; and the two simpler deliveries, a broadcast between the GPUs, which saves
      nothing, and a pull by every GPU, estimated slower here than the better of the host's two deliveries.
\end{itemize}
\endgroup

\section{Background}
\label{sec:background}

\begin{table}[t]\centering\footnotesize\setlength{\tabcolsep}{3pt}
\caption{Where the CPU's term joins the sum over GPUs in hybrid CPU--GPU systems (all but PowerInfer serve MoE models).}
\label{tab:related}
\begin{tabular}{@{}>{\raggedright\arraybackslash}p{0.30\columnwidth}>{\raggedright\arraybackslash}p{0.22\columnwidth}>{\raggedright\arraybackslash}p{0.42\columnwidth}@{}}
\toprule
System & GPUs split by & CPU term added \\
\midrule
Fiddler, HybriMoE, PowerInfer & -- (one GPU) & on that GPU; no sum over GPUs \\
Ostinato, llama.cpp (layer split) & layers & on the layer's GPU; no sum over GPUs \\
SGLang with KTransformers (today) & TP & on rank 0, before the all-reduce \\
SGLang with KTransformers' expert deferral & TP & some experts' outputs on rank 0 in the next layer (changes the function) \\
AdaOffload & TP over GPUs and NUMA nodes & on a GPU per node, before the all-reduce \\
Alcor & EP & on the GPU, after the EP combine \\
This work & TP & on every GPU, after the all-reduce \\
\bottomrule
\end{tabular}
\end{table}

\paragraph{Hybrid MoE layer.}
For $T$ tokens with hidden size $H$ the router picks $k$ experts per token.
With the first $N$ of $E$ experts resident on the GPU, the layer output is
$y=\sum_{j:\,e_j<N} w_j f_{e_j}(x)+\sum_{j:\,e_j\ge N} w_j f_{e_j}(x)$, the first sum on the GPU and the
second on the CPU.
For Qwen3-30B-A3B ($E=128$, $k=8$, $H=2048$) the CPU receives $2TH$ bytes and returns $2TH$ bytes, 4\,KB per token each way in BF16.

\paragraph{GPU-initiated hand-off.}
In the GPU-initiated form~\cite{ostinato,gioffload}, a dispatch kernel copies $x$, the expert ids and the
routing weights to host memory and publishes a request sequence number.
A host proxy thread polls for it, runs the CPU experts and writes their output to host memory.
On Intel GPUs it then writes a completion word into device memory that is mapped into the host through the PCIe
BAR; a kernel polls that word with acquire loads and then adds the CPU output to the GPU experts'
output~\cite{gioffload}.
All GPU-side steps are kernels on one in-order queue, so the decode step records into one XPU graph.

\paragraph{Tensor parallelism.}
With TP over $R$ GPUs, each GPU expert's two projections are split by columns and rows, and each rank computes a
partial $p_r$ of the GPU sum; the layer output is $y=\sum_r p_r+c$, with $c$ the CPU experts' output.
In SGLang's integration only TP rank 0 owns the CPU experts and their hand-off: it adds $c$ to $p_0$, and an
all-reduce over the ranks then forms $y$ on every rank.
For 1 to 16 tokens the all-reduce moves 4--64\,KB per GPU (8--128\,KB for Qwen3-235B-A22B), so its cost is latency, not bandwidth, and that latency
grows with the number of GPUs.

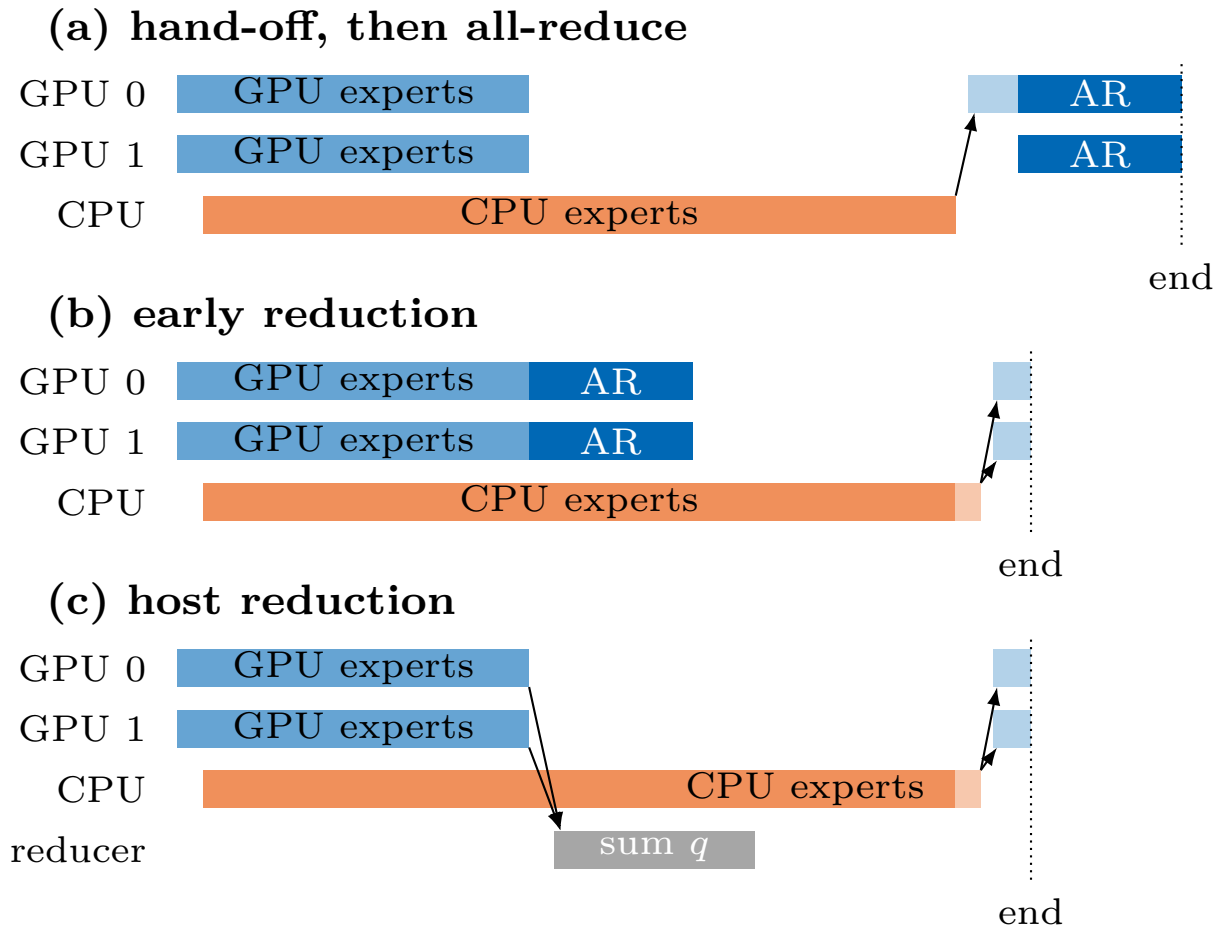
\begin{figure}[t]
\centering
\begin{tikzpicture}[x=0.083cm,y=0.5cm,font=\scriptsize]
  \node[anchor=west,font=\footnotesize\bfseries] at (-12,4.45) {(a) hand-off, then all-reduce};
  \node[anchor=east] at (-1,3.6) {GPU 0}; \node[anchor=east] at (-1,2.8) {GPU 1}; \node[anchor=east] at (-1,2.0) {CPU};
  \fill[gpu!60] (0,3.35) rectangle (28,3.85); \node at (14,3.6) {GPU experts};
  \fill[gpu!60] (0,2.55) rectangle (28,3.05); \node at (14,2.8) {GPU experts};
  \fill[cpu!70] (2,1.75) rectangle (62,2.25); \node at (32,2.0) {CPU experts};
  \fill[gpu!30] (63,3.35) rectangle (67,3.85);
  \fill[gpu] (67,3.35) rectangle (80,3.85); \fill[gpu] (67,2.55) rectangle (80,3.05);
  \node at (73.5,3.6) {\color{white}AR}; \node at (73.5,2.8) {\color{white}AR};
  \draw[-{Latex[length=1.2mm]}] (62,2.25) -- (63.5,3.35);
  \draw[densely dotted] (80,1.6) -- (80,4.0); \node[anchor=north] at (80,1.6) {end};
  \begin{scope}[yshift=-1.9cm]
  \node[anchor=west,font=\footnotesize\bfseries] at (-12,4.45) {(b) early reduction};
  \node[anchor=east] at (-1,3.6) {GPU 0}; \node[anchor=east] at (-1,2.8) {GPU 1}; \node[anchor=east] at (-1,2.0) {CPU};
  \fill[gpu!60] (0,3.35) rectangle (28,3.85); \node at (14,3.6) {GPU experts};
  \fill[gpu!60] (0,2.55) rectangle (28,3.05); \node at (14,2.8) {GPU experts};
  \fill[gpu] (28,3.35) rectangle (41,3.85); \fill[gpu] (28,2.55) rectangle (41,3.05);
  \node at (34.5,3.6) {\color{white}AR}; \node at (34.5,2.8) {\color{white}AR};
  \fill[cpu!70] (2,1.75) rectangle (62,2.25); \node at (32,2.0) {CPU experts};
  \fill[cpu!35] (62,1.75) rectangle (64,2.25);
  \fill[gpu!30] (65,3.35) rectangle (68,3.85); \fill[gpu!30] (65,2.55) rectangle (68,3.05);
  \draw[-{Latex[length=1.2mm]}] (64,2.25) -- (65.3,3.35);
  \draw[-{Latex[length=1.2mm]}] (64,2.25) -- (65.3,2.55);
  \draw[densely dotted] (68,1.6) -- (68,4.0); \node[anchor=north] at (68,1.6) {end};
  \end{scope}
  \begin{scope}[yshift=-3.8cm]
  \node[anchor=west,font=\footnotesize\bfseries] at (-12,4.45) {(c) host reduction};
  \node[anchor=east] at (-1,3.6) {GPU 0}; \node[anchor=east] at (-1,2.8) {GPU 1};
  \node[anchor=east] at (-1,2.0) {CPU}; \node[anchor=east] at (-1,1.2) {reducer};
  \fill[gpu!60] (0,3.35) rectangle (28,3.85); \node at (14,3.6) {GPU experts};
  \fill[gpu!60] (0,2.55) rectangle (28,3.05); \node at (14,2.8) {GPU experts};
  \fill[cpu!70] (2,1.75) rectangle (62,2.25); \node at (50,2.0) {CPU experts};
  \fill[host!70] (30,0.95) rectangle (46,1.45); \node at (38,1.2) {\color{white}sum $q$};
  \draw[-{Latex[length=1.2mm]}] (28,3.35) -- (30.5,1.45);
  \draw[-{Latex[length=1.2mm]}] (28,2.55) -- (30.5,1.45);
  \fill[cpu!35] (62,1.75) rectangle (64,2.25);
  \fill[gpu!30] (65,3.35) rectangle (68,3.85); \fill[gpu!30] (65,2.55) rectangle (68,3.05);
  \draw[-{Latex[length=1.2mm]}] (64,2.25) -- (65.3,3.35);
  \draw[-{Latex[length=1.2mm]}] (64,2.25) -- (65.3,2.55);
  \draw[densely dotted] (68,0.8) -- (68,4.0); \node[anchor=north] at (68,0.8) {end};
  \end{scope}
\end{tikzpicture}
\caption{One MoE layer on two GPUs when the CPU experts are the longest branch (schematic, not to scale).
(a) Today: GPU 0 waits for the CPU and adds its output (light), then an all-reduce (AR) runs on both GPUs.
(b) Early reduction: the GPUs all-reduce their partials while the CPU experts run; after the experts, the host
writes their output and a completion word into each GPU (light orange) and each GPU adds it (light).
(c) Host reduction: a host thread sums the GPU partials while the experts run and writes the sum $q$ into both GPUs
(the writes of $q$ are not drawn); the rest is as in (b).}
\label{fig:timeline}
\end{figure}

\section{Reordering the sum}
\label{sec:design}

Figure~\ref{fig:timeline} contrasts the three designs.
Each layer has a sequence number $s$ that increases by one per MoE layer and is the same on every rank.

\paragraph{Early reduction, GPU side.}
Rank 0 runs the dispatch kernel as before.
Every rank computes its GPU partial $p_r$ and all-reduces it at once, so that every rank holds $\sum_r p_r$ while the
CPU experts still run.
A wait kernel then polls a completion word in the rank's own device memory until it reads $s$, and an add kernel
computes $y=\mathrm{bf16}(\sum_r p_r+c)$ with $c$ read from a buffer in the same device memory.
The wait is bounded so that a lost completion word cannot stall the GPU indefinitely; in our prototype a wait that runs out
counts a timeout and the add proceeds with whatever the buffer holds, so a deployment would have to fail the step
instead.
No kernel reads host memory or waits on the other GPU after the all-reduce, and the all-reduce is the same
collective as today's, recorded in the same graph.

\paragraph{Early reduction, host side.}
The proxy thread of rank 0 waits for the request, runs the CPU experts and writes $c$ into each GPU's mapped device
memory, then writes $s$ into each GPU's completion word.
Compared with the single-GPU hand-off it writes $c$ into $R$ GPUs instead of one host buffer, and nothing else
changes on the host.

\paragraph{Parallel delivery.}
One core takes a time $t_w$ per GPU for these writes, which grows with the tokens, so with many GPUs rank 0 can
share them with $W$ helper threads; without helpers, the proxy alone writes every GPU.
A GPU's output and its completion word for one layer are always written by one thread, data first.
In \emph{claimed delivery}, unlike with \emph{static owners}, no GPU has a fixed owner: after the CPU step the proxy
claims GPUs upwards from GPU~0 and each helper downwards from its own start, a GPU going to whichever thread first
moves its claim word from $s-1$ to $s$, and the proxy writes every GPU that no helper has claimed.
A helper therefore never delays a GPU it has not claimed, and may sleep until shortly before the CPU step's predicted
end (Appendix~\ref{app:delivery}).
Because the wait accepts any word at or above $s$ (below), a GPU that is a layer behind can be released by the next
layer's word from another thread, so claimed delivery relies on the same cross-core assumption as host reduction.
Helpers sit on the proxy's socket, next to the CPU output they read, and write across the socket boundary like the
proxy does.

\paragraph{Host reduction.}
Here the GPUs issue no collective.
Every rank's publish kernel copies $p_r$ into host memory of its own process and stores $s$ into a sequence word
next to it with a release.
For every other rank a \emph{peer} thread on that rank's socket waits for the word and copies $p_r$ into a
shared-memory segment whose pages live on rank 0's socket.
On rank 0's socket a \emph{reducer} thread waits for all partials, sums them in fp32, writes the sum $q$ into each
GPU's mapped device memory and publishes $s$ to the proxy.
The proxy runs the CPU experts, writes $c$ into each GPU, waits for the reducer's $s$, and writes the completion
words.
Each GPU computes $y=\mathrm{bf16}(q+c)$.
The reducer works while the proxy computes, so when the experts are the longer branch the host's work after them is
the same as in early reduction.

\paragraph{Ordering.}
The device regions are mapped write-combining.
The designs rely on three assumptions about the order in which the host's stores reach a GPU:
\begin{enumerate}\itemsep 1pt
\item\label{asm:core} \emph{One core.} Stores that one core issues before an \code{sfence} become globally visible
      before the stores it issues after it~\cite{intelsdm}, and posted PCIe writes on one path to one device are not
      reordered.
\item\label{asm:cross} \emph{Across cores.} A store that one core's \code{sfence} has made globally visible is
      ordered before stores that another core makes after observing it, also for write-combining stores to device
      memory. Only host reduction and claimed delivery need this.
\item\label{asm:stale} \emph{No stale reads.} After the acquire on its completion word, a GPU's loads see the
      inbound writes and not stale cached copies of a reused buffer.
\end{enumerate}
The proxy writes $c$, issues an \code{sfence}, writes the completion words and fences again; by
assumption~\ref{asm:core} each GPU receives its completion word after its data, and the GPU's acquire on the word
orders its later loads of $c$.
In host reduction the reducer writes $q$, fences, and publishes $s$ with a release store, which the proxy acquires
before it writes the completion words.
In claimed delivery a GPU still waiting for layer $s$ may read the word of layer $s+1$ from another thread than the
one that wrote its data of $s$; the proxy acquires that thread's record that the GPU is written before it starts
layer $s+1$.
A design that does not rely on assumption~\ref{asm:cross} lets each GPU also wait on a word that the reducer writes
after $q$, and keeps one completion word per buffer parity, so that only the word of $s$ releases a wait for $s$.

\smallskip\noindent\emph{Two buffers suffice.}
Rank~0 may start the next layer before another rank has read this layer's CPU output, since nothing orders rank~0's
next dispatch after the other ranks' adds.
Each GPU therefore holds two CPU-output buffers, chosen by the parity of $s$, and the wait accepts any completion
word at or above $s$.
\emph{Claim:} the host never overwrites a CPU-output buffer that a rank has yet to read.
\emph{Argument:} the host reuses the buffer of layer $s$ for layer $s+2$, after rank~0 has dispatched it; rank~0
dispatches layer $s+2$ only after its all-reduce of layer $s+1$ (early reduction) or its wait for the sum of layer
$s+1$ (host reduction); and both need every other rank to have finished layer $s$.
The pre-sum $q$ needs one buffer: the reducer writes $q$ for layer $s+1$ only after all partials of layer $s+1$,
which each GPU publishes after it has read $q$ for layer $s$.

\smallskip
Sections~\ref{sec:micro} and~\ref{sec:scale} check every element of every result against a reference on the device,
also in runs that put GPUs a layer behind, and found no violation of these assumptions, which is evidence, not proof.
The case that needs assumption~\ref{asm:cross} in claimed delivery, a GPU released by a word from another thread than
its data's, is untested: those checks did not record whether two layers' writers differed (Appendix~\ref{app:delivery}).
End to end, every arm delivers through the proxy alone, which writes each GPU's data and words itself, so the
sessions of Section~\ref{sec:e2e} rely only on assumptions~\ref{asm:core} and~\ref{asm:stale}.

\paragraph{Rounding.}
Today's order rounds to BF16 after GPU 0 adds $c$ and inside the all-reduce; early reduction rounds inside the
all-reduce and after adding $c$: the all-reduce's own roundings, which depend on its algorithm for more than two
GPUs, plus one, in another order.
Host reduction keeps $q$ in fp32 and rounds once.
The three can differ in the last bit of some elements, and greedy decoding can then pick another token.

\section{Implementation}
\label{sec:impl}

The designs are a SYCL extension for PyTorch on Level Zero~\cite{levelzero} of about 1,680 lines, including its
test kernels, with the same handler interface to kt-kernel as the single-GPU hand-off~\cite{gioffload}; the SGLang
side adds about 110 lines to the single-GPU integration, and about 50 more for the control and the switches of
Section~\ref{sec:e2e} (Appendix~\ref{app:config}).

\paragraph{Writing into another process's GPU.}
SGLang runs one process per TP rank, and each process owns its GPU's memory.
Each rank allocates a device region in 2\,MiB units (2\,MiB for Qwen3-30B-A3B and 4\,MiB for Qwen3-235B-A22B at
64 tokens) and maps it into its own address space through its Level Zero IPC
handle, as for the single-GPU completion word~\cite{gioffload}; on our driver the handle carries a dma-buf file
descriptor, which is an implementation detail rather than part of the Level Zero specification.
Every rank keeps that descriptor open and publishes its process id and descriptor number in a shared segment;
rank 0 duplicates each other rank's descriptor with \code{pidfd\_getfd}~\cite{pidfdgetfd} and maps every rank's
region too.
For that, our prototype lets every rank be traced by any process of the same user (\code{PR\_SET\_PTRACER} with
\code{PR\_SET\_PTRACER\_ANY}); a deployment should name rank~0's process instead, or pass the descriptors over a
Unix-domain socket.
Rank 0's host threads can then store into every GPU's memory; no GPU maps anything of another's.
Both designs need this, because every rank needs $c$.

\paragraph{Cross-socket copies.}
In host reduction the partial of a rank on the other socket crosses the socket boundary once, in the peer thread's
copy.
With ordinary stores, each store to a line that the reducer on the other socket has read must first take
ownership of it back across the socket interconnect; for a 16\,KB partial that made the copy
\PlainCopyUs\us{} instead of \NtCopyUs\us{} with non-temporal stores, which write the lines without reading or
owning them (Section~\ref{sec:micro}).
All data writes into device memory use non-temporal stores as well, which suit the write-combining mapping; the
completion words are plain stores.

\paragraph{Host threads.}
The CPU experts run on kt-kernel's thread pool; the designs add host threads outside it, each pinned to its own
core: today's path and early reduction add the proxy, which also calls the experts, host reduction a reducer and one
peer thread per other rank, and parallel delivery its $W$ helpers.
Each polls while work is expected and falls back to short sleeps after 2\,ms without a request; helpers set their
timer slack to 1\us{} (\code{PR\_SET\_TIMERSLACK}), since the default 50\us{} would exceed their 15\us{} margin, and nap for
20\us{} between CPU steps and for 1\,ms after 2\,ms without work.
A polling thread occupies its core whether or not it has work, so we report each design's cost as busy cores: the
CPU time of its threads (\code{pthread\_getcpuclockid}) over the wall time of the timed replays.
Two host threads must not share a core: when the proxies of two designs under test shared one, the idle one's
wake-ups added \SharedCoreCpuUs\us{} to each CPU step of the active one and made host reduction look hardly better
than today's order (\SharedCoreJoinUs{} against \SharedCoreGiUs\us{} per layer, against \SepCoreJoinUs{} and
\SepCoreGiUs\us{} with one core each); every other number in this paper comes from runs with one core per host
thread.

\paragraph{SGLang.}
The MoE wrapper of SGLang's kt-kernel integration gains a TP path for any TP size, taken on every rank for every
forward batch of at most 64 tokens, the same condition as the single-GPU hand-off: decode steps, recorded in graphs,
and short prefills, which run eagerly (with at most 16 running requests, as in our runs, decode batches have at most
16 tokens).
The first such call creates the shared state on each rank in turn, between barriers on the TP group's CPU process
group.
With early reduction the wrapper all-reduces the GPU experts' output through SGLang's TP all-reduce (oneCCL, recorded
in the graph) before the wait and add kernels and marks the layer's output as already reduced; the Qwen3-MoE decoder
layer completes it through SGLang's existing path for producers that fuse the output sum, which skips the all-reduce
but keeps the residual update.
Larger batches use the unchanged path.
The adaptive switch takes early reduction only for batches of at most
\code{SGLANG\_KT\_EARLY\_ALL\_REDUCE\_MAX\_TOKENS} tokens, chosen when each batch size's graph is captured; for larger
ones the graph records today's order: rank~0's proxy, which sees the token count, writes only rank~0's completion
word, and rank~0 adds the CPU output from host memory before the all-reduce.
The end-to-end sessions use the \emph{end-to-end build}: the final build of Section~\ref{sec:scale} with 16-byte loads
and stores in every hand-off kernel and the adaptive switch; earlier sessions ran builds that differ in the number of
CPU-output buffers, the wait and the delivery (Appendix~\ref{app:builds}).

\section{When each design wins}
\label{sec:model}

\begin{table}[t]\centering\footnotesize\setlength{\tabcolsep}{3pt}
\caption{Symbols.}
\label{tab:symbols}
\begin{tabular}{@{}l>{\raggedright\arraybackslash}p{0.84\columnwidth}@{}}
\toprule
$R$, $T$ & GPUs (TP ranks); tokens in the batch\\
$s$ & the layer's sequence number, the same on every rank; GPUs wait for a completion word $\ge s$\\
$W$ & helper threads that share the host's writes into the GPUs\\
$t_c$ & the CPU expert step\\
$t_g$ & the GPU work up to the partials\\
$t_a$ & the all-reduce of the GPU partials\\
$t_d$ & the extra time of today's add, which reads the CPU output from host memory\\
$t_o$ & the host's writes after the CPU step: the CPU output and the completion words, into every GPU\\
$t_w$ & the proxy's writes per GPU, $t_o\approx t_{o,0}+R\,t_w$\\
$t_r$ & what host reduction adds to the GPU branch: publishing the partials, the peer copy, the sum, its writes\\
\bottomrule
\end{tabular}
\end{table}

A layer has two branches that meet at the combine: the CPU experts, taking $t_c$, and the GPU work up to the
partials, taking $t_g$.
With the other symbols of Table~\ref{tab:symbols}, where $t_d$ is today's read of the CPU output from host memory
(both new designs read it from device memory), a layer takes
\begin{align*}
\text{today:}\quad &\max(t_c,\,t_g)+t_d+t_a,\\
\text{early:}\quad &\max(t_c+t_o,\,t_g+t_a),\\
\text{host:}\quad &\max(t_c+t_o,\,t_g+t_r),
\end{align*}
leaving out the rest of the hand-off's cost, which all three designs pay in series with both branches on the GPU's
queue (Section~\ref{sec:micro}; we have not attributed it to the dispatch, wait or add kernel).
Early reduction is never slower than today's order while $t_o\le t_a+t_d$, since each term of its maximum is then at
most today's time.
It saves $t_a+t_d-t_o$ once $t_c\ge t_g$ and $t_c+t_o\ge t_g+t_a$, that is, once the CPU step covers the GPU work
and, with the host's writes, also the all-reduce (while $t_o\le t_a$, as on two GPUs, the second condition implies
the first).
With the GPU branch longer ($t_g\ge t_c$ and $t_g+t_a\ge t_c+t_o$) it saves $t_d$; in between ($t_c\ge t_g$ but
$t_c+t_o<t_g+t_a$) $t_c-t_g+t_d$; and when the GPU work is longer but the CPU branch still ends last, possible only
while $t_o>t_a$, $t_g+t_a+t_d-t_c-t_o$, less than $t_d$.
Host reduction equals early reduction once $t_c+t_o\ge t_g+\max(t_a,t_r)$, is slower otherwise by up to $t_r-t_a$, on
our host \TrMinusTaOne, \TrMinusTaFour{} and \TrMinusTaSixteen\us{} for 1, 4 and 16 tokens (Section~\ref{sec:micro}),
and beats today's order once $t_c>t_g+t_r-t_a-t_d$.
On two GPUs $t_o$ is \ToOne, \ToFour{} and \ToSixteen\us{} for 1, 4 and 16 tokens, at least \ToMarginMin\us{} below
$t_a+t_d$.
With $R$ GPUs one core writes them in turn, so $t_o\approx t_{o,0}+R\,t_w$, with $t_w$ = \ScTwOne, \ScTwFour{} and
\ScTwSixteen\us{} per GPU (a fit over two, four and six GPUs, Section~\ref{sec:scale}); $t_a$ grows by less per GPU
for 16 tokens, so the margin $t_a+t_d-t_o$ shrinks with $R$ for many tokens and grows for few.
With $W$ helpers the writes take about $\lceil R/(W+1)\rceil\,t_w$, plus what concurrent writers cost each other; the
measured savings with one helper per other GPU stay \CoParGapMin--\CoParGapMax\us{} below this estimate
(Table~\ref{tab:cost} in Appendix~\ref{app:micro2}), so it overestimates the saving.
In the hybrid decode step the CPU experts are the longer branch at small batches, which is where the reordering
pays.

\section{Microbenchmark}
\label{sec:micro}

\begin{table}[t]\centering\footnotesize\setlength{\tabcolsep}{3pt}
\caption{Platforms (measured 14 to 17 December 2026). The second host ran the end-to-end sessions X, V, X8, Q and R, the
diagnostics and the accuracy runs on four GPUs other than session D's (Section~\ref{sec:e2e}), the first everything else. The software row
is the same on both hosts: the two hosts' Python environments have different names but the same package versions,
and the same oneCCL is preloaded; OS and driver differ.}
\label{tab:setup}
\begin{tabular}{@{}l>{\raggedright\arraybackslash}p{0.37\columnwidth}>{\raggedright\arraybackslash}p{0.37\columnwidth}@{}}
\toprule
& first host & second host\\
\midrule
CPU & 2$\times$ Xeon 6980P, 128 cores each, SMT on, 2 NUMA nodes, powersave governor & 2$\times$ Xeon 8592+, 64 cores each, SMT on, 4 NUMA nodes, schedutil governor\\
Memory & 512\,GB, 16$\times$32\,GB DDR5-6400 & 1\,TB, 16$\times$64\,GB DDR5-5600\\
GPUs & 8$\times$ Arc Pro B60 (24\,GB), PCIe~5.0 x8; up to 6 used & 8$\times$ Arc Pro B60 (24\,GB), PCIe~5.0 x8; 4 used\\
OS, driver & Linux 6.17, compute runtime 26.27.39122, Level Zero loader 1.28 & Linux 6.14, compute runtime 26.18.38308, Level Zero loader 1.34\\
\midrule
Software & \multicolumn{2}{>{\raggedright\arraybackslash}p{0.76\columnwidth}@{}}{PyTorch 2.14 (XPU), oneCCL 2022.1.2, oneAPI DPC++ 2026.1.1, SGLang main (commit 0fde035, 25 November 2026) with our changes, kt-kernel 0.7.2 (AMX BF16, and its FP8 method for sessions Q and R; ktransformers pull request 2251, commit 4fc5ba5) with a finer decode task split}\\
Model & \multicolumn{2}{>{\raggedright\arraybackslash}p{0.76\columnwidth}@{}}{Qwen3-30B-A3B, BF16; 24 of 128 experts per layer on the GPUs (96 in some end-to-end configurations). Sessions Q and R: Qwen3-235B-A22B-Instruct-2507, FP8 (128$\times$128 blocks), 24 and 40 of 128 on four GPUs}\\
Placement & \multicolumn{2}{>{\raggedright\arraybackslash}p{0.76\columnwidth}@{}}{two GPUs one per socket, four two per socket, six two on socket 0 and four on socket 1; rank 0 on socket 0}\\
\bottomrule
\end{tabular}
\end{table}

\paragraph{Method.}
Two processes, one per GPU, each record 48 layers into one XPU graph (and, for comparison, run them eagerly).
A layer is the dispatch (rank 0), a matrix product that stands in for the GPU experts ($T\times 2048$ by
$2048\times n$, $n\in\{0,4096,8192\}$), a kernel that writes a known partial, and the layer's combine.
Rank 0's proxy replaces the CPU experts by writing a known output, which takes \StandOne, \StandFour{} and
\StandSixteen\us{} for 1, 4 and 16 tokens, and then spinning until $t_c$ has passed since the request.
All partials and CPU outputs are multiples of $1/64$ below 2 in magnitude, so the fp32 sums are exact, and every
element of a result can be compared bit for bit with the value that the path's own rounding order produces.
The modes are: \emph{floor}, the GPU work with no hand-off and no communication; \emph{hand-off only}, today's
hand-off without the all-reduce (a wrong sum, timing only); \emph{hand-off + oneCCL} and \emph{hand-off + symm},
today's order with a oneCCL~\cite{oneccl} all-reduce or a one-shot all-reduce on PyTorch symmetric
memory~\cite{torchsymm} (the Triton kernel of SGLang pull request 43060 for XPU); \emph{early} with either; and host
reduction (``join'' in the tables and figures).
A second session adds today's order with $c$ read from device memory, where early reduction's proxy writes it, to
measure $t_d$.
A run times 100 graph replays, or 25 eager runs, after warm-up and reports the median per layer; except for the
design steps, each configuration ran in two repetitions in mirrored order, all modes of a table in one session, and
the tables give their mean (the repetitions differed by a median of \GRepMed\us{} per layer, 90th percentile
\GRepPninety, largest \GRepMax\us).
Table~\ref{tab:setup} lists the platform.

\paragraph{The all-reduce on the critical path.}
Table~\ref{tab:floor} (Appendix~\ref{app:micro}) isolates the all-reduce: recorded in a graph it costs \ArGraphMin--\ArGraphMax\us{} per
layer for 1--16 tokens with either implementation, and \ArEagerMin--\ArEagerMax\us{} eagerly.
Today's path pays it after the hand-off: in the graph, hand-off + oneCCL is \GiArOverGiUs\us{} per layer slower
than the hand-off alone with a 100\us{} CPU step.

\paragraph{Regimes.}
Table~\ref{tab:grid} (Appendix~\ref{app:micro}) covers CPU steps of 0, 25 and 100\us, with and without the stand-in
GPU work.
We measure $t_r$ as host reduction's time minus the hand-off-only time, plus $t_d$, with no CPU step and the larger
stand-in GPU work: \TrOne, \TrFour{} and \TrSixteen\us{} for 1, 4 and 16 tokens, against an all-reduce of \TaOne,
\TaFour{} and \TaSixteen\us.
In the \NumEarlyCpu{} configurations where the CPU branch is the longer one for early reduction
($t_c+t_o\ge t_g+t_a$, with $t_g$ the floor's time minus the floor without GPU work and $t_o$ from each
configuration's own early run; bold), it saves \EarlyCpuUsMin--\EarlyCpuUsMax\us{} per layer,
\EarlyWinMin--\EarlyWinMax\% against the better all-reduce, and is within \EarlyGapMax\us{} of the hand-off-only
reference, which has no all-reduce.
Where the stand-in GPU work is the longer branch, early reduction is \EarlyGpuUsMin--\EarlyGpuUsMax\us{}
(\EarlyGpuWinMin--\EarlyGpuWinMax\%) faster, within \EarlyGpuTdErrMax\us{} of $t_d$ (Table~\ref{tab:model}).
With neither a CPU step nor GPU work the all-reduce itself is the longest branch for \ArBoundTokens{} tokens, and
early reduction still saves \EarlyArUsMin--\EarlyArUsMax\us, up to \EarlyArPctMax\% of these short layers (4 tokens
take \NoWorkEarly\us{} per layer with early reduction, against \NoWorkToday\us{} for today's order and
\NoWorkHand\us{} for the hand-off alone).
In the \NumJoinHidden{} configurations where the CPU branch also hides the host's sum
($t_c+t_o\ge t_g+\max(t_a,t_r)$; bold in host reduction's column), host reduction is within \EarlyJoinGapMax\us{} of
early reduction; elsewhere it is up to \LoseMax\% slower than today's order and up to \JoinOverEarlyMax\% slower than
early reduction.

\begin{table}[t]\centering\small\setlength{\tabcolsep}{2.8pt}
\caption{The model's terms and early reduction's saving over today's order, both with oneCCL, recorded graphs,
\us{} per layer, one session (mean of two mirrored repetitions). Hand-off: hand-off only minus the floor,
(a) without GPU work, less the stand-in's CPU step, and (b) with the GPU branch longer; $t_a$: oneCCL alone
minus the floor; $t_o$: the proxy's work after the CPU step; $t_d$: today's order minus the same path with $c$
read from device memory, GPU branch longer. CPU longer: $t_c=100$\us, predicted $t_a+t_d-t_o$. GPU longer:
8192-column GPU work, $t_c\in\{0,25\}$\us, predicted $t_d$.}
\label{tab:model}
\begin{tabular}{@{}rrrrrrrrrr@{}}
\toprule
 & \multicolumn{2}{c}{hand-off} & & & & \multicolumn{2}{c}{CPU longer} & \multicolumn{2}{c}{GPU longer}\\
\cmidrule(lr){2-3}\cmidrule(lr){7-8}\cmidrule(l){9-10}
tokens & (a) & (b) & $t_a$ & $t_o$ & $t_d$ & pred. & meas. & pred. & meas.\\
\midrule
1 & 7.4 & 7.6 & 8.1 & 1.7 & 0.5 & 6.9 & 7.5 & 0.5 & 0.4\\
4 & 14.3 & 15.3 & 9.7 & 4.2 & 1.7 & 7.2 & 7.5 & 1.7 & 1.6\\
16 & 43.3 & 44.0 & 11.1 & 9.1 & 4.9 & 6.9 & 8.3 & 4.9 & 5.0\\
\bottomrule
\end{tabular}
\end{table}

\paragraph{Checking the model.}
Table~\ref{tab:model} gives the model's terms for 1, 4 and 16 tokens from the second session.
The hand-off adds the same time to the floor with and without GPU work, so it is in series with both branches, as
the model assumes.
With the CPU branch longer, the predicted saving $t_a+t_d-t_o$ is within \ModelCpuErrMax\us{} of the measured one;
with the GPU work longer, early reduction saves $t_d$ within \ModelGpuErrMax\us, close to a consistency check, since
$t_d$ is measured in the same configurations; over all \NumCfg{} configurations of that session the model's saving,
$\max(t_c,t_g)+t_d+t_a-\max(t_c+t_o,t_g+t_a)$, is within \ModelAllErrMax\us{} of the measured one.

\begin{figure}[t]\centering
\begin{tikzpicture}
\begin{axis}[width=0.92\columnwidth, height=5.2cm, xlabel={CPU step $t_c$ (\textmu s)}, ylabel={saving over today's order (\textmu s per layer)},
  legend style={at={(0.98,0.02)},anchor=south east,font=\scriptsize,draw=none,fill=none},
  xlabel style={font=\footnotesize}, ylabel style={font=\footnotesize}, ticklabel style={font=\footnotesize}]
\addplot[gray,thin,mark=none,forget plot] coordinates {(0,0) (200,0)};
\addplot[color=host,dashed,mark=none, mark size=1.3pt] coordinates {(0,11.1) (25,11.1) (50,11.3) (75,11.1) (90,10.6) (100,10.4) (110,10.5) (125,10.5) (150,10.2) (200,10.6)};
\addlegendentry{hand-off only (bound)}
\addplot[color=ok,mark=diamond*,thick, mark size=1.3pt] coordinates {(0,1.7) (25,1.9) (50,2.0) (75,1.5) (90,8.0) (100,8.0) (110,8.1) (125,8.1) (150,7.9) (200,8.2)};
\addlegendentry{early reduction (oneCCL)}
\addplot[color=gpu!50,mark=triangle*, mark size=1.3pt] coordinates {(0,1.3) (25,1.3) (50,1.5) (75,1.5) (90,1.1) (100,0.8) (110,0.8) (125,0.9) (150,0.3) (200,0.9)};
\addlegendentry{today (symm.)}
\addplot[color=cpu,mark=*, mark size=1.3pt] coordinates {(0,-12.1) (25,-12.0) (50,-11.9) (75,-12.2) (90,-1.3) (100,7.3) (110,7.5) (125,7.5) (150,7.2) (200,7.6)};
\addlegendentry{host reduction}
\end{axis}
\end{tikzpicture}
\caption{CPU step swept across \CrossGpuUs\us{} of stand-in GPU work, 4 tokens, recorded graphs, 48 layers (mean
of two mirrored repetitions): each design's saving over today's order with oneCCL (above zero: faster). The
hand-off-only reference, which skips the all-reduce, bounds any reordering. Early reduction saves $t_d$ while the
GPU branch is the longer one and comes within $t_o$ of the bound once the CPU step is; the host reduction loses until
$t_c+t_o\ge t_g+t_r$.}
\label{fig:cross}
\end{figure}
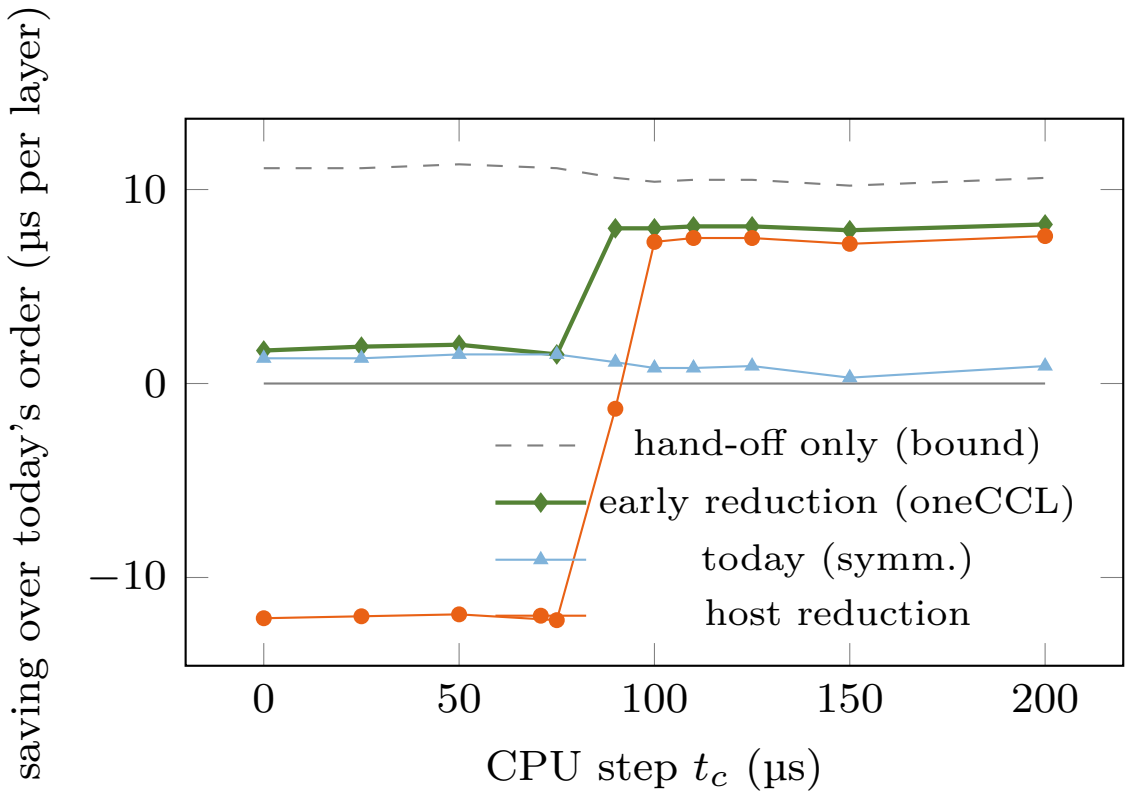

\paragraph{Crossover.}
Figure~\ref{fig:cross} sweeps the CPU step across \CrossGpuUs\us{} of GPU work for 4 tokens and plots each
design's saving over today's order (Table~\ref{tab:cross} in Appendix~\ref{app:micro} gives 1, 4 and 16 tokens).
Today's path follows $\max(t_c,t_g)$ plus a constant $t_d+t_a$.
Early reduction saves $t_d$ while the GPU branch is longer and comes within $t_o$ of the hand-off-only bound once
the CPU step is; over the sweep it is never slower than the better all-reduce, and from $t_c=150$\us{} it is
\CrossEarlyGainMin--\CrossEarlyGainMax\us{} per layer faster.
Host reduction stays flat at $t_g+t_r$ until the CPU step passes it, and the model's crossover with today's order,
$t_g+t_r-t_a-t_d$, is within \CrossRuleErrMax\us{} of the measured one, interpolated linearly between the swept
points; at one 16-token point it was ahead of early reduction (Appendix~\ref{app:micro}).

\paragraph{Correctness.}
In the verification runs every element of every layer's result was compared on the device with the expected
value: \CheckTotal{} layer results of 4 tokens (8,192 elements each, on both GPUs) across all modes, with CPU steps
of 0 and 50\us{} and 4096-column GPU work, in graph and eager execution, \CheckEarly{} of them with early reduction,
and \CheckSecond{} more in the second session.
None was wrong, and no wait timed out; warm-up steps were not checked.
A first version with one CPU-output buffer per GPU passed in the timed graph replays but produced wrong elements and
timed-out waits on rank 1 in eager execution, where rank 1 can fall a layer behind; the second buffer fixes that.

\paragraph{Eager execution and the hand-off's copies.}
Without a graph the all-reduce costs more, and early reduction helps only after long CPU steps or with 16 tokens
(Appendix~\ref{app:micro2}, Table~\ref{tab:eager}).
Moving 16 bytes per work-item instead of one 2-byte element in the dispatch kernel and in today's add shortens the
hand-off at every token count (Table~\ref{tab:vc}); the other microbenchmark results use the element-wise kernels,
except the four-GPU sessions with 16-byte copies in Section~\ref{sec:scale}, and the end-to-end sessions use the
16-byte copies in every arm.

\section{More GPUs}
\label{sec:scale}

\begin{table}[t]\centering\scriptsize\setlength{\tabcolsep}{1.5pt}
\caption{Scaling to more GPUs (recorded graphs, oneCCL, one session per GPU count, \us{} per layer): the
model's terms; early reduction's saving over today's order with a 100\us{} CPU step, where the CPU branch
is the longer one, and with no CPU step (range over the GPU work); and the host reduction's largest loss
against today's order in the session. These sessions ran without the stand-in attention all-reduce; all times
are rank 0's layer times.}
\label{tab:scale}
\begin{tabular}{@{}rrrrrrccr@{}}
\toprule
&&&&&& \multicolumn{2}{c}{early saves} & host\\ \cmidrule(lr){7-8}
GPUs & $T$ & $t_a$ & $t_d$ & $t_o$ & $t_r$ & CPU 100 & CPU 0 & loses\\
\midrule
2 & 1 & 8.2 & 0.5 & 1.7 & 11 & 7.4--7.9 & 0.3--2.2 & 0\\
 & 4 & 9.6 & 1.8 & 4.2 & 25 & 7.2--8.1 & 1.5--7.1 & +12\\
 & 16 & 11.1 & 4.7 & 9.1 & 66 & 7.8--8.8 & 5.2--7.7 & +48\\
\addlinespace
4 & 1 & 12.6 & 0.5 & 2.5 & 14 & 10.5--11.8 & 0.5--2.1 & 0\\
 & 4 & 15.2 & 2.3 & 7.4 & 38 & 9.5--10.9 & 1.6--7.3 & +18\\
 & 16 & 16.1 & 5.2 & 17.5 & 90 & 4.3--5.9 & 3.9--5.2 & +66\\
\addlinespace
6 & 1 & 17.6 & 0.4 & 3.4 & 18 & 13.6--15.1 & 0.1--2.3 & $-$1\\
 & 4 & 21.7 & 1.4 & 10.6 & 48 & 11.9--13.4 & 1.1--7.4 & +24\\
 & 16 & 21.4 & 5.0 & 25.8 & 117 & 1.9--2.4 & 1.7--5.2 & +88\\
\bottomrule
\end{tabular}
\end{table}

\paragraph{Method.}
The microbenchmark ran with two, four and six GPUs, one process per GPU with its threads on its GPU's socket, in one
session per GPU count with all modes in one build, recorded graphs and two repetitions in mirrored order (which
differed by a median of \ScRepMed\us{} per layer, 90th percentile \ScRepPninety\us), for 1, 4 and 16 tokens, CPU
steps of 0, 25 and 100\us, and stand-in GPU work of 0, 8192 or $16384/R$ columns per GPU, the last keeping the
layer's total GPU work constant.
With more than two GPUs oneCCL's order of summation is not the reference's, so the known partials and CPU outputs are
multiples of $1/64$ of magnitude at most $1/4$, whose sums of up to seven terms are exact in BF16 in any order; the
verification runs checked \ScCheckTotal{} layer results on all ranks, and none was wrong and no wait timed out.
These sessions have no stand-in for the attention all-reduce, which does not matter with the proxy alone, since the
proxy writes every GPU before it takes the next request.

\paragraph{The terms.}
Table~\ref{tab:scale} gives the model's terms per GPU count.
From two to six GPUs the all-reduce grows from \ScTaTwoOne{} to \ScTaSixOne\us{} for one token and from
\ScTaTwoSixteen{} to \ScTaSixSixteen\us{} for 16, $t_o$ by $t_w$ per GPU, to \ScToSixSixteen\us{} for 16 tokens on
six, and host reduction's $t_r$ fastest, to \ScTrSixSixteen\us, since the reducer sums more partials and more of
them cross the socket boundary.
Over all \ScNumCfg{} configurations the model predicts early reduction's saving within \ScModelErr\us{} with each
configuration's own $t_o$; with one $t_o$ per GPU count and token count the largest error is \ScModelErrFixed\us,
against a measured saving of \ScModelErrFixedSave\us{} there, the median error is \ScModelErrRelMed\% of the measured
saving, and the error exceeds \ScModelErr\us{} in \ScModelErrFixedN{} configurations.
Both take $t_o$ from the same sessions, so this checks the model's critical path rather than predicting the saving
from independent measurements.
Early reduction was not slower than today's order in any of them.

\paragraph{Savings.}
With a 100\us{} CPU step, early reduction saves \ScSaveTwoOneMin--\ScSaveTwoOneMax,
\ScSaveFourOneMin--\ScSaveFourOneMax{} and \ScSaveSixOneMin--\ScSaveSixOneMax\us{} per layer for one token on two,
four and six GPUs, following $t_a$: with the same total GPU work a layer takes \ScStrongTodayTwo, \ScStrongTodayFour{}
and \ScStrongTodaySix\us{} with today's order and \ScStrongEarlyTwo, \ScStrongEarlyFour{} and \ScStrongEarlySix\us{}
with early reduction.
For 16 tokens the saving shrinks, from \ScSaveTwoSixteenMin--\ScSaveTwoSixteenMax\us{} on two GPUs to
\ScSaveSixSixteenMin--\ScSaveSixSixteenMax\us{} on six, as $t_o$ approaches $t_a+t_d$; extrapolating both linearly,
$t_o$ would exceed $t_a+t_d$ at about \ScBreakEven{} GPUs, so that from \ScBreakEvenNext{} GPUs on the proxy alone
would stop saving for 16 tokens, and after 170\us{} CPU steps it already does on four (below).
Host reduction loses more with every GPU, up to \ScJoinLossMax\us{} per layer against today's order on six GPUs.

\begin{figure}[t]\centering
\begin{tikzpicture}
\begin{axis}[width=0.98\columnwidth,height=4.6cm,xlabel={GPUs},ylabel={saving per layer (\textmu s)},
  xtick={2,4,6},xmin=1.7,xmax=6.3,ymin=0,ymax=36,legend style={font=\scriptsize,at={(0.01,0.99)},anchor=north west,
  legend columns=2},tick label style={font=\scriptsize},label style={font=\footnotesize},
  every axis plot/.append style={thick,mark size=1.6pt}]
\addplot[color=gpu,mark=*] coordinates {(2,7.22) (4,10.94) (6,14.52)}; \addlegendentry{1 tok, proxy alone}
\addplot[color=ok,mark=square*] coordinates {(2,7.62) (4,10.06) (6,13.07)}; \addlegendentry{4 tok, proxy alone}
\addplot[color=cpu,mark=triangle*] coordinates {(2,8.01) (4,4.20) (6,2.00)}; \addlegendentry{16 tok, proxy alone}
\addplot[color=ok,dashed,mark=square] coordinates {(2,7.45) (4,13.15) (6,18.67)}; \addlegendentry{4 tok, helpers}
\addplot[color=cpu,dashed,mark=triangle] coordinates {(2,8.12) (4,12.58) (6,17.32)}; \addlegendentry{16 tok, helpers}
\end{axis}
\end{tikzpicture}
\caption{Early reduction's saving over today's order per GPU count with a 100\us{} CPU step and a stand-in
attention all-reduce (mean over the GPU work): the proxy alone writing every GPU (solid) and with one
sleeping helper per other GPU (dashed).}
\label{fig:scale}
\end{figure}
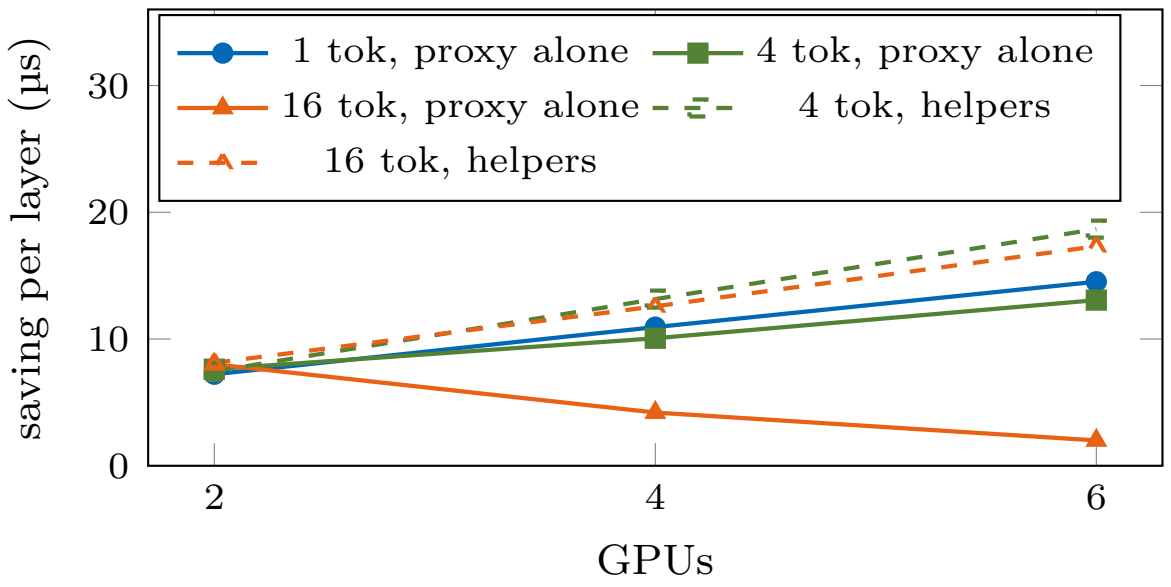

\paragraph{Parallel delivery.}
In a model the attention block's all-reduce between two MoE layers makes the next layer's dispatch wait until every
GPU has added this layer's CPU output, so a delivery is only as fast as its last GPU; the delivery sessions add a
stand-in for that all-reduce at the start of every layer and compare, with CPU steps of 0, 100 and 170\us, the proxy
alone, static owners and claimed delivery with one, two or one helper per other GPU, spinning or sleeping
(Figure~\ref{fig:scale}; Table~\ref{tab:cost} and Appendices~\ref{app:micro2} and~\ref{app:delivery}).
With a 100\us{} CPU step on six GPUs, one sleeping helper per other GPU raises early reduction's saving for 16 tokens
from \CoSixSerialSixteenMin--\CoSixSerialSixteenMax\us{} per layer with the proxy alone to
\CoSixSleepASixteenMin--\CoSixSleepASixteenMax\us, as much as spinning helpers save; on four GPUs three sleeping
helpers save \CoFourSleepASixteenMin--\CoFourSleepASixteenMax\us, against \CoFourSerialSixteenMin--\CoFourSerialSixteenMax\us{}
for the proxy alone, and on two GPUs a helper gains nothing.
After 170\us{} CPU steps, close to the end-to-end CPU step at batch size 1, the proxy's writes for 16 tokens took up to
\CoWrLongRatioMax{} times as long as after 100\us{} steps on four and six GPUs, so that early reduction with the proxy
alone was then slower than today's order there, while one sleeping helper per other GPU still saved time
(Table~\ref{tab:anom}); every checked layer result was correct and no wait timed out.

\paragraph{Host cores.}
A polling thread costs a core: five sleeping helpers on six GPUs add \CoSixSleepHelperPct\% of a core each with a
100\us{} CPU step, and on our host the CPU experts use 120 of 256 cores (Table~\ref{tab:cost},
Appendix~\ref{app:micro2}).

\paragraph{The simpler deliveries.}
Two simpler ways to get $c$ to every GPU after the early all-reduce need no host stores into GPU memory; session Y
measures both on the first host's two, four and six GPUs with the end-to-end build and a stand-in attention all-reduce
per layer (Table~\ref{tab:alt} in Appendix~\ref{app:micro2}).
A broadcast, rank~0's GPU reading $c$ as today's add does and a second all-reduce sending it on, puts a collective
back after the CPU step and saved \AltBcastSaveMin{} to \AltBcastSaveMax\us{} per layer against today's order, that
is nothing.
A pull, every GPU reading $c$ from host memory itself, needs a copy between processes in our prototype, whose
kernels can read host memory only through one process's driver allocations: without that copy it beat early
reduction with the proxy alone by \AltPullOverEarlyOneMin{} to \AltPullOverEarlyOneMax\us{} per layer for one token,
but with the copy, measured on the CPU, it beat the better of the two pushes in \AltPullCopyWinsHelp{} of the nine
configurations.
In our prototype, then, the host's stores are the cheaper delivery; where every rank's process can map one host
segment for its GPU's kernels, a pull may be the better delivery for large batches.

\section{End-to-end evaluation}
\label{sec:e2e}

\begin{table}[!t]\centering\footnotesize\setlength{\tabcolsep}{3pt}\renewcommand{\arraystretch}{1.05}
\caption{Terms and sessions.}
\label{tab:glossary}
\begin{tabular}{@{}>{\raggedright\arraybackslash}p{0.25\columnwidth}>{\raggedright\arraybackslash}p{0.72\columnwidth}@{}}
\toprule
today's order & rank~0 adds the CPU output to its partial, then the MoE all-reduce (SGLang's order)\\
early reduction & the GPU partials are all-reduced during the CPU step; the host writes the CPU output and a
completion word into every GPU, which adds it\\
host reduction & a host thread sums the partials during the CPU step and writes the sum into every GPU\\
adaptive switch & early reduction up to a token threshold, today's order above it, chosen per captured batch size\\
proxy alone & rank~0's proxy thread writes every GPU; the only delivery used end to end\\
static owners, claimed delivery & helper threads share the writes, with fixed GPUs or claiming GPUs and sleeping
until the CPU step nearly ends (Section~\ref{sec:scale})\\
rest & the decode step outside its CPU expert steps, as a share of today's whole step; the gain we count where the
routing is the model's own\\
replayed routing & recorded expert choices replace the router's in every arm, so that every arm does the same expert
work at every batch size (session R)\\
no all-reduce & today's order without the MoE all-reduce; wrong outputs, used only to time the all-reduce\\
broadcast, pull & the two simpler deliveries: a second all-reduce from rank~0's GPU, or every GPU reading the CPU
output from host memory (Table~\ref{tab:alt})\\
\midrule
S, X & the main comparison on the first and second host: six balanced rounds, two and four GPUs, 1 to 16 requests
(Table~\ref{tab:s})\\
S8, X8 & the adaptive switch with a threshold of 8 on the first and second host, three rounds each\\
Q & Qwen3-235B-A22B in FP8, which needs the CPU, 24 GPU experts, on four GPUs of the second host, six balanced
rounds (Table~\ref{tab:b})\\
R & the same model with 40 GPU experts and replayed routing; four balanced rounds
(Table~\ref{tab:r})\\
V & serving at two request rates and GSM8K on the second host, three rounds (Table~\ref{tab:v})\\
Y & the two simpler deliveries in the microbenchmark, two to six GPUs of the first host (Table~\ref{tab:alt})\\
H & SGLang's default host-orchestrated hand-off against today's order, one launch each, first host\\
A to G & earlier builds and designs on the first host (Appendix~\ref{app:earlier})\\
\bottomrule
\end{tabular}
\end{table}

\begin{figure*}[t]\centering
\begin{tikzpicture}
\begin{axis}[width=0.47\textwidth,height=4.8cm,xmode=log,log basis x=2,xtick={1,2,4,8,16},xticklabels={1,2,4,8,16},xlabel={requests per decode step},ylabel={shorter than today (\%)},title={Xeon 6980P},title style={font=\footnotesize},ymin=-4,ymax=11,legend to name=sleg,legend columns=2,legend style={font=\scriptsize,/tikz/every even column/.append style={column sep=8pt}},tick label style={font=\scriptsize},label style={font=\footnotesize},every axis plot/.append style={thick,mark size=1.6pt}]
\addplot[gray,thin,forget plot] coordinates {(0.8,0) (20,0)};
\addplot[color=gpu,mark=*,error bars/.cd,y dir=both,y explicit] coordinates {(1,4.40) +- (0,0) -= (0,1.84) += (0,3.26) (2,3.21) +- (0,0) -= (0,1.58) += (0,2.69) (4,1.53) +- (0,0) -= (0,0.28) += (0,2.17) (8,-0.15) +- (0,0) -= (0,0.50) += (0,2.38) (16,-1.08) +- (0,0) -= (0,0.77) += (0,2.68)}; \addlegendentry{early, 4 GPUs, 24}
\addplot[color=gpu,dashed,mark=o] coordinates {(1,4.32) (2,3.85) (4,2.20) (8,1.21) (16,-0.19)}; \addlegendentry{outside CPU step, 4 GPUs, 24}
\addplot[color=cpu,mark=square*,error bars/.cd,y dir=both,y explicit] coordinates {(1,2.78) +- (0,0) -= (0,2.02) += (0,3.19) (2,6.68) +- (0,0) -= (0,0.38) += (0,2.42) (4,4.23) +- (0,0) -= (0,1.06) += (0,4.50) (8,1.24) +- (0,0) -= (0,0.63) += (0,4.24) (16,-0.88) +- (0,0) -= (0,0.81) += (0,2.16)}; \addlegendentry{early, 4 GPUs, 96}
\addplot[color=cpu,dashed,mark=square] coordinates {(1,4.05) (2,4.43) (4,3.02) (8,1.77) (16,-0.51)}; \addlegendentry{outside CPU step, 4 GPUs, 96}
\addplot[color=ok,mark=triangle*,error bars/.cd,y dir=both,y explicit] coordinates {(1,3.00) +- (0,0) -= (0,2.21) += (0,0.59) (2,2.06) +- (0,0) -= (0,1.81) += (0,1.04) (4,1.97) +- (0,0) -= (0,0.91) += (0,0.27) (8,1.21) +- (0,0) -= (0,0.60) += (0,0.46) (16,-0.91) +- (0,0) -= (0,0.62) += (0,1.27)}; \addlegendentry{early, 2 GPUs, 24}
\addplot[color=ok,dashed,mark=triangle] coordinates {(1,2.57) (2,2.11) (4,1.58) (8,0.97) (16,0.36)}; \addlegendentry{outside CPU step, 2 GPUs, 24}
\end{axis}
\end{tikzpicture}
\begin{tikzpicture}
\begin{axis}[width=0.47\textwidth,height=4.8cm,xmode=log,log basis x=2,xtick={1,2,4,8,16},xticklabels={1,2,4,8,16},xlabel={requests per decode step},ylabel={shorter than today (\%)},title={Xeon 8592+},title style={font=\footnotesize},ymin=-4,ymax=11,tick label style={font=\scriptsize},label style={font=\footnotesize},every axis plot/.append style={thick,mark size=1.6pt}]
\addplot[gray,thin,forget plot] coordinates {(0.8,0) (20,0)};
\addplot[color=gpu,mark=*,error bars/.cd,y dir=both,y explicit] coordinates {(1,5.51) +- (0,0) -= (0,0.97) += (0,1.31) (2,5.00) +- (0,0) -= (0,0.76) += (0,1.20) (4,3.43) +- (0,0) -= (0,1.12) += (0,1.36) (8,1.88) +- (0,0) -= (0,0.37) += (0,0.74) (16,2.76) +- (0,0) -= (0,0.49) += (0,0.29)};
\addplot[color=gpu,dashed,mark=o] coordinates {(1,5.91) (2,4.64) (4,2.95) (8,1.74) (16,0.18)};
\addplot[color=cpu,mark=square*,error bars/.cd,y dir=both,y explicit] coordinates {(1,2.19) +- (0,0) -= (0,1.04) += (0,0.65) (2,5.98) +- (0,0) -= (0,1.63) += (0,3.76) (4,4.29) +- (0,0) -= (0,1.41) += (0,1.29) (8,3.15) +- (0,0) -= (0,0.75) += (0,1.02) (16,0.79) +- (0,0) -= (0,2.21) += (0,0.44)};
\addplot[color=cpu,dashed,mark=square] coordinates {(1,1.63) (2,6.05) (4,4.74) (8,3.17) (16,0.86)};
\addplot[color=ok,mark=triangle*,error bars/.cd,y dir=both,y explicit] coordinates {(1,4.53) +- (0,0) -= (0,1.32) += (0,0.93) (2,3.26) +- (0,0) -= (0,1.58) += (0,2.25) (4,3.20) +- (0,0) -= (0,0.33) += (0,0.39) (8,1.62) +- (0,0) -= (0,0.17) += (0,0.44) (16,0.49) +- (0,0) -= (0,0.49) += (0,0.14)};
\addplot[color=ok,dashed,mark=triangle] coordinates {(1,4.30) (2,2.95) (4,2.26) (8,1.49) (16,0.51)};
\end{axis}
\end{tikzpicture}
\\[2pt]\ref{sleg}
\caption{How much shorter than today's order early reduction makes the time per token or decode step
(solid; median, bars: range over six rounds), and the part of it outside the CPU expert step (dashed;
median), per host and configuration (GPUs, GPU experts per layer of 128). Where the two differ, early
reduction's CPU step differed from today's; we count only the dashed part as its gain.}
\label{fig:s}
\end{figure*}
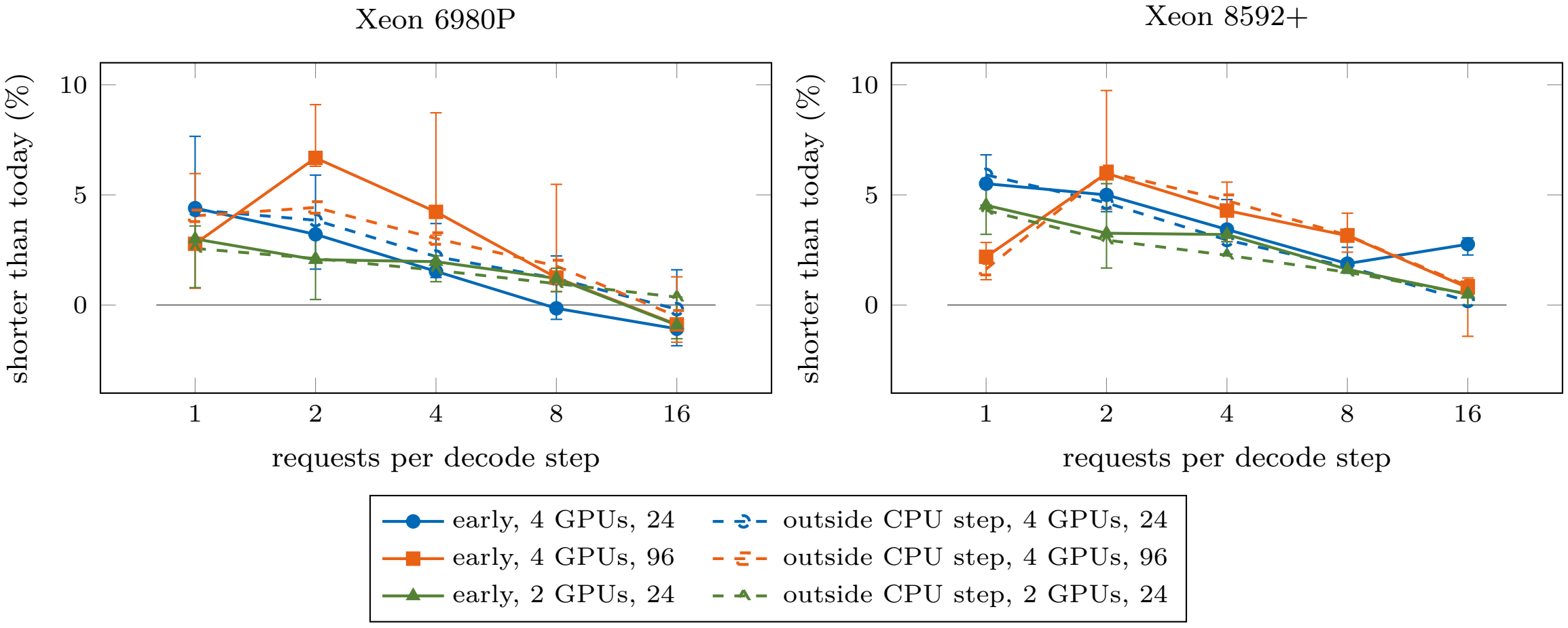

\paragraph{Setup.}
Table~\ref{tab:glossary} lists the arms, the delivery variants and the sessions.
We serve Qwen3-30B-A3B in BF16 with SGLang on two hosts with Arc Pro B60 GPUs (Table~\ref{tab:setup}): a dual-socket
Xeon 6980P (session S), whose CPU experts run on 120 kt-kernel threads in two pools, and a dual-socket Xeon 8592+
with four NUMA nodes (session X), on 96 threads in four pools; the earlier sessions A to G are in
Appendix~\ref{app:earlier}.
Decode records into full XPU graphs for 1, 2, 4, 8 and 16 requests (context length 8192), and the CPU side uses the
fine task split and the keep-warm helpers of~\cite{gioffload}.
On each host we run four GPUs, two per socket, with 24 or 96 of each layer's 128 experts on the GPUs, so that the CPU
step is long or short, and two GPUs, one per socket, with 24.
The model's 61\,GB would fit in four 24\,GB GPUs, so the four-GPU configurations emulate a deployment whose GPUs hold
19\% or 75\% of the experts (two GPUs cannot hold it without the CPU); sessions Q and R run Qwen3-235B-A22B, which
needs the CPU.
Every arm, the baseline included, uses the graph-capturable GPU-initiated hand-off of~\cite{gioffload} (SGLang pull
request 54308) through our extension's join, with rank~0's proxy and 16-byte copies (Section~\ref{sec:micro}), so the
baseline is today's order at its best: rank~0 adds the CPU output, then the all-reduce.
SGLang's default host-orchestrated hand-off does not record into a full decode graph; its step was \HRatioMin{} to
\HRatioMax{} times as long as that baseline's with 2 to 16 requests (session H, Appendix~\ref{app:e2edet}).
Against the baseline we run early reduction; on four GPUs an adaptive switch that takes early reduction up to 4
tokens and today's order above, where the proxy's writes into four GPUs approach $t_a+t_d$
(Section~\ref{sec:scale}); and today's order without the MoE all-reduce, which gives wrong outputs but times the
all-reduce on the critical path.
Each launch measures the time per output token at batch size 1 (two prompts, 128 greedy tokens each) and the decode
step with 2, 4, 8 and 16 concurrent requests (128 tokens each); rank~0's proxy times the CPU step in every arm, as the
median over the launch's windows of 128 decode steps of every MoE layer, and the rest of a step, its time less its 48
CPU steps, holds the GPU work, both all-reduces of every layer, the hand-off's kernels and the scheduler's host time.

\paragraph{Design and controls.}
On each host a discarded warm launch is followed by six rounds, in which the three configurations run as blocks whose
order rotates; within a four-GPU block the three arms take the six orders of a Williams design, so that each arm is in
each position twice and follows each other arm equally often, the two-GPU pair alternates, and the arm without the
all-reduce follows each four-GPU block in every other round.
A sampler logs the clocks and which processes hold a GPU; a launch starts only when no other process holds one, and
a launch that overlapped another GPU holder, or another user's job on our cores, was repeated at the end of the
session (\ESRepeatText{} in session S and \EXRepeatText{} in session X; Appendix~\ref{app:e2edet}).
Up to 4 tokens the adaptive arm runs early reduction's code, so their difference measures the variation between
launches: outside the CPU step, \ESAaRestAbsMed\% and \EXAaRestAbsMed\% in the median on the two hosts.

\paragraph{What we count.}
Early reduction does not change the CPU's work, but with the model's own routing the router's choices differ between
launches and arms, and the CPU step with them: on the second host with four GPUs, 24 GPU experts and 16 requests early
reduction's was \EXFourLowSixteenEarlyCpuShortMin{} to \EXFourLowSixteenEarlyCpuShortMax\us{} per layer shorter than
today's in all six rounds, and on the first host the differences went both ways (Appendix~\ref{app:e2edet}).
The arm without the all-reduce gives wrong outputs, so its router picks other experts.
In sessions S, X and Q we therefore count as early reduction's gain only the saving outside the CPU step (the
dashed lines of Figure~\ref{fig:s} and the ``rest'' rows of Table~\ref{tab:s} in Appendix~\ref{app:ci}), as a share of
today's whole step, and
compare the arm without the all-reduce only there; session R fixes the routing.

\paragraph{Results.}
Figure~\ref{fig:s} gives the six rounds on each host, and Table~\ref{tab:s} (Appendix~\ref{app:ci}) every cell.
With four GPUs and 24 GPU experts, where the CPU step is the longer branch at every batch size, early reduction
shortened the token at batch size 1 by \ESFourLowOneEarlyMed\% on the first host and \EXFourLowOneEarlyMed\% on the
second, in \ESFourLowOneEarlyPos{} and \EXFourLowOneEarlyPos{} of six rounds (95\% intervals of the mean
$\pm$\ESFourLowOneEarlyCi{} and $\pm$\EXFourLowOneEarlyCi{} points), and the step with 2 and 4 requests outside the
CPU step by \ESFourLowTwoEarlyRestPctRMed{} and \ESFourLowFourEarlyRestPctRMed\% and by \EXFourLowTwoEarlyRestPctRMed{}
and \EXFourLowFourEarlyRestPctRMed\%.
At batch size 1 it saved \ESFourLowOneEarlyRestMed{} and \EXFourLowOneEarlyRestMed\us{} per MoE layer outside the CPU
step, where removing the MoE all-reduce saved \ESFourLowOneArCostMed{} and \EXFourLowOneArCostMed\us: in the
\ESFourLowOneRecoverPairN{} rounds per host that ran both, early reduction recovered
\ESFourLowOneRecoverPairMin--\ESFourLowOneRecoverPairMax\% and \EXFourLowOneRecoverPairMin--\EXFourLowOneRecoverPairMax\%
of the all-reduce's cost (medians \ESFourLowOneRecoverPairMed\% and \EXFourLowOneRecoverPairMed\%), taking it off the
critical path together with today's read of the CPU output, which the arm without the all-reduce still pays.
With 4 requests it recovered \ESFourLowFourRecoverPairMed\% and \EXFourLowFourRecoverPairMed\%, and with 16
\EXFourLowSixteenRecoverPairMed\% on the second host and nothing on the first (\ESFourLowSixteenRecoverPairMed\%),
because the proxy's writes of the CPU output into four GPUs ($t_o$) grow with the tokens (Section~\ref{sec:scale}),
from \ESFourLowOneEarlyPushUs{} to \ESFourLowSixteenEarlyPushUs\us{} per layer on the first host and from
\EXFourLowOneEarlyPushUs{} to \EXFourLowSixteenEarlyPushUs\us{} on the second, against an all-reduce of
\ESFourLowSixteenArCostMed{} and \EXFourLowSixteenArCostMed\us{} with 16; there the adaptive switch takes today's order.
With 96 GPU experts, where the CPU step is shorter, early reduction shortened the token by \ESFourHighOneEarlyMed{} and
\EXFourHighOneEarlyMed\% on the two hosts, and on two GPUs, whose all-reduce is shorter, by \ESTwoOneEarlyMed{} and
\EXTwoOneEarlyMed\% (Appendix~\ref{app:e2edet}).

\paragraph{A model that needs the CPU.}
Session Q runs Qwen3-235B-A22B-Instruct-2507~\cite{qwen3} in FP8 (128$\times$128 blocks; 94 MoE layers of 128
experts, hidden size 4096; 236\,GB) on four GPUs of the second host, which cannot hold it: 24 of each layer's experts,
the emulated split's 19\%, are on the GPUs, and the other 104 run in kt-kernel's FP8 method.
Today's order, early reduction and the arm without the all-reduce take the six orders of the three arms over six
rounds after a discarded warm launch, so that all three are balanced (Table~\ref{tab:b} in
Appendix~\ref{app:e2edet}).
In sessions Q and R the requests' short prefills also take the hand-off, and a window of 128 decode steps can hold
one: at batch size 1 the CPU step is the median of the windows without one, as it is at 2 requests in session R,
while at 4 requests in both sessions and at 2 in session Q every window holds one in every arm, which makes the CPU
step there about 2--3\% longer than a decode step's.
At batch size 1 the CPU step took \BigOneTodayCpu\us{} per layer, \BigOneCpuSharePct\% of today's \BigOneTodayMs\ms{}
per token (\EXFourLowOneTodayCpu\us{} for Qwen3-30B-A3B on this host).
Early reduction shortened the token by \BigOneEarlyMed\% (in \BigOneEarlyPos{} of six rounds) and saved
\BigOneEarlyRestMed\us{} per MoE layer outside the CPU step (\BigOneEarlyRestPctRMed\% of the step), against an
all-reduce that cost \BigOneArCostMed\us{} per layer; that it recovered \BigOneRecoverPairMed\% in the median
(\BigOneRecoverPairMin--\BigOneRecoverPairMax\% over the rounds), more than the whole cost, shows that the arm without
the all-reduce, which routes differently, only estimates that cost; session R measures it with a fixed routing.
With 2, 4, 8 and 16 requests the step was \BigTwoEarlyRestPctRMed, \BigFourEarlyRestPctRMed, \BigEightEarlyRestPctRMed{}
and \BigSixteenEarlyRestPctRMed\% shorter outside the CPU step, as the proxy's writes grew from \BigOneEarlyPushUs{} to
\BigSixteenEarlyPushUs\us{} per layer, against \EXFourLowOneEarlyPushUs{} to \EXFourLowSixteenEarlyPushUs\us{} for
Qwen3-30B-A3B, whose hidden size is half as large; the clocks are in Appendix~\ref{app:e2edet}.

\begin{table}[t]\centering\footnotesize\setlength{\tabcolsep}{3pt}
\caption{End to end with the routing fixed: Qwen3-235B-A22B-Instruct-2507 in FP8 (session R, second host, four GPUs, 40 of 128 experts per layer on the GPUs) with one recorded table of the router's expert choices replayed in every arm, a request's row following its position and its prompt; four rounds of a Williams square. Today: today's order, ms per token (batch size 1) or per decode step; early, switch (threshold 8), no AR: whole-step saving over today's order, \%, median (rounds shorter); CPU: today's CPU step, \textmu s per layer, including at 4 requests one short prefill per window of 128 decode steps (Section~\ref{sec:e2e}); CPU diff.: early reduction's CPU step less today's, \textmu s per layer, median; AR: today minus the arm without the MoE all-reduce, \textmu s per layer; recovered: early reduction's saving as a share of that cost, median over the rounds; unrecovered: early reduction less the arm without the all-reduce outside the CPU step, the part of the all-reduce's cost it does not recover there, median over the rounds; writes: the proxy's writes of the CPU output into the four GPUs, \textmu s per layer.}
\label{tab:r}
\begin{tabular}{@{}lrrrrr@{}}
\toprule
requests & 1 & 2 & 4 & 8 & 16\\
\midrule
today, ms & 47.23 & 69.70 & 106.24 & 160.99 & 233.13\\
early, \% & 3.6 (4) & 2.5 (4) & 1.5 (4) & 0.7 (4) & $-$0.1 (0)\\
switch, \% & 3.8 (4) & 2.4 (4) & 1.6 (4) & 0.7 (4) & 0.1 (3)\\
no AR, \% & 3.8 (4) & 2.9 (4) & 1.9 (4) & 1.4 (4) & 1.1 (4)\\
CPU, \textmu s & 291 & 514 & 918 & 1457 & 2182\\
CPU diff., \textmu s & 0.4 & 1.6 & 0.8 & $-$1.0 & $-$2.1\\
AR, \textmu s & 19.0 & 21.3 & 21.9 & 24.8 & 27.4\\
recovered, \% & 92 & 77 & 72 & 53 & $-$14\\
unrecovered, \textmu s & 1.6 & 2.6 & 6.5 & 13.5 & 31.1\\
writes, \textmu s & 1.5 & 2.7 & 6.3 & 12.9 & 34.9\\
\bottomrule
\end{tabular}
\end{table}

\paragraph{The routing fixed, with 40 GPU experts.}
Session R addresses two caveats of sessions S, X and Q, an emulated or small split and a routing that differs between
arms.
It runs the same model on the same four GPUs with \RepGpuExperts{} of each layer's 128 experts on the GPUs, which
leaves a key--value cache of 58,368 tokens per GPU at a static memory fraction of 0.9 (each further expert per layer
takes about 0.44\,GB of it per GPU); that holds fewer tokens than 16 requests of the full 8,192-token context, so a
deployment might keep fewer experts on the GPUs, and sessions Q and R, with 24 and 40, bracket that choice.
In every arm the router's expert choices are replaced by recorded ones.
An eager launch of today's order with 16 concurrent requests recorded, for every MoE layer, the choices of the first
1,024 tokens of its forwards of at most 64 tokens, almost all of them decode steps, stored step by step and within a
step by request; in every launch of the session the token at position $p$ of a request whose prompt hashes to $h$
then takes row $(p+h)\bmod 1024$ of its layer's table, computed inside the recorded graph.
Every arm, the one without the all-reduce included, thus computes the same experts for the same token at every batch
size, whatever the order in which the requests joined the batch, so the whole step compares.
A request's consecutive tokens take rows recorded for different requests, so they share fewer experts than the
model's would, and the outputs are no longer the model's, which the timing does not depend on.
The replay costs one gather per forward and one per layer: on two GPUs of the first host with Qwen3-30B-A3B and a table recorded the
same way, today's order took \RepSmokeQMs\ms{} per token with it in one launch, against \RepSmokeSMs\ms{} in session S.
Today's order, early reduction, the adaptive switch with a threshold of 8 and the arm without the all-reduce ran four
rounds of a Williams square after a discarded warm launch, so that every arm is in every position once and follows
every other arm once (Table~\ref{tab:r}); no other process held a GPU during any measured window.

At batch size 1 early reduction shortened the token by \RepOneEarlyMed\% in every round
(\RepOneEarlyMin--\RepOneEarlyMax\%), \RepOneEarlyUsMed\us{} per MoE layer, against an all-reduce that cost
\RepOneArCostWholeMed\us{} per layer, of which it recovered \RepOneRecoverPairWholeMed\%
(\RepOneRecoverPairWholeMin--\RepOneRecoverPairWholeMax\%).
Outside the CPU step, which removes that step's variation between launches, the part of the all-reduce's cost that
early reduction does not recover follows the proxy's writes of the CPU output into the four GPUs at every batch size
(Table~\ref{tab:r}; \RepOneUnrecRestUs{} against \RepOneEarlyPushUs\us{} per layer for one token,
\RepSixteenUnrecRestUs{} against \RepSixteenEarlyPushUs\us{} for 16), as $t_o-t_d$ predicts (Section~\ref{sec:model}).
With 2, 4, 8 and 16 requests it shortened the step by \RepTwoEarlyMed, \RepFourEarlyMed, \RepEightEarlyMed{} and
\RepSixteenEarlyMed\%, recovering \RepTwoRecoverPairWholeMed, \RepFourRecoverPairWholeMed,
\RepEightRecoverPairWholeMed{} and \RepSixteenRecoverPairWholeMed\% of the all-reduce's cost, as the proxy's writes
grow with the tokens (\RepTwoEarlyPushUs{} and \RepSixteenEarlyPushUs\us{} per layer with 2 and 16 requests); outside
the CPU step it saved \RepTwoEarlyRestPctRMed, \RepFourEarlyRestPctRMed, \RepEightEarlyRestPctRMed{} and
\RepSixteenEarlyRestPctRMed\%, as much as on the whole step.
The switch, which up to 8 tokens runs early reduction's code, gained \RepOneAdaptMed, \RepTwoAdaptMed,
\RepFourAdaptMed{} and \RepEightAdaptMed\% up to 8 requests (its differences from early reduction, up to
\RepAdaptEarlyGapMax{} points, are the variation between launches), and \RepSixteenAdaptMed\% with 16, where it takes
today's order: \RepSixteenAdaptRestPctRMed\% outside the CPU step, its CPU step being \RepSixteenAdaptCpuShort\us{} per
layer shorter.
Every arm's CPU step was within \RepCpuDiffMax\us{} per layer of today's in the median at every batch size, and early
reduction's within \RepOneEarlyCpuAbsMax\us{} at batch size 1 in every round.
The CPU step at batch size 1 took \RepOneTodayCpu\us{} per layer, \RepOneCpuVsBig\% less than with 24 GPU experts, and
\RepOneCpuSharePct\% of today's \RepOneTodayMs\ms{} per token.
A first run of the session, whose replay took a token's row from its index in the batch and so fixed the experts
only at batch size 1, gave \RepPrevOneEarlyMed\% there, recovering \RepPrevOneRecoverMed\% (\RepPrevRounds{} rounds).

\paragraph{The adaptive switch.}
Above its threshold the adaptive switch takes today's order, chosen when each batch size's graph is captured, and was
within the A/A variation of today's order outside the CPU step (Appendix~\ref{app:e2edet}).
Its threshold of 4 tokens, the largest sampled size at which early reduction saved in every microbenchmark condition,
was too low end to end: with 8 requests early reduction saved \ESEightRestMin--\ESEightRestMax\% and
\EXEightRestMin--\EXEightRestMax\% outside the CPU step, and the model's terms put the crossover near \ThrCrossLong{}
tokens.
With a threshold of 8, in \XEightRoundsWord{} further rounds on each host (sessions S8 and X8), the switch kept
\SEightEightAdaptRestMed\% and \XEightEightAdaptRestMed\% with 8 requests, in every round, and with 16 fell back at
\SEightSixteenAdaptRestMed\% and \XEightSixteenAdaptRestMed\% against early reduction's \SEightSixteenEarlyRestMed\% and
\XEightSixteenEarlyRestMed\%.
Two micro-batches of half the requests would be at best up to \ESPipeTwoMax\% and \EXPipeTwoMax\% shorter than today's
step at 2 requests, against early reduction's \SAllTwoEarlyMin--\SAllTwoEarlyMax\%, and cannot split batch size 1
(Appendix~\ref{app:e2edet}).

\begin{table*}[t]\centering\footnotesize\setlength{\tabcolsep}{3pt}
\caption{Serving and accuracy (session V, Xeon 8592+ host, four GPUs, 24 GPU experts): 48 requests of 1024
to 2048 random input tokens and 128 output tokens at 0.5 and 2 requests per second, then GSM8K (200 problems,
16 concurrent). Medians over 3 rounds (TTFT, time to first token; TPOT, time per output
token after the first; ITL, inter-token latency, median and 99th percentile; ms), GSM8K score (\%, mean) and its output tokens per second;
in parentheses, the median of the paired per-round differences from today's order (\%, + = better), which can
differ in sign from the difference of the medians.}
\label{tab:v}
\begin{tabular}{@{}lrrrr@{\hspace{6pt}}rrrr@{\hspace{6pt}}rr@{}}
\toprule
& \multicolumn{4}{c}{0.5 requests/s} & \multicolumn{4}{c}{2 requests/s} & \multicolumn{2}{c}{GSM8K}\\
\cmidrule(lr){2-5}\cmidrule(lr){6-9}\cmidrule(l){10-11}
& TTFT & TPOT & ITL & p99 ITL & TTFT & TPOT & ITL & p99 ITL & score & tok/s\\
\midrule
today's order & 616 & 26.6 & 18.5 & 240 & 203 & 49.4 & 41.4 & 162 & 94.8 & 234\\
early reduction & 594 ($-$0.8) & 25.4 (3.4) & 17.5 (5.3) & 243 ($-$3.8) & 222 ($-$9.7) & 49.9 ($-$1.0) & 40.3 (2.7) & 169 ($-$4.1) & 95.8 & 233 ($-$0.2)\\
adaptive switch & 604 ($-$0.5) & 25.8 (2.9) & 17.6 (5.3) & 259 (2.2) & 200 ($-$6.0) & 49.9 ($-$0.9) & 41.0 (0.9) & 162 (0.2) & 95.2 & 232 ($-$0.6)\\
\bottomrule
\end{tabular}
\end{table*}

\paragraph{Serving and accuracy.}
Session V, on four GPUs of the second host with 24 GPU experts, ran today's order, early reduction and the adaptive
switch (threshold 4) in \VRoundsWord{} rounds of a Latin square.
Each launch served 48 requests of 1024 to 2048 random input tokens and 128 output tokens at 0.5 and at 2 requests per
second, then ran GSM8K~\cite{gsm8k} (200 problems, sgl-eval 0.1.3, temperature 0.7, top-p 0.8, top-k 20, thinking
off; Appendix~\ref{app:e2edet}), with the round's number as the seed (Table~\ref{tab:v}); differences are paired by
round and positive when an arm is faster.
At 0.5 requests per second, about \VLowInflight{} requests in flight, early reduction shortened the median
inter-token latency by \VLowItlEarlyDiffMed\% (\VLowItlEarlyDiffMin{} to \VLowItlEarlyDiffMax\% over the rounds) and
the median time per output token by \VLowTpotEarlyDiffMed\% (\VLowTpotEarlyDiffMin{} to \VLowTpotEarlyDiffMax\%), close
to session X's batch-1 gain (\EXFourLowOneEarlyMed\%); the adaptive switch by \VLowItlAdaptDiffMed{} and
\VLowTpotAdaptDiffMed\%.
These prompts are prefilled through today's order in every arm; the time to first token changed by
\VLowTtftEarlyDiffMin{} to \VLowTtftEarlyDiffMax\%.
The tail did not follow the median: the 99th percentile of the inter-token latency, about \VLowItlPToday\ms{}, far
above the median, perhaps from decode steps waiting behind another request's prefill (we did not measure that), was
longer with early reduction in every round (\VLowItlPEarlyDiffMin{} to \VLowItlPEarlyDiffMax\%), and we have not found
why.
GSM8K scored \VAccEarly\% with early reduction, \VAccAdapt\% with the adaptive switch and \VAccToday\% with today's
order, means of \VRoundsWord{} runs (one run's standard error is about \VAccSe{} points, so these runs resolve
differences of about 3 points or more); its output throughput with 16 concurrent requests changed by
\VGsmTputEarlyDiffMin{} to \VGsmTputEarlyDiffMax\% and by \VGsmTputAdaptDiffMin{} to \VGsmTputAdaptDiffMax\%.

\section{Related work}
\label{sec:related}

\paragraph{Hybrid CPU--GPU MoE.}
Table~\ref{tab:related} places early reduction among the hybrid systems by where the CPU's term joins the sum over
GPUs.
FlexGen~\cite{flexgen} offloads weights and the key--value cache to host memory on one GPU; Fiddler~\cite{fiddler},
KTransformers~\cite{ktransformers}, HybriMoE~\cite{hybrimoe} and others compute experts on the CPU, and
Ostinato~\cite{ostinato} and our earlier work~\cite{gioffload} hand them over from GPU kernels.
Ostinato and llama.cpp~\cite{llamacpp} split the layers across GPUs, so there is no TP reduction to reorder (we have
not examined llama.cpp's row split, in which tensor overrides keep the experts on the CPU).
AdaOffload~\cite{adaoffload} uses heterogeneous TP across GPUs and NUMA nodes and adds each node's CPU partials on a
GPU before the all-reduce; Alcor~\cite{alcor} offloads hot expert branches in expert-parallel serving and merges the
CPU results after the EP combine, our ordering applied to expert parallelism.
Deferring the CPU term to a later collective, as KTransformers' expert deferral~\cite{ktransformers} does for some
experts, needs no delivery but changes the model's function, since the next layer's attention reads a residual
without those experts; early reduction computes every layer's sum, only rounded in a different order.
MoE-Infinity~\cite{moeinfinity}, Pre-gated MoE~\cite{pregated}, ProMoE~\cite{promoe} and expert caches with
offloading~\cite{eliseev} compute host-resident experts on the GPU, as ZeRO-Inference in DeepSpeed-Inference~\cite{dsinference}
streams a dense model's weights, so their sum has no CPU term; other systems target consumer GPUs~\cite{cloudslo,cascadia} or
fine-tuning~\cite{ktfinetune}, HeteGen~\cite{hetegen}, FastDecode~\cite{fastdecode}, NEO~\cite{neo} and
PowerInfer~\cite{powerinfer} split dense models' work between the CPU and one GPU, and MoE-Lightning~\cite{moelightning}
and Klotski~\cite{klotski} pipeline CPU and GPU work over micro-batches for throughput.

\paragraph{Overlapping collectives with computation.}
CoCoNet~\cite{coconet}, decomposition-based overlap~\cite{wangdecomp}, T3~\cite{t3}, Flux~\cite{flux} and PyTorch's
asynchronous TP~\cite{asynctp} split or fuse computation around TP collectives so that they overlap dependent GPU
work; Ladder Residual~\cite{ladder} and Kraken~\cite{kraken} change the model to overlap a layer's all-reduce with the
next block, and MoE frameworks overlap the shared experts' computation with the token dispatch's communication.
FasterMoE~\cite{fastermoe}, Tutel~\cite{tutel}, Lancet~\cite{lancet}, Comet~\cite{comet} and Centauri~\cite{centauri}
overlap expert or collective communication with computation in training and inference, TokenWeave~\cite{tokenweave}
overlaps one part of a batch's TP communication with the other's computation, and Triton-distributed~\cite{tritondist}
fuses communication into kernels; all of them overlap with GPU work, while in the hybrid layer the GPUs are idle and
early reduction overlaps the collective with the CPU's work, keeping both the model and the collective.
Partial collectives in training~\cite{eagersgd,prague} reduce the contributions that have arrived and let late ones
follow; early reduction does the same with a term known to arrive last.

\paragraph{Host-staged reductions and device memory from the host.}
BytePS~\cite{byteps} and HFReduce~\cite{fireflyer} sum gradients on CPUs, and llama.cpp has a host-staged two-GPU
all-reduce; ThunderEP~\cite{thunderep} kept GPU reduction because a CPU reduction competed with DMA traffic for host
memory bandwidth, while our host reduction hides only behind a CPU step that is on the critical path anyway.
SM-free collectives~\cite{zerosm}, NVSHMEM~\cite{nvshmem} and MSCCL++~\cite{mscclpp} drive some GPU communication from
host proxy threads; GDRCopy~\cite{gdrcopy}, which NCCL's proxy can use for its flags, maps GPU memory for CPU stores
within one process, and our host side does
so across processes; BaM~\cite{bam}, EMOGI~\cite{emogi} and DeepEP~\cite{deepep} have GPU threads read host memory or
wait on flags that peers write, and CUDA's stream memory operations~\cite{cudamemops} wait on such a word without a
kernel, which we have not tried.

\paragraph{Portability.}
Early reduction needs a host thread that can store into every rank's device memory, a GPU-side wait on a word, and
the framework's all-reduce.
Where every rank's process can register one shared host segment, as CUDA's host registration allows, a pull
(Section~\ref{sec:scale}) needs neither the stores into GPU memory nor the helpers and may be the better delivery; on CUDA
the proxy could map each rank's buffer through CUDA's IPC and GDRCopy, and the wait could be recorded into the CUDA
graph, with assumption~\ref{asm:stale} to be checked there; the costs, $t_o$ and $t_d$ in particular, would differ.

\paragraph{Core-efficient waiting.}
Shenango~\cite{shenango} and Caladan~\cite{caladan} reallocate cores among spinning threads at microsecond
granularity; our helpers keep their cores but sleep until a predicted end of the CPU step, as in competitive
spin-then-block waiting~\cite{karlinspin}, and claim GPUs from both ends as work-stealing deques do~\cite{cilk5}.

\section{Limitations}
\label{sec:limits}

\paragraph{Scope.}
We measured two models of one family, Qwen3-30B-A3B in BF16 on two hosts and Qwen3-235B-A22B in FP8 on the second;
the microbenchmark's scaling to six GPUs ran on the first host, and end to end we ran two and four GPUs, since
Qwen3-235B-A22B's FP8 checkpoint runs with neither eight-way TP (its blocks of 128 need the per-GPU MoE intermediate
size, 1536 divided by the TP degree, to be a multiple of 128) nor six-way TP (its 64 attention heads); we did not
run its BF16 checkpoint, or Qwen3-30B-A3B with eight-way TP.
On four GPUs Qwen3-30B-A3B would fit without the CPU, so those configurations emulate a larger model's split.
We ran at most 16 concurrent requests, while SGLang takes the hand-off for up to 64 tokens, one request mix when
serving, and \VRoundsWord{} runs of 200 GSM8K problems per arm.

\paragraph{Design choices left open.}
A threshold of 8 kept early reduction's gain in sessions S8, X8 and R and is the release's default, but we did not
try 16 (the interpolated crossover is near \ThrCrossLong{} tokens); above it the switch still pays about 1\us{} per
layer for the counter kernel.
The switch is implemented for the proxy alone; the helpers ran end to end only in earlier sessions, where they did
not shorten the step with 16 requests (Appendix~\ref{app:earlier}), and a wrong prediction of the CPU step's end
costs them time but not correctness.
We built neither a pull end to end nor the GPU-side broadcast.
Without a graph early reduction gains little and can be slower; SGLang runs short prefills that way.
The saving per layer is bounded by $t_a+t_d-t_o$ while the CPU step grows with the batch, so the relative gain
shrinks with the batch, and the attention all-reduce remains.

\paragraph{Measurement.}
Neither host fixed its clocks; we logged them in every window.
The other ranks' scheduler threads were not pinned and can share a physical core with a CPU-expert thread, and the
microbenchmark's CPU experts are a timed spin, so it shows the communication but not interference with them.
In sessions S, X and Q the routing is the model's own, so we count only the time outside the CPU step; session R
replays recorded expert choices, so its outputs are not the model's, and it covers one model, split and host.
In sessions S and X the arm without the all-reduce is not balanced in position within a round.
A wait that runs out of polls proceeds with stale data in our prototype, and the host-side waits give up after 10\,s
with a zero pre-sum; in sessions S, S8, X, X8, V, Q and R no host-side wait timed out and the proxy counted no errors,
nor did any GPU wait in session Y, but a deployment should fail stop, with an error flag that the host checks every
step.

\paragraph{Effects we have not explained.}
The proxy's longer writes for 16 tokens after long CPU steps and after the 16-byte dispatch kernel (so that end to end
we take $t_o$ from the proxy's statistics); the first host's CPU step, which barely shortened with 96 GPU experts; the
proxy core's clock at batch size 1, low or high by launch in every arm; and, serving at 0.5 requests per second, the
threefold time to first token and the longer tail of the inter-token latency with early reduction.

\section{Conclusion}

In tensor-parallel hybrid MoE inference, the all-reduce of the GPU partials does not have to wait for the CPU
experts.
Reducing the GPU terms first and delivering the CPU output into every GPU takes the MoE all-reduce off the critical
path of a layer whose CPU step is the longer branch, while the decode step still records into one device graph; a
critical-path model with terms measured in the same sessions accounts for the saving on two to six GPUs to within a
few microseconds per layer.
The saving is bounded by the all-reduce and today's read of the CPU output, less the host's writes into every GPU,
which grow with the tokens; sleeping helper threads share those writes for a fraction of a core each, while a
broadcast between the GPUs saves nothing and a pull, in our prototype, is slower.
Decoding with Qwen3-235B-A22B in FP8 on four GPUs with recorded expert choices replayed in every arm, early reduction
shortened the token at batch size 1 by \RepOneEarlyMed\% and took \RepOneRecoverPairWholeMed\% of the all-reduce's
cost off the critical path; for Qwen3-30B-A3B on two hosts it saved \ESFourLowOneEarlyRestPctRMed\% and
\EXFourLowOneEarlyRestPctRMed\% of the token outside the CPU step on four GPUs.
With more requests the host's writes absorb the saving, and an adaptive switch at 8 tokens keeps the gain for few
requests and today's order above; serving at 0.5 requests per second, early reduction shortened the median
inter-token latency by \VLowItlEarlyDiffMed\% (\VLowItlEarlyDiffMin--\VLowItlEarlyDiffMax\% over \VRoundsWord{} rounds),
while its 99th percentile was longer.

\paragraph{Code availability.}
The extension, the SGLang changes (which include the single-GPU GPU-initiated hand-off of~\cite{gioffload}, SGLang
pull request 54308, whose mailbox module the earlier sessions A to G use), the measurement scripts, the table
generators and the routing table of session R are available at
\url{https://github.com/siju-samuel/sglang/tree/siju/xpu-kt-early-reduction}, together with the per-launch results,
the proxy's statistics and the sampler's logs from which the generators compute every number, with local paths and
host names removed, other processes that held a GPU reduced to the GPUs they held, and generated text replaced by
its hash, except the diagnostic launches' generated token ids, which the generators compare.

\paragraph{Notices and disclaimers.}
Performance varies by use, configuration and other factors; learn more at \url{https://www.intel.com/PerformanceIndex}.
Performance results are based on testing as of the dates shown and may not reflect all publicly available updates;
Table~\ref{tab:setup} gives the configuration.
No product or component can be absolutely secure.
Your costs and results may vary.
Intel technologies may require enabled hardware, software or service activation.
\copyright{} Intel Corporation.
Intel, the Intel logo, Xeon and Arc are trademarks of Intel Corporation or its subsidiaries.
Other names and brands may be claimed as the property of others.

\bibliographystyle{plain}
\bibliography{refs}

\appendix
\section{Configuration}
\label{app:config}
\raggedright

\paragraph{Switches.}
In SGLang, \code{SGLANG\_KT\_GPU\_INITIATED\_MAX\_TOKENS}=64 takes the GPU-initiated hand-off for every batch of
up to 64 tokens (0, the default, keeps the host-orchestrated bridge); \code{SGLANG\_KT\_ENABLE\_TP\_JOIN} selects host
reduction, and together with it \code{SGLANG\_KT\_USE\_EARLY\_ALL\_REDUCE} selects early reduction and
\code{SGLANG\_KT\_USE\_TP\_JOIN\_HANDOFF} today's order through the extension (the control of session F and the
baseline of sessions S and X), to which the test switch \code{SGLANG\_TEST\_KT\_CONCURRENT\_ALL\_REDUCE} adds
session G's discarded all-reduce of a copy of the GPU partial during the CPU step and the test switch
\code{SGLANG\_TEST\_KT\_SKIP\_MOE\_ALL\_REDUCE} removes the MoE all-reduce (wrong outputs; sessions S, X, Q and R);
the test switch \code{SGLANG\_TEST\_KT\_RECORD\_ROUTING} writes the router's choices of the first
\code{SGLANG\_TEST\_KT\_RECORD\_ROUTING\_ROWS} (1,024) tokens of forwards of up to 64 tokens to a file, and
\code{SGLANG\_TEST\_KT\_REPLAY\_ROUTING} replays such a file, by the token's position and index in the batch (the
first run of session R) or, with \code{SGLANG\_TEST\_KT\_REPLAY\_ROUTING\_BY\_REQUEST}=1, its position and a hash of
its request's prompt (session R); SGLang's
\code{--kt-max-deferred-experts-per-token} was unset (no deferral) in every run;
\code{SGLANG\_KT\_EARLY\_ALL\_REDUCE\_MAX\_TOKENS} sets the adaptive switch's threshold (8 by default in the release; 0
takes early reduction for every batch, which the early-reduction arm of every session used; 4 for the adaptive arm of
sessions S, X and V, 8 in sessions S8, X8 and R);
\code{SGLANG\_KT\_GPU\_INITIATED\_MAX\_POLLS} bounds the GPU's wait (4,000,000 polls by default, which our runs used).
The extension reads \code{KT\_MC\_PROXY\_CPU} (one core per rank), \code{KT\_MC\_REDUCER\_CPU} (default: the proxy's
core plus 2) and \code{KT\_MC\_KEEPWARM\_CPUS}; parallel delivery takes its helpers' cores from
\code{KT\_MC\_WRITER\_CPUS} (none by default), \code{KT\_MC\_WRITER\_MODE}=\code{claim} (static owners otherwise),
\code{KT\_MC\_WRITER\_WAIT} (\code{spin}, the default and what the spinning helpers use, \code{umwait},
\code{arm} or \code{predict}, which the sleeping helpers use; \code{arm} and \code{predict} need \code{claim}), and
\code{KT\_MC\_WRITER\_NAP\_US}, \code{KT\_MC\_WRITER\_MARGIN\_US}, \code{KT\_MC\_WRITER\_IDLE\_US} and
\code{KT\_MC\_WRITER\_MIN\_TOKENS}, with defaults 20, 15, 1000 and 2.
Its host threads poll without sleeping until they have been idle for \code{KT\_MC\_SPIN\_US} (2000 by default), and
the keep-warm helpers pause \code{KT\_MC\_KEEPWARM\_PAUSE\_US} (1) after each 256 page reads; \code{KT\_MC\_STATS\_FILE}
names the end-to-end statistics log.
The ablations and controls use \code{KT\_MC\_PLAIN\_STORES}=1 (ordinary stores instead of non-temporal ones),
\code{KT\_MC\_NO\_REDUCER}=1 (host reduction that sums after the CPU experts, without the reducer thread,
Table~\ref{tab:ablate}) and \code{KT\_MC\_STANDIN\_TOUCH\_MB} (the
size of the buffer that the stand-in's proxy core reads while it waits).

\paragraph{Cores.}
Socket 0 has cores 0--127 and socket 1 cores 128--255; SMT is on, and core $i$'s second thread is logical CPU $i+256$.
We pin every host thread of ours to the first thread of a core and leave the second thread to the OS scheduler, which
may run unpinned threads there, such as the other ranks' schedulers; the sampler does not record the second threads'
load.
In the microbenchmark the $k$-th rank on socket $s$ runs its main thread on core $B_s-20k$, with $B_0=100$ and
$B_1=228$; relative to it, today's proxy runs on $+2$, host reduction's proxy and its peer threads on $+6$ and its
reducer on $+8$, early reduction's proxy alone on $+14$ and the static owners' proxy on $+18$; the delivery
variants of Section~\ref{sec:scale} take their proxy and helpers from cores 20--52, except the static owners on the
GPUs' sockets, whose proxy runs on $+18$ and whose helpers on $+19$ of each other rank's main core.
End to end, kt-kernel pins its 120 CPU expert threads itself; today's proxy runs on core 124; host
reduction puts the ranks' proxies on 124 and 252 for two GPUs and on 124, 116, 252 and 244 for four, and its reducer
on 126; early reduction and the control run only rank 0's proxy, on 124; the three delivery helpers of sessions D and E run on 125--127; the keep-warm helpers use cores
120--123 and 248--251.
On the second host (four NUMA nodes of 32 cores, 0--127, SMT on, second threads 128--255, left to the OS
scheduler as on the first) kt-kernel's 96 threads run in four pools on cores
0--23, 32--55, 64--87 and 96--119, rank~0's proxy on core 28 (the other ranks' on 60, 92 and 93, unused by early
reduction and today's order), and the keep-warm helpers on 24--27 and 88--91.

\paragraph{Environment.}
kt-kernel runs with the fine task split of the single-GPU work~\cite{gioffload} (\code{KT\_DECODE\_N\_SPLIT}=64,
\code{KT\_DECODE\_N\_SPLIT\_DOWN}=0) and BF16 weights (FP8 in sessions Q and R); the single-GPU hand-off runs with
\code{KT\_XPU\_BRIDGE}=l0 and \code{KT\_HANDOFF\_SPIN\_US}=2000; the GPU runtime runs with
\code{RenderCompressedBuffersEnabled}=0; and for more than one GPU, we preload oneCCL 2022.1.2, with which the all-reduce
records into XPU graphs.
The servers run with \code{--attention-backend intel\_xpu}, \code{--cuda-graph-backend-decode full},
\code{--cuda-graph-bs-decode 1 2 4 8 16}, \code{--disable-prefill-cuda-graph}, \code{--context-length 8192},
\code{--max-running-requests 16}, and \code{--kt-threadpool-count} 2 on the first host and 4 on the second; the release's
\code{e2e/serve\_mc.sh} is the exact launch.

\paragraph{Size.}
The extension has about 1,680 lines of SYCL and C++, including its test kernels; the SGLang changes for more than one
GPU add about 110 lines to the single-GPU integration, in its switches, the kt-kernel wrapper and Qwen3's MoE
block, the control of session F about 20 more in the switches and the wrapper, and the adaptive switch and the
switch without the MoE all-reduce about 30 more; the test-only recording and replay of the routing add about 140.
The same tree also skips loading the CPU experts' weights onto the GPUs, which saves GPU memory but does not change
the timed path, and changes the breakable-graph backend so that it accepts the decode step's dataclass output, which
session H's breakable decode graphs need; its Mixtral path for early reduction is not used by any run here.
A GPU wait gives up after \code{SGLANG\_KT\_GPU\_INITIATED\_MAX\_POLLS} polls, 4 million by default (about 6\,s).
Session E's and F's build of the extension adds two statistics to the end-to-end log and leaves the 16-byte copies
off (\code{KT\_MC\_VEC\_COPY} unset; 1 selects them in both kernels); the build of the checks that count the waits
finding a later layer's word (Section~\ref{sec:scale}) and of the sessions that switch the copy kernels apart
(Section~\ref{sec:micro}) adds that counter and the settings 2 (dispatch kernel only) and 3 (add only); session G
ran that build, with the setting 1 in its 16-byte arms.
The end-to-end build, which sessions S, S8, X, X8, V, Q, R and Y ran, extends the final build: it also copies in
16-byte units in early reduction's add with the setting 1, and adds the adaptive switch's fallback: above the threshold the proxy writes only rank~0's completion word and
rank~0's GPU adds the CPU output from host memory.
The control's discarded all-reduce adds four lines to the switches and the wrapper.

\paragraph{Builds.}\label{app:builds}
The first end-to-end session (session~A, Appendix~\ref{app:earlier}) ran the first build, with one CPU-output buffer
and a wait for exactly $s$.
In Qwen3-MoE the attention all-reduce between two MoE layers orders the ranks, so rank~0 cannot start the next
layer's CPU experts before rank~1 has added this layer's output.
Session~B and the two-GPU accuracy runs used the two-GPU build, with two CPU-output buffers and a wait for at least
$s$.
The scaling sessions of Section~\ref{sec:scale} and session~C used builds for more GPUs, with static owners but
without claimed helpers.
Table~\ref{tab:cost} used the delivery build, and its one-token check the final build (Section~\ref{sec:scale}).
The end-to-end sessions of Section~\ref{sec:e2e} used the end-to-end build.

\paragraph{Protocol notes.}
Session S also stopped six times between launches, for 1 to 53 minutes, to give the host to other jobs, and resumed
twice with a discarded warm launch; two of its launches were run again, one at once and one at the end of the session.
Session S8's warm launch was run twice before the first round.

\section{Earlier end-to-end sessions}
\label{app:earlier}

\begin{table}[t]\centering\footnotesize\setlength{\tabcolsep}{2pt}
\caption{The end-to-end sessions. GPUs: count (set of four GPUs, two per socket, 1 or 2); rounds: launches per
configuration and their order; today: the GPU-initiated hand-off on rank 0, then the all-reduce; control: today's
order through the extension (rank 0 adds the CPU output, then the all-reduce).}
\label{tab:sessions}
\begin{tabular}{@{}l>{\raggedright\arraybackslash}p{0.12\columnwidth}>{\raggedright\arraybackslash}p{0.16\columnwidth}>{\raggedright\arraybackslash}p{0.16\columnwidth}>{\raggedright\arraybackslash}p{0.33\columnwidth}l@{}}
\toprule
 & GPUs & build & rounds & configurations & batch\\
\midrule
A & 1, 2 & first & \EARounds, same order & one GPU; today; host reduction & 1\\
B & 2 & two-GPU & \EBRounds, same order & today; host; early & 1\\
C & 2, 4 (1) & more GPUs & \ECRounds, rotated & today, early on 2 and 4; host on 4 & 1\\
D & 4 (2) & final & \EDRounds, mirrored & today; early; early + helpers & 1, 8, 16\\
E & 4 (2) & final + statistics & 3, rotated & today; early; early + helpers, two margins & 1, 8, 16\\
F & 4 (2) & as E & 6, Williams & today; early; control & 1, 8, 16\\
G & 4 (1) & copy switches & 3 of 4 Williams rows & control, element-wise and 16-byte; early, 16-byte; 16-byte + all-reduce & 1, 8, 16\\
\bottomrule
\end{tabular}
\end{table}

\begin{table}[t]\centering\footnotesize\setlength{\tabcolsep}{1.8pt}
\caption{Qwen3-30B-A3B, batch size 1: ms per output token (mean of a math and a general prompt, 128 tokens
each), median and range over $n$ interleaved launches; CPU: the CPU expert step per MoE layer (\textmu s); rest: the
token time minus 48 CPU steps (ms), median and range over the launches with proxy statistics (all in sessions B and C;
in session A, 4 of the 8 for the hand-off configurations). In sessions A and B all but the first row use two GPUs.
The text's percentages and per-layer differences come from the unrounded medians.}
\label{tab:e2e}
\begin{tabular}{@{}lrrr@{\hspace{4pt}}rr@{}}
\toprule
configuration & $n$ & ms/token & range & CPU & rest\\
\midrule
\multicolumn{6}{@{}l}{\emph{session B}}\\
today's order & 4 & 14.53 & 14.36--14.63 & 175 & 6.12 (6.10--6.15)\\
host reduction & 4 & 14.31 & 14.24--14.38 & 179 & 5.70 (5.68--5.75)\\
early reduction & 4 & 14.21 & 14.05--15.20 & 177 & 5.71 (5.69--5.90)\\
\midrule
\multicolumn{6}{@{}l}{\emph{session A}}\\
1 GPU, hand-off & 8 & 16.97 & 16.92--19.70 & 178 & 8.43 (8.40--8.47)\\
today's order & 8 & 14.82 & 14.39--16.61 & 177 & 6.12 (6.07--6.19)\\
host reduction & 8 & 14.19 & 13.93--14.33 & 178 & 5.68 (5.47--5.73)\\
\midrule
\multicolumn{6}{@{}l}{\emph{session C, two GPUs}}\\
today's order & 3 & 14.61 & 14.56--14.74 & 176 & 6.14 (6.13--6.16)\\
early reduction & 3 & 14.20 & 14.03--14.33 & 177 & 5.68 (5.66--5.71)\\
\multicolumn{6}{@{}l}{\emph{session C, four GPUs}}\\
today's order & 3 & 13.52 & 13.48--13.60 & 178 & 5.05 (4.96--5.09)\\
host reduction & 3 & 12.57 & 12.45--12.61 & 168 & 4.39 (4.39--4.48)\\
early reduction & 3 & 12.73 & 12.62--12.95 & 173 & 4.43 (4.39--4.47)\\
\bottomrule
\end{tabular}
\end{table}

\begin{table}[t]\centering\footnotesize\setlength{\tabcolsep}{1.5pt}
\caption{Sessions D to F, four GPUs, final build: time per output token at batch size 1 and per decode
step with 8 and 16 concurrent requests (ms), the CPU expert step per MoE layer (\textmu s) and the rest of
the token or step (ms; CPU: median of the launch's 128-token windows), median over the launches (one per
round); each column is its own median, so rest is not ms minus 48 $\times$ CPU. Today: today's order;
early: early reduction; + helpers: early reduction with three sleeping claimed helpers that write the CPU
output with the proxy, waking 15 or 40\,\textmu s before the predicted end of the CPU step; control: today's
order through early reduction's proxies. With helpers, the CPU column also holds the proxy's wait for the
previous layer's claimed writes, which is timed with the CPU step.}
\label{tab:batch}
\begin{tabular}{@{}lrrr@{\hspace{5pt}}rrr@{\hspace{5pt}}rrr@{}}
\toprule
& \multicolumn{3}{c}{batch 1} & \multicolumn{3}{c}{batch 8} & \multicolumn{3}{c}{batch 16}\\
\cmidrule(lr){2-4}\cmidrule(lr){5-7}\cmidrule(l){8-10}
& ms & CPU & rest & ms & CPU & rest & ms & CPU & rest\\
\midrule
\multicolumn{10}{@{}l}{\emph{session D, two rounds}}\\
today & 13.50 & 176 & 5.04 & 41.38 & 713 & 7.15 & 53.83 & 938 & 8.82\\
early & 12.60 & 170 & 4.46 & 40.83 & 713 & 6.59 & 53.45 & 931 & 8.76\\
+ helpers, 15 & 12.64 & 173 & 4.32 & 41.12 & 717 & 6.71 & 54.44 & 957 & 8.52\\
\midrule
\multicolumn{10}{@{}l}{\emph{session E, three rounds}}\\
today & 13.29 & 172 & 5.06 & 40.72 & 700 & 7.14 & 52.62 & 916 & 8.78\\
early & 12.71 & 172 & 4.38 & 40.61 & 709 & 6.60 & 53.13 & 924 & 8.77\\
+ helpers, 15 & 12.75 & 173 & 4.45 & 40.51 & 706 & 6.63 & 53.09 & 929 & 8.53\\
+ helpers, 40 & 12.65 & 169 & 4.41 & 40.18 & 702 & 6.52 & 52.42 & 919 & 8.43\\
\midrule
\multicolumn{10}{@{}l}{\emph{session F, six rounds}}\\
today & 13.28 & 173 & 5.01 & 40.84 & 701 & 7.15 & 52.84 & 917 & 8.85\\
early & 12.81 & 173 & 4.44 & 40.44 & 704 & 6.62 & 53.15 & 925 & 8.78\\
control & 13.39 & 174 & 5.01 & 40.86 & 703 & 7.11 & 53.08 & 923 & 8.78\\
\bottomrule
\end{tabular}
\end{table}

\begin{table}[t]\centering\footnotesize\setlength{\tabcolsep}{1.5pt}
\caption{Session G, four GPUs, three rounds (the first three rows of a Williams square, so positions are not balanced) after a discarded warm launch, every arm
through the extension with rank 0's proxy: time per output token at batch size 1 and per decode step with 8
and 16 concurrent requests (ms), the CPU expert step per MoE layer (\textmu s) and the rest (ms), medians
over the rounds as in Table~\ref{tab:batch}. Today: today's order, rank 0 adds the CPU output, then the
all-reduce; 16-byte: the same with 16-byte copies in the hand-off's kernels; 16-byte + AR: 16-byte plus an
all-reduce of the same size during the CPU step, discarded. The session's early-reduction arm is not shown:
another job used part of the host during its launches.}
\label{tab:vec}
\begin{tabular}{@{}lrrr@{\hspace{4pt}}rrr@{\hspace{4pt}}rrr@{}}
\toprule
& \multicolumn{3}{c}{batch 1} & \multicolumn{3}{c}{batch 8} & \multicolumn{3}{c}{batch 16}\\
\cmidrule(lr){2-4}\cmidrule(lr){5-7}\cmidrule(l){8-10}
& ms & CPU & rest & ms & CPU & rest & ms & CPU & rest\\
\midrule
today & 13.21 & 171 & 5.00 & 40.96 & 704 & 7.18 & 53.29 & 927 & 8.78\\
16-byte & 13.21 & 171 & 4.98 & 39.86 & 699 & 6.34 & 51.38 & 918 & 7.28\\
16-byte + AR & 13.25 & 171 & 5.01 & 39.86 & 700 & 6.29 & 51.49 & 922 & 7.27\\
\bottomrule
\end{tabular}
\end{table}

Before sessions S and X we ran seven sessions on the Xeon 6980P host with earlier builds (Table~\ref{tab:sessions}).
They cover what S and X do not, host reduction, one GPU and parallel delivery's helpers, but compare against the
GPU-initiated hand-off with element-wise copies followed by the all-reduce, and their orders are not balanced
except in session F.

\paragraph{Batch size 1 (sessions A to C, Table~\ref{tab:e2e}).}
On two GPUs early reduction took \EBEarlyMs{} against \EBGiarMs\ms{} per token with today's order (session B,
\EBEarlyPct\% less), and \ECEarlyFourMs{} against \ECGiarFourMs\ms{} on four (session C, \ECEarlyFourPct\% less).
Outside the CPU step it saved \EBEarlyRestUs\us{} per MoE layer on two GPUs and \ECEarlyFourRestUs\us{} on four, where
the microbenchmark gives \ScSaveFourOneMin--\ScSaveFourOneMax\us{} for one token (Table~\ref{tab:scale}).
Host reduction saved \EBJoinRestUs\us{} per layer outside the CPU step on two GPUs, as expected with a CPU step this
long, and a second GPU shortened the token by \EATwoGpuPct\% against one (session A).

\paragraph{Batches of 8 and 16 and helpers (sessions D to F, Table~\ref{tab:batch}).}
Over the \EDEStepOneN{} rounds of these sessions early reduction shortened the whole step in every round at batch
size 1 (\EDEStepOneMin--\EDEStepOneMax\%), in \EDEStepEightShorter{} with 8 requests (\EDEStepEightMin{} to
\EDEStepEightMax\%) and in \EDEStepSixteenShorter{} with 16 (\EDEStepSixteenMin{} to \EDEStepSixteenMax\%); with 8
requests it saved \ERestEightMin--\ERestEightMax\us{} per layer outside the CPU step, but its CPU step was a few
microseconds longer.
Three sleeping helpers took \EEEarlyHSixteenCards{} of the three other GPUs per layer with 16 requests (session E)
and did not shorten the step measurably.
Session F's control, today's order through the extension, produced today's greedy text and differed from today's
path outside the CPU step by a median of \EFRestCtlEightMed{} and \EFRestCtlSixteenMed\us{} per layer with 8 and 16
requests.

\paragraph{Copy width (session G, Table~\ref{tab:vec}).}
16-byte copies in the hand-off's kernels shortened today's order in every round, by
\EGStepVecEightMin--\EGStepVecEightMax\% with 8 requests and \EGStepVecSixteenMin--\EGStepVecSixteenMax\% with 16,
and by at most \EGStepVecOneMax\% at batch size 1; sessions S and X therefore use them in every arm.
An extra all-reduce of the same size during the CPU step, whose result is discarded, changed the step by at most
0.11\,ms and the CPU step by at most 4\us{} per layer, so the GPUs' all-reduce running beside the CPU experts does
not slow them.
Another job used two of the host's other GPUs and part of its second socket during early reduction's launches in
that session, so we do not use its comparisons with early reduction.

\section{End-to-end details}
\label{app:e2edet}

\begin{table}[t]\centering\footnotesize\setlength{\tabcolsep}{3pt}
\caption{SGLang's default host-orchestrated hand-off (breakable graphs) against today's order through the join (full graphs), Qwen3-30B-A3B with 24 GPU experts on the first host, one launch per arm (session H): ms per token at batch size 1 and per decode step with 2 to 16 requests, and the default path's time over today's.}
\label{tab:h}
\begin{tabular}{@{}llrrrrr@{}}
\toprule
GPUs & & 1 & 2 & 4 & 8 & 16\\
\midrule
2 & default, ms & 34.2 & 22.7 & 30.0 & 42.7 & 52.5\\
 & today, ms & 14.4 & 20.3 & 28.5 & 41.5 & 51.1\\
 & ratio & 2.37 & 1.12 & 1.05 & 1.03 & 1.03\\
4 & default, ms & 30.1 & 23.8 & 28.9 & 41.5 & 53.4\\
 & today, ms & 13.1 & 18.7 & 27.3 & 40.0 & 51.4\\
 & ratio & 2.30 & 1.27 & 1.06 & 1.04 & 1.04\\
\bottomrule
\end{tabular}
\end{table}

\begin{table}[t]\centering\footnotesize\setlength{\tabcolsep}{3pt}
\caption{End to end, Qwen3-235B-A22B-Instruct-2507 in FP8 (session Q, second host, four GPUs, 24 of 128 experts per layer on the GPUs, the rest on the CPU in kt-kernel's FP8 method): today's order against early reduction, six rounds, entries as in Table~\ref{tab:s} (94 MoE layers; rest: outside the 94 CPU steps). AR: today minus the arm without the MoE all-reduce, \textmu s per layer outside the CPU step, median of 6 rounds; recovered: early reduction's saving outside the CPU step as a share of that cost, median over the paired rounds. The CPU step at 2 and 4 requests includes one short prefill per window of 128 decode steps (Section~\ref{sec:e2e}).}
\label{tab:b}
\begin{tabular}{@{}lrrrrr@{}}
\toprule
requests & 1 & 2 & 4 & 8 & 16\\
\midrule
today, ms & 50.97 & 76.64 & 122.75 & 191.85 & 273.36\\
early, \% & 3.2 (6) & 1.0 (6) & 2.2 (6) & 1.0 (6) & 0.6 (6)\\
early, rest, \% & 3.3 (6) & 2.1 (6) & 1.3 (6) & 0.6 (6) & $-$0.2 (0)\\
CPU, \textmu s & 340 & 606 & 1103 & 1790 & 2624\\
CPU share, \% & 63 & 74 & 84 & 88 & 90\\
AR, \textmu s & 16.9 & 20.9 & 24.7 & 27.6 & 25.0\\
recovered, \% & 107 & 83 & 65 & 45 & $-$20\\
\bottomrule
\end{tabular}
\end{table}

\paragraph{SGLang's default hand-off (session H).}
SGLang's default host-orchestrated hand-off does not record into a full decode graph.
In one launch per arm on the first host (Table~\ref{tab:h}) its decode step was \HRatioMin{} to \HRatioMax{} times as
long as today's order through the join with 2 to 16 requests on two and four GPUs.
At batch size 1 it took \HTwoHostMs{} and \HFourHostMs\ms{} per token, longer than its own step with 2 requests
(\HTwoHostTwoMs{} and \HFourHostTwoMs\ms), against \HTwoTodayMs{} and \HFourTodayMs\ms{} for today's order; we have
not investigated why.

\paragraph{Exclusion rules and variation.}
A sampler logs once a second the clocks of the expert cores, of rank~0's proxy core and of the uncore, which processes
hold a GPU, and how busy the cores are that we do not use.
A launch starts only when no other process holds a GPU, after waiting up to 30 minutes.
A launch during which another process held a GPU for three samples or more is repeated at the end of the session, and
the repeat takes its place in the analysis; session S, which ran second, counts these samples from the server's start
and session X during the measured windows.
The rules agree on both sessions: no sample of session X saw another GPU holder at all, and the three launches of
session S repeated for another GPU holder had at least three such samples within their measured windows too.
We also repeated the launches during which, as the process list showed, another user's job ran on the cores we use.
This repeated \ESRepeatText{} in session S and \EXRepeatText{} in session X.
Appendix~\ref{app:config} lists the sessions' pauses and relaunches.
Up to 4 tokens the adaptive arm runs the same code as early reduction, so their difference there measures the
variation between launches: \ESAaAbsMed\% in the median and at most \ESAaAbsMax\% over \ESAaN{} pairs on the first
host, \EXAaAbsMed\% and \EXAaAbsMax\% over \EXAaN{} pairs on the second.
Outside the CPU step, the part we count, they were \ESAaRestAbsMed\% in the median and at most \ESAaRestAbsMax\% on
the first host and \EXAaRestAbsMed\% and \EXAaRestAbsMax\% on the second; the first host's largest comes from one pair,
and without it the maximum is \ESAaRestAbsSecond\% (\ESAaRestAbsOverOne{} and \EXAaRestAbsOverOne{} pairs above 1\% on
the two hosts).

\paragraph{The adaptive switch.}
Up to its threshold the adaptive switch runs early reduction's code; above it, it takes today's order, chosen when
each batch size's graph is captured.
Outside the CPU step its fallback with 8 and 16 requests on four GPUs was \ESAdaptFallRestMin{} to
\ESAdaptFallRestMax\% against today's order on the first host and \EXAdaptFallRestMin{} to \EXAdaptFallRestMax\% on
the second (Table~\ref{tab:s}), about 1\us{} per layer and within the A/A variation; a small kernel that bumps the
hand-off's layer counter on every GPU in every MoE layer, which the fallback still runs and today's order does not,
would account for it.
Its whole step differed by more, \ESAdaptFallMin{} to \ESAdaptFallMax\% on the first host and \EXAdaptFallMin{} to
\EXAdaptFallMax\% on the second, because its CPU step differed from today's, by \EXAdaptCpuLongMin{} to
\EXAdaptCpuLongMax\us{} per layer longer on the second host; as for early reduction, we do not count that part.
We chose the first threshold, 4 tokens, as the largest sampled size at which early reduction saved in every
microbenchmark condition.
Interpolating the model's terms of Table~\ref{tab:scale} for four GPUs, the saving $t_a+t_d-t_o$ is \ThrSaveFour\us{}
per layer with 4 tokens and, with 16, \ThrSaveSixteen\us{} with the writes after 100\us{} CPU steps but
\ThrSaveSixteenLong\us{} with those after 170\us{} steps (Table~\ref{tab:anom}), close to the end-to-end CPU step,
which puts the crossover near \ThrCrossLong{} tokens.
Sessions S8 and X8, on session S's GPUs and on session V's, each ran a Latin square of today's order, early reduction
and the switch at 8 tokens after a discarded warm launch; with 8 requests the switch saved as much as early reduction
(\SEightEightAdaptRestMed\% and \XEightEightAdaptRestMed\% outside the CPU step on the two hosts, against
\SEightEightEarlyRestMed\% and \XEightEightEarlyRestMed\%).

\paragraph{CPU-step differences.}
Early reduction does not change the CPU's work, but its CPU step was not always as long as today's.
On the second host, with four GPUs, 24 GPU experts and 16 requests, it was \EXFourLowSixteenEarlyCpuShortMin{} to
\EXFourLowSixteenEarlyCpuShortMax\us{} per layer shorter in all six rounds, with the same core and uncore clocks, so
that the step was \EXFourLowSixteenEarlyMed\% shorter although the saving outside the CPU step was
\EXFourLowSixteenEarlyRestPctRMed\%; with 4 requests it was \EXFourLowFourEarlyCpuShortMed\us{} shorter in the median
(\EXFourLowFourEarlyCpuShortPos{} of six rounds) and on two GPUs \EXTwoFourEarlyCpuShortMed\us{}
(\EXTwoFourEarlyCpuShortPos{} of six); with 8 requests and with 96 GPU experts it was not.
On the first host the differences went both ways: with 16 requests early reduction's CPU step was longer in the
median, by \ESFourLowSixteenEarlyCpuLongMed\us{} per layer (shorter in \ESFourLowSixteenEarlyCpuShortPos{} of six
rounds), and with 96 GPU experts and 2 or 4 requests it was \ESFourHighTwoEarlyCpuShortMed{} and
\ESFourHighFourEarlyCpuShortMed\us{} shorter in all six.
Four more launches with DRAM and PCIe counters, two per arm, reproduced the 16-request case (today's CPU step
\DiagTodayCpuMin{} to \DiagTodayCpuMax\us{} per layer, early reduction's \DiagEarlyCpuMin{} to
\DiagEarlyCpuMax\us) and showed both arms reading DRAM at the same rate while decoding (\DiagRdMin{} to
\DiagRdMax\,GB/s), which suggests that today's longer CPU step moved more data rather than the same data more slowly.
More distinct experts per step would do that, but the router's choices are not fixed per arm: the greedy outputs of
the 16 requests differed between two launches of the same arm in \DiagWithinDiffMin{} or \DiagWithinDiffMax{} requests
and between the arms in \DiagCrossDiffMin{} to \DiagCrossDiffMax.
With the routing fixed (session R), early reduction's CPU step was within \RepEarlyCpuDiffAbsMax\us{} per layer of
today's in the median at every batch size, against differences of up to \BigCpuDiffMax\us{} in session Q with the
model's routing, so the routing, not the delivery, is the likely cause; in sessions S, X and Q we count only the saving
outside the CPU step as early reduction's gain (the
``rest'' rows of Table~\ref{tab:s} and the dashed lines of Figure~\ref{fig:s}), as a share of today's whole step.
A launch's CPU step per layer is the median over the proxy's windows of that batch size (the six of the batch-1
phase, which include the two timed prompts, and three for each larger batch; in sessions Q and R, the windows of the
composition that every launch has, Section~\ref{sec:e2e}); taking their mean instead moves the
median saving outside the CPU step by at most \RestMeanDiffOneMax{} points at batch size 1 and \RestMeanDiffMax{} in any
of the \RestMeanCells{} cells.
This is not a conservative choice in every cell, since the CPU-step difference goes both ways: on the first host with
96 GPU experts at batch size 1 the whole step shortened by \ESFourHighOneEarlyMed\% and the rest by
\ESFourHighOneEarlyRestPctRMed\%, and with 24 GPU experts and 16 requests by \ESFourLowSixteenEarlyMed{} and
\ESFourLowSixteenEarlyRestPctRMed\%; Table~\ref{tab:s} gives both for every cell, and Table~\ref{tab:ci}
(Appendix~\ref{app:ci}) their means with 95\% intervals, which are narrower for the rest in every cell.
The same counters confirm the hand-off's design: while decoding, the GPUs read \DiagPciToday\,MB/s of host memory
under today's order, rank~0's read of the CPU output, and \DiagPciEarly\,MB/s under early reduction.

\paragraph{Micro-batches, bounded.}
Two micro-batches of $b/2$ requests whose CPU steps overlap each other's GPU work would take at least
$\max(2C_{b/2}, 2R_{b/2})$ per step, where $C_b$ is today's 48 CPU steps with $b$ requests and $R_b$ the rest of its
step, against today's $C_b+R_b$; this ideal ignores the pipeline's dependencies between layers and needs a graph per
micro-batch.
With Table~\ref{tab:s}'s medians, at 2 requests it is up to \ESPipeTwoMax\% shorter than today's step on the first host
and \EXPipeTwoMax\% on the second, against early reduction's measured \SAllTwoEarlyMin--\SAllTwoEarlyMax\% there; with 4 to 16 requests it is at most
\ESPipeBigMax\% shorter on the first host, and on the second at most 4\% in \EXPipeBigSmallN{} of \EXPipeBigN{}
configurations and batch sizes and up to \EXPipeBigMax\% in the others, as the CPU step grows less than linearly with
the batch and two half-batch steps take longer than one.
A pipeline could thus beat early reduction at 2 requests and on the second host's shorter CPU steps; it cannot split
batch size 1, and where the CPU dominates it overlaps each micro-batch's all-reduce with the other's CPU step, so
early reduction would add to it only where the GPU branch is the longer.
We have not built it for the hybrid layer.

\paragraph{Clocks.}
The two arms' mean clocks over the measured windows differed by at most \ESClkKtDiffMax\,MHz on the expert cores
and \ESClkUncDiffMax\,MHz in the uncore on the first host, and by \EXClkKtDiffMax{} and \EXClkUncDiffMax\,MHz on the
second, in every configuration and batch size; the expert cores ran at about \ESFourLowOneTodayKtMhz{} and
\EXFourLowOneTodayKtMhz\,MHz.
The proxy's core, which polls and writes the CPU output, is not pinned to a clock either; its mean clock differed
between the arms by up to \ESClkPxDiffMax{} and \EXClkPxDiffMax\,MHz, and the correlation of that difference with the
saving outside the CPU step over all cells and rounds had Pearson coefficients of \ESPxCorr{} and \EXPxCorr{}
(\ESPxCorrN{} and \EXPxCorrN{} pairs).
Nor did the expert cores' clock difference go with the CPU-step difference (Pearson coefficients of \ESKtCorr{} and
\EXKtCorr{} over \ESKtCorrN{} and \EXKtCorrN{} pairs), so the clocks do not explain the CPU-step differences.
Today's CPU step varied between rounds by \ESCpuSpreadBigMin{} to \ESCpuSpreadBigMax\us{} per layer with 8 and 16
requests on the first host and \EXCpuSpreadBigMin{} to \EXCpuSpreadBigMax\us{} on the second.
In sessions Q and R the arms' mean clocks differed by at most \BigClkKtDiffMax{} and \RepClkKtDiffMax\,MHz on the
expert cores and \BigClkUncDiffMax{} and \RepClkUncDiffMax\,MHz in the uncore.
The proxy's core (the kernel's current-frequency reading) settled in each launch either low or high at batch size 1,
from \PxOneMin{} to \PxOneMax\,MHz in the mean over both arms: below 2.2\,GHz in \BigPxLowEarly{} of
\BigPxNEarly{} launches of early reduction and \BigPxLowToday{} of \BigPxNToday{} of today's order in session Q, and in
\RepPxLowEarly{} of \RepPxNEarly{} and \RepPxLowToday{} of \RepPxNToday{} in session R, so that early reduction's
mean reading less today's was \BigOnePxDiff\,MHz in session Q and \RepOnePxDiff\,MHz in session R; we have not found
what sets it.

\paragraph{Further configurations of sessions S and X.}
With 96 GPU experts the CPU step is shorter: \ESFourHighOneTodayCpu{} and \EXFourHighOneTodayCpu\us{} per layer at
batch size 1 on the two hosts, against \ESFourLowOneTodayCpu{} and \EXFourLowOneTodayCpu\us{} with 24.
On the second host it halves; on the first it barely changes, for a reason we have not found
(Section~\ref{sec:limits}).
On the second host it is then short enough that the GPU branch may be as long, the in-between regime of
Section~\ref{sec:model}, where the saving lies between $t_d$ and $t_a+t_d$; early reduction saved \EXFourHighOneEarlyRestMed\us{} per layer outside the
CPU step there and shortened the token by \EXFourHighOneEarlyMed\% (\ESFourHighOneEarlyRestMed\us{} and
\ESFourHighOneEarlyMed\% on the first host, where the CPU step is still the longer branch).
We do not give the all-reduce's cost for this cell on the second host, since the other arm's routing changes the GPU
branch as well.
With 2 to 8 requests the step was \EXFourHighTwoEarlyMed, \EXFourHighFourEarlyMed{} and \EXFourHighEightEarlyMed\%
shorter on the second host (\ESFourHighTwoEarlyMed, \ESFourHighFourEarlyMed{} and \ESFourHighEightEarlyMed\% on the
first).
On two GPUs, one per socket, whose all-reduce is shorter (\ScTaTwoOne{} against \ScTaFourOne\us{} for one token in the
microbenchmark), the gain was \ESTwoOneEarlyMed{} and \EXTwoOneEarlyMed\% at batch size 1 and \ESTwoEightEarlyMed{}
and \EXTwoEightEarlyMed\% with 8 requests.
With 16 requests on four GPUs and 24 GPU experts the saving outside the CPU step is gone on the first host
(\ESFourLowSixteenEarlyRestMed\us{} per layer) and small on the second (\EXFourLowSixteenEarlyRestMed\us), as the
proxy's writes reach $t_a+t_d$; this is where the adaptive switch falls back to today's order.

\paragraph{Serving: further results.}
GSM8K ran with \code{sgl-eval run gsm8k --num-examples 200 --num-threads 16 --max-tokens 1024 --temperature 0.7
--top-p 0.8 --chat-template-kwarg enable\_thinking=false}, top-k 20 coming from the model's generation config.
Session V used GPUs 0 and 3 on one socket and 4 and 5 on the other (session X used 1, 3, 4 and 5), and the first
round's launch of today's order was run again after the last round.
At 2 requests per second, with about \VMidInflight{} requests in flight and more of them waiting behind other
requests' prefills,
early reduction shortened the median inter-token latency by \VMidItlEarlyDiffMed\% (\VMidItlEarlyDiffMin{} to
\VMidItlEarlyDiffMax\%), but the time per output token changed by \VMidTpotEarlyDiffMin{} to
\VMidTpotEarlyDiffMax\% and the time to first token by
\VMidTtftEarlyDiffMin{} to \VMidTtftEarlyDiffMax\%, so these runs do not resolve a difference there.
The 99th percentile of the inter-token latency changed by \VMidItlPEarlyDiffMin{} to \VMidItlPEarlyDiffMax\% with early
reduction at this rate.
The median time to first token was about three times longer at 0.5 than at 2 requests per second in every arm and
round (\VLowTtftToday{} against \VMidTtftToday\ms{} for today's order); we have not found the cause, and idle-state
effects in the prefill at the lower rate are one candidate.
On two GPUs of the first host, with the two-GPU build of session B (Appendix~\ref{app:earlier}), the same evaluation
scored \AccEarly\% with early reduction, \AccJoin\% with host reduction and \AccGiar\% with today's order; one run each
on four GPUs with 24 GPU experts scored \AccSEarly\% with early reduction, \AccSAdapt\% with the adaptive switch and
\AccSToday\% with today's order on the second host, with the end-to-end build on session X's GPUs, and
\AccFourEarly\% and \AccFourGiar\% with early reduction and today's order on the first host in session D.

\section{The main comparison in full}
\label{app:ci}

\begin{table*}[t]\centering\footnotesize\setlength{\tabcolsep}{3pt}
\caption{End to end, Qwen3-30B-A3B: today's order (rank 0 adds the CPU output, then the all-reduce) against
early reduction and the adaptive switch (early reduction up to 4 tokens, today's order above), all with
16-byte copies in the hand-off's kernels. Today: ms per output token at batch 1 (mean of a math and a general
prompt, 128 tokens each) and per decode step with 2 to 16 concurrent requests, median of six rounds. Early,
adaptive: how much shorter than today in the same round (\%), median, with the number of rounds out of six in
which it was shorter. Rest: the part of the early gain outside the CPU expert step (today's minus early
reduction's time outside 48 CPU steps, \% of today's time), the part we count as its gain. CPU: the CPU
expert step per MoE layer under today's order (\textmu s). AR: the MoE
all-reduce's cost on the critical path, today minus today without it (\textmu s per layer outside the CPU step,
median of three rounds; not given with 96 GPU experts at batch 1 on the second host, where the CPU step is
about as long as the GPU branch and that arm's other routing changes the GPU work). 24 or 96: GPU experts per
layer, of 128.}
\label{tab:s}
\begin{tabular}{@{}llrrrrr@{\hspace{8pt}}rrrrr@{}}
\toprule
& & \multicolumn{5}{c}{Xeon 6980P} & \multicolumn{5}{c}{Xeon 8592+}\\
\cmidrule(lr){3-7}\cmidrule(l){8-12}
configuration & & 1 & 2 & 4 & 8 & 16 & 1 & 2 & 4 & 8 & 16\\
\midrule
4 GPUs, 24 & today, ms & 13.29 & 19.50 & 27.37 & 40.11 & 51.27 & 11.40 & 17.68 & 25.23 & 38.13 & 50.73\\
 & early, \% & 4.4 (6) & 3.2 (6) & 1.5 (6) & $-$0.1 (3) & $-$1.1 (2) & 5.5 (6) & 5.0 (6) & 3.4 (6) & 1.9 (6) & 2.8 (6)\\
 & early, rest, \% & 4.3 (6) & 3.9 (6) & 2.2 (6) & 1.2 (6) & $-$0.2 (1) & 5.9 (6) & 4.6 (6) & 3.0 (6) & 1.7 (6) & 0.2 (6)\\
 & adaptive, \% & 5.4 (6) & 3.6 (6) & 2.6 (6) & 0.1 (3) & $-$0.1 (3) & 5.7 (6) & 4.4 (6) & 3.6 (6) & $-$0.6 (2) & $-$0.5 (1)\\
 & adaptive, rest, \% & 4.6 (6) & 3.4 (6) & 2.2 (6) & $-$0.1 (2) & $-$0.1 (0) & 6.1 (6) & 4.9 (6) & 3.0 (6) & $-$0.1 (1) & $-$0.1 (1)\\
 & CPU, \textmu s & 174 & 292 & 450 & 702 & 918 & 132 & 252 & 405 & 658 & 902\\
 & AR, \textmu s & 12.3 & 14.9 & 16.0 & 18.4 & 18.1 & 15.1 & 20.1 & 17.8 & 19.2 & 20.7\\
\addlinespace
4 GPUs, 96 & today, ms & 12.76 & 16.91 & 19.73 & 22.90 & 26.79 & 8.81 & 12.05 & 14.31 & 19.13 & 23.34\\
 & early, \% & 2.8 (6) & 6.7 (6) & 4.2 (6) & 1.2 (6) & $-$0.9 (1) & 2.2 (6) & 6.0 (6) & 4.3 (6) & 3.1 (6) & 0.8 (5)\\
 & early, rest, \% & 4.0 (6) & 4.4 (6) & 3.0 (6) & 1.8 (6) & $-$0.5 (1) & 1.6 (6) & 6.0 (6) & 4.7 (6) & 3.2 (6) & 0.9 (6)\\
 & adaptive, \% & 3.8 (5) & 5.7 (6) & 4.6 (6) & $-$0.5 (3) & $-$0.3 (3) & 2.4 (6) & 5.7 (6) & 4.1 (6) & $-$0.5 (2) & $-$0.2 (2)\\
 & adaptive, rest, \% & 4.1 (6) & 4.1 (6) & 3.1 (6) & $-$0.1 (2) & $-$0.3 (2) & 1.8 (6) & 6.4 (6) & 4.8 (6) & 0.0 (2) & $-$0.1 (2)\\
 & CPU, \textmu s & 155 & 236 & 289 & 343 & 407 & 61 & 131 & 171 & 257 & 321\\
 & AR, \textmu s & 8.5 & 10.2 & 16.5 & 16.9 & 17.7 & -- & 14.5 & 18.7 & 21.7 & 25.3\\
\addlinespace
2 GPUs, 24 & today, ms & 14.42 & 20.23 & 28.42 & 41.30 & 50.88 & 12.41 & 18.54 & 26.12 & 39.27 & 49.02\\
 & early, \% & 3.0 (6) & 2.1 (6) & 2.0 (6) & 1.2 (6) & $-$0.9 (1) & 4.5 (6) & 3.3 (6) & 3.2 (6) & 1.6 (6) & 0.5 (5)\\
 & early, rest, \% & 2.6 (6) & 2.1 (6) & 1.6 (6) & 1.0 (6) & 0.4 (6) & 4.3 (6) & 2.9 (6) & 2.3 (6) & 1.5 (6) & 0.5 (6)\\
 & CPU, \textmu s & 175 & 290 & 452 & 702 & 909 & 132 & 251 & 401 & 657 & 870\\
\bottomrule
\end{tabular}
\end{table*}

\begin{table}[t]\centering\footnotesize\setlength{\tabcolsep}{3pt}
\caption{Early reduction against today's order in sessions S and X (Table~\ref{tab:s}): mean over the six rounds $\pm$ the half-width of its 95\% $t$ interval, in \% of today's step, for the whole step and outside the CPU step (rest); configurations by GPU count and GPU experts per layer.}
\label{tab:ci}
\begin{tabular}{@{}llrrrr@{}}
\toprule
 & & \multicolumn{2}{c}{first host (S)} & \multicolumn{2}{c}{second host (X)}\\
\cmidrule(lr){3-4}\cmidrule(l){5-6}
GPUs, exp. & batch & whole & rest & whole & rest\\
\midrule
4, 24 & 1 & 4.8\,$\pm$\,2.3 & 4.3\,$\pm$\,0.3 & 5.7\,$\pm$\,0.9 & 5.8\,$\pm$\,0.8\\
 & 2 & 3.5\,$\pm$\,1.7 & 3.8\,$\pm$\,0.3 & 5.1\,$\pm$\,0.8 & 4.7\,$\pm$\,0.4\\
 & 4 & 1.9\,$\pm$\,1.0 & 2.2\,$\pm$\,0.2 & 3.6\,$\pm$\,1.0 & 2.7\,$\pm$\,0.8\\
 & 8 & 0.4\,$\pm$\,1.3 & 1.2\,$\pm$\,0.1 & 2.0\,$\pm$\,0.5 & 1.8\,$\pm$\,0.2\\
 & 16 & $-$0.6\,$\pm$\,1.3 & $-$0.3\,$\pm$\,0.3 & 2.7\,$\pm$\,0.3 & 0.2\,$\pm$\,0.1\\
\addlinespace
4, 96 & 1 & 3.1\,$\pm$\,2.1 & 4.1\,$\pm$\,0.4 & 2.1\,$\pm$\,0.7 & 1.7\,$\pm$\,0.4\\
 & 2 & 7.2\,$\pm$\,1.2 & 4.5\,$\pm$\,0.5 & 6.4\,$\pm$\,1.9 & 5.9\,$\pm$\,0.9\\
 & 4 & 4.9\,$\pm$\,2.1 & 3.0\,$\pm$\,0.3 & 4.3\,$\pm$\,1.1 & 4.7\,$\pm$\,0.4\\
 & 8 & 1.9\,$\pm$\,1.9 & 1.9\,$\pm$\,0.7 & 3.2\,$\pm$\,0.6 & 3.1\,$\pm$\,0.5\\
 & 16 & $-$0.7\,$\pm$\,1.1 & $-$0.6\,$\pm$\,0.6 & 0.5\,$\pm$\,1.0 & 1.0\,$\pm$\,0.5\\
\addlinespace
2, 24 & 1 & 2.6\,$\pm$\,1.2 & 2.8\,$\pm$\,0.8 & 4.4\,$\pm$\,0.8 & 4.4\,$\pm$\,0.7\\
 & 2 & 1.9\,$\pm$\,1.0 & 2.1\,$\pm$\,0.3 & 3.3\,$\pm$\,1.3 & 2.8\,$\pm$\,0.5\\
 & 4 & 1.8\,$\pm$\,0.5 & 1.5\,$\pm$\,0.3 & 3.2\,$\pm$\,0.3 & 2.2\,$\pm$\,0.1\\
 & 8 & 1.2\,$\pm$\,0.4 & 1.0\,$\pm$\,0.1 & 1.7\,$\pm$\,0.2 & 1.5\,$\pm$\,0.1\\
 & 16 & $-$0.8\,$\pm$\,0.7 & 0.3\,$\pm$\,0.1 & 0.4\,$\pm$\,0.3 & 0.5\,$\pm$\,0.1\\
\bottomrule
\end{tabular}
\end{table}

Table~\ref{tab:ci} gives, for every cell of Table~\ref{tab:s}, the mean of early reduction's gain over the six rounds
and the half-width of its 95\% $t$ interval, for the whole step and for the part outside the CPU step.

\section{Further microbenchmark results}
\label{app:micro2}

\begin{table*}[t]\centering\footnotesize\setlength{\tabcolsep}{4pt}
\caption{Delivery variants on six GPUs with a stand-in attention all-reduce per layer (recorded graphs,
oneCCL, one session): host threads (proxy + helpers, or proxy + reducer + peers), how they wait, their busy
cores with a 100\us{} CPU step (CPU time over wall time, mean over the tokens and the GPU work), and the
saving over today's order in \us{} per layer with a 100\us{} CPU step (range over the GPU work) and,
for 16 tokens, with no CPU step and no GPU work. For one token the claimed helpers take no GPU but still wake for every
CPU step (Section~\ref{sec:scale}).}
\label{tab:cost}
\begin{tabular}{@{}llrrrrr@{}}
\toprule
&&& & \multicolumn{2}{c}{CPU 100\us, $T$ =} & CPU 0\\ \cmidrule(lr){5-6}
design & threads & wait & cores & 4 & 16 & 16\\
\midrule
today's order & 1 & -- & 1.00 & -- & -- & --\\
early, proxy alone & 1 & -- & 1.00 & 12.2--14.0 & 1.4--2.6 & 1.4\\
static, GPUs' sockets & 1+5 & spin & 6.00 & 16.5--18.2 & 7.1--10.2 & 11.1\\
static, proxy socket & 1+5 & spin & 6.00 & 17.3--20.0 & 16.5--17.9 & 18.1\\
claimed & 1+5 & spin & 6.00 & 16.3--20.0 & 16.6--17.6 & 17.9\\
claimed & 1+2 & spin & 3.00 & 15.5--17.0 & 12.0--13.7 & 11.9\\
claimed & 1+1 & spin & 2.00 & 13.3--14.9 & 8.3--10.0 & 9.2\\
claimed & 1+5 & sleep & 2.11 & 17.4--20.0 & 16.4--18.2 & 13.1\\
claimed & 1+2 & sleep & 1.45 & 16.4--17.8 & 13.6--14.8 & 9.7\\
claimed & 1+1 & sleep & 1.24 & 14.0--15.4 & 9.2--10.2 & 5.9\\
host reduction & 1+1+5 & spin & 7.00 & $-$4.7 to 12.2 & $-$76.7 to 1.3 & $-$66.6\\
\bottomrule
\end{tabular}
\end{table*}

\begin{table}[t]\centering\footnotesize\setlength{\tabcolsep}{2.4pt}
\caption{The two simpler deliveries (session Y, first host, recorded graphs, oneCCL, a stand-in attention
all-reduce per layer, mean of two mirrored repetitions): CPU step longer ($t_c=100$\us, no GPU work), \us{}
per layer. Today: today's order; the other columns are savings against it. Early: early reduction, proxy
alone; helpers: with claimed delivery and one sleeping helper per other GPU. Broadcast: early all-reduce, then rank~0
reads $c$ from host memory and a second all-reduce broadcasts it. Pull: every GPU reads $c$ from its own
process's host memory after the early all-reduce, each with its own stand-in CPU step, a lower bound. Copy:
getting $c$ from the CPU-expert process into the other processes' memory on the CPU (one copier per other GPU,
release to the last copier's word, median). Pull + copy: the pull bound less the copy.}
\label{tab:alt}
\begin{tabular}{@{}rrrrrrrrr@{}}
\toprule
& & & \multicolumn{2}{c}{early} & & & &\\
\cmidrule(lr){4-5}
GPUs & tok. & today & proxy & helpers & bcast & pull & copy & pull+copy\\
\midrule
2 & 1 & 125.3 & 7.8 & 7.9 & $-$0.3 & 9.2 & 3.0 & 6.1\\
2 & 4 & 128.5 & 6.8 & 7.1 & $-$1.7 & 9.1 & 7.1 & 2.0\\
2 & 16 & 139.2 & 3.6 & 4.9 & 0.2 & 12.1 & 28.5 & $-$16.4\\
\addlinespace
4 & 1 & 133.9 & 10.9 & 10.2 & $-$1.4 & 13.1 & 3.8 & 9.2\\
4 & 4 & 141.2 & 10.1 & 12.2 & $-$1.8 & 15.6 & 7.5 & 8.1\\
4 & 16 & 149.3 & $-$5.3 & 15.1 & 1.1 & 17.9 & 30.6 & $-$12.7\\
\addlinespace
6 & 1 & 143.6 & 15.3 & 14.8 & 0.0 & 17.9 & 3.7 & 14.3\\
6 & 4 & 152.8 & 12.5 & 18.5 & $-$1.8 & 20.8 & 7.5 & 13.3\\
6 & 16 & 157.7 & $-$15.1 & 17.9 & $-$1.2 & 20.5 & 23.7 & $-$3.2\\
\bottomrule
\end{tabular}
\end{table}

\begin{table}[t]\centering\small\setlength{\tabcolsep}{3pt}
\caption{Design steps: recorded graphs, 4 tokens, 4096-column stand-in GPU work, \us{} per layer (median of
100 replays, one run, with the device check of every layer on, except in the hand-off-only reference). Last
column: rank 1's cross-socket copy of its 16\,KB partial.}
\label{tab:ablate}
\begin{tabular}{@{}lrrr@{}}
\toprule
 & $t_c=0$ & $t_c=50$ & copy\\
\midrule
hand-off + oneCCL (today) & 48.0 & 78.8 & --\\
hand-off + symm. & 46.5 & 77.3 & --\\
host: two proxies via shared memory & 74.6 & 91.4 & 10.8\\
host: reduce after the CPU experts & 53.8 & 73.2 & 2.1\\
host reduction (reducer thread) & 54.4 & 69.0 & 2.1\\
host reduction, ordinary stores & 60.6 & 69.1 & 9.1\\
early, oneCCL & 46.1 & 70.8 & --\\
early, symm. & 44.4 & 70.8 & --\\
hand-off only (reference) & 35.4 & 66.9 & --\\
\bottomrule
\end{tabular}
\end{table}

\paragraph{Design steps.}
Table~\ref{tab:ablate} shows how the host reduction got to its final form and where early reduction stands.
A first version with one proxy per rank, meeting in shared memory, crossed the socket boundary twice per layer and
was slower than today's order (\AblPairedFifty{} against \AblTodayFifty\us{} at $t_c=50$\us).
Letting rank 0's proxy sum the partials after the CPU experts puts the whole reduction behind them
(\AblNoRedFifty\us); the reducer thread hides it (\AblJoinFifty\us).
With no CPU step, the reducer thread is no faster (\AblJoinZero{} against \AblNoRedZero\us), and neither variant
beats today's order (\AblTodayZero\us).
Ordinary stores make the cross-socket copy \PlainCopyUs{} instead of \NtCopyUs\us; the difference is hidden behind
a 50\us{} CPU step and exposed without one (\AblPlainZero{} against \AblJoinZero\us).
Early reduction needs none of these steps and measures \AblEarlyZero{} and \AblEarlyFifty\us, against
\AblTodayZero{} and \AblTodayFifty\us{} for today's order; at $t_c=50$\us{} host reduction is ahead of it
(\AblJoinFifty\us).
The table is one run with the device check of every layer on, except in the hand-off-only reference, so its rows
compare with each other but not with Table~\ref{tab:grid}.
An earlier session of the same configurations, with one CPU-output buffer, agreed with this one within
\RepeatMaxPct\% for every row except the first design, which crosses the socket boundary twice and varied by
\RepeatPairedPct\%.

\begin{table}[t]\centering\small
\caption{Eager execution, 4 tokens, no stand-in GPU work, \us{} per layer (median of 25 runs, mean of two
repetitions).}
\label{tab:eager}
\begin{tabular}{@{}lrrr@{}}
\toprule
$t_c$ (\textmu s) & 0 & 25 & 100\\
\midrule
hand-off only & 23.7 & 41.3 & 117.2\\
+ oneCCL & 45.4 & 49.6 & 125.6\\
+ symm. one-shot & 77.8 & 77.8 & 125.6\\
early (symm.) & 85.0 & 87.2 & 119.6\\
join & 33.7 & 41.7 & 119.2\\
\bottomrule
\end{tabular}
\end{table}

\paragraph{Eager execution and other collectives.}
Without a graph the all-reduce costs more, and host reduction is \EagerWinMin--\EagerWinMax\% faster than today's
order with the better of the two all-reduces SGLang uses on XPU (oneCCL and the symmetric-memory one-shot) in the grid's configurations where it hides its reduction
(Table~\ref{tab:eager} shows 4 tokens).
Without a graph early reduction helps only after long CPU steps or with 16 tokens.
In the second session, with oneCCL in both, eager early reduction was \EagerCclSlowMin--\EagerCclSlowMax\us{} per
layer slower than eager today's order in \EagerCclSlowN{} of the \NumCfg{} configurations, all with 1 or 4 tokens and a
CPU step of at most 25\us, and \EagerCclFastMin--\EagerCclFastMax\us{} faster in the other \EagerCclFastN, among them
every configuration with 16 tokens or a 100\us{} CPU step.
With the symmetric-memory one-shot it takes \EagerEarlyZero\us{} per layer with no CPU step, against
\EagerTodayZero\us{} for today's order with the better of the two (Table~\ref{tab:eager}); the same eager session
also timed a third all-reduce that SGLang does not use on XPU, which we leave out.
SGLang runs short prefills through this path eagerly; at the largest difference we measured, a 48-layer prefill
would take \EagerCclPrefillMs\ms{} longer.
Intel SHMEM~\cite{ishmem,ishmemsrc} reaches GPUs in the same host through the same IPC mappings, with GPU loads
and stores, and uses its host proxy for other hosts; we found no mechanism in it that would replace the host's
stores into every GPU.

\begin{table}[t]\centering\footnotesize\setlength{\tabcolsep}{3pt}
\caption{The hand-off's copies, element-wise against 16-byte, on two GPUs on one socket (recorded graphs, oneCCL,
\us{} per layer, four sessions in ABBA order). Hand-off: the hand-off-only time minus the floor's and the stand-in's
CPU step, with no CPU step and no GPU work. Other rows: 16 tokens and a 100\us{} CPU step; layers with 8192-column
GPU work; saving over today's order, range over the GPU work; writes of $c$: the proxy's writes of the CPU output in
early reduction ($t_o$ without the completion words), mean or range over the runs. Absolute times do not compare with
Tables~\ref{tab:floor}--\ref{tab:eager}, whose two GPUs sit one per socket.}
\label{tab:vc}
\begin{tabular}{@{}lrr@{}}
\toprule
 & element-wise & 16-byte\\
\midrule
hand-off, 1 token & \VcHandOneE & \VcHandOneV\\
hand-off, 4 tokens & \VcHandFourE & \VcHandFourV\\
hand-off, 16 tokens & \VcHandSixteenE & \VcHandSixteenV\\
\addlinespace
today's order, layer & \VcTodaySixteenE & \VcTodaySixteenV\\
early reduction, layer & \VcEarlySixteenE & \VcEarlySixteenV\\
early reduction's saving & \VcEarlySaveEMin--\VcEarlySaveEMax & \VcEarlySaveVMin--\VcEarlySaveVMax\\
writes of $c$ & \VcWrSixteenE & \VcWrSixteenVMin--\VcWrSixteenVMax\\
\bottomrule
\end{tabular}
\end{table}

\paragraph{The hand-off's copies.}
The dispatch kernel copies $x$ into host memory, and today's add reads $c$ from it, one 2-byte element per
work-item; moving 16 bytes per work-item in both kernels shortens the hand-off at every token count
(Table~\ref{tab:vc}).
With 16 tokens the element-wise hand-off costs about four times the all-reduce (\VcHandSixteenE{} against
\ScTaTwoSixteen\us, Table~\ref{tab:scale}), so it, not the all-reduce, is the larger overhead at that size.
With 16 tokens and a 100\us{} CPU step the 16-byte copies shorten the layer of the hand-off alone, today's order and
early reduction by \VcSixteenGainMin--\VcSixteenGainMax\us, but early reduction's saving shrinks; for 1 and 4
tokens it does not.
The smaller saving goes with longer writes of $c$ by the proxy after the wider dispatch kernel, for a reason we have
not found (Appendix~\ref{app:copies}).

\begin{table}[t]\centering\footnotesize\setlength{\tabcolsep}{3pt}
\caption{The proxy's writes of the CPU output for 16 tokens in early reduction with the proxy alone ($t_o$ without
the completion words), \us{} per layer, mean over the GPU work and the repetitions (two-GPU 16-byte entry: range).
Delivery: the sessions of Table~\ref{tab:cost} and Figure~\ref{fig:scale}; repeats: four more repetitions on the
final build; copy width: four sessions that compare the copy widths, on four GPUs with the stand-in attention
all-reduce and on two GPUs on one socket (Table~\ref{tab:vc}). $^{*}$Mean over both copy widths.}
\label{tab:anom}
\begin{tabular}{@{}rlrrr@{}}
\toprule
 & & \multicolumn{2}{c}{CPU 100\us} & CPU 170\us\\ \cmidrule(lr){3-4}\cmidrule(l){5-5}
GPUs & sessions & element-wise & 16-byte & element-wise\\
\midrule
2 & delivery & \CoTwoWrSixteen & -- & \CoTwoWrSixteenLong\\
2 & copy width & \VcWrSixteenE & \VcWrSixteenVMin--\VcWrSixteenVMax & --\\
\addlinespace
4 & delivery & \CoFourWrSixteen & -- & \CoFourWrSixteenLong\\
4 & repeats & \CoRpFourWr & -- & \CoRpFourWrLong\\
4 & copy width & \CoVqEWrSixteen & \CoVqVWrSixteen & \CoVqWrSixteenLong$^{*}$\\
\addlinespace
6 & delivery & \CoSixWrSixteen & -- & \CoSixWrSixteenLong\\
6 & repeats & \CoRpSixWr & -- & \CoRpSixWrLong\\
\bottomrule
\end{tabular}
\end{table}

\paragraph{Host writes after longer CPU steps.}
Table~\ref{tab:anom} gives the proxy's writes of the CPU output for 16 tokens under each condition we measured.
After 170\us{} CPU steps, close to the end-to-end CPU step at batch size 1, they took up to \CoWrLongRatioMax{} times
as long as after 100\us{} steps on four and six GPUs, but not for 4 tokens; on two GPUs they were slower only after
the longest step of the two-GPU sweep, \CrossBehindCpu\us{} (Section~\ref{sec:micro}).
With 16-byte copies in the hand-off's kernels they were slower already after 100\us{} steps, on two GPUs and on four,
where they took as long as after 170\us{} steps; on two GPUs the wider dispatch kernel alone has this effect
(Section~\ref{sec:micro}).
Appendix~\ref{app:anomalies} gives the repetitions.
For 16 tokens, early reduction with the proxy alone was then slower than today's order on four and six GPUs after
170\us{} steps, and on four GPUs with 16-byte copies after 100\us{} steps as well.
The helpers recover part of the loss: one sleeping helper per other GPU still saved time in every case, on six GPUs
after 170\us{} steps \CoRpSixSleepALongMin{} to \CoSixSleepASixteenLongMax\us{} per layer over two sessions,
against \CoSixSleepASixteenMin--\CoSixSleepASixteenMax\us{} after 100\us{} steps.

\paragraph{Parallel delivery: the variants.}
Fewer helpers save less, since the last GPU's writes then wait behind others (Table~\ref{tab:cost}).
For one token the writes are short and claiming costs more than the helpers gain, so the build of
Table~\ref{tab:cost}, the \emph{delivery build}, gives the helpers no GPU below two tokens, and the \emph{final build}
also lets the proxy write there as it does alone: for one token claimed delivery in the final build was within
\CoFinalOneAbsMax\us{} of the proxy alone, and from two tokens on it is the delivery build.
Static owners on the proxy's socket save as much as claimed delivery but must spin, since an owner that wakes late
delays its GPU; owners on their GPU's socket save less, since they read the CPU output from the proxy's cache across
the socket boundary.
Every checked layer result was correct and no wait timed out, also in runs without the stand-in that put GPUs a
layer behind, as the cross-layer case of Section~\ref{sec:design} needs (Appendix~\ref{app:delivery}).

\paragraph{Host cores while idle.}
When the server is idle, every thread falls back to sleeping 2\,ms after its last work: the proxy in 100\us{} naps
and, in the delivery and final builds, the claimed helpers in 1\,ms naps (static owners keep 20\us{} naps), so
that early reduction with five sleeping helpers occupies
\CoIdleSleepA{} cores while idle (\CoIdleOldSleepA{} with 20\us{} naps), against \CoIdleToday{} for today's order and
\CoIdleJoin{} for host reduction.

\paragraph{Host cores in detail.}
A polling thread costs a core (Table~\ref{tab:cost}): today's order and early reduction by the proxy alone occupy one, host
reduction \CoSixJoinCores{} on six GPUs, and five spinning helpers add five.
Five sleeping helpers bring the total to \CoSixSleepACores{} cores with a 100\us{} CPU step (mean over 1, 4 and 16
tokens; \CoSixSleepACoresSixteen{} for 16 tokens), \CoSixSleepHelperPct\%
of a core each, and to \CoSixSleepACoresLong{} with a 170\us{} step (\CoSixSleepHelperLongPct\%), close to the
end-to-end CPU step; with no CPU step their naps cost \CoSixSleepHelperNoCpuPct\% of a core each.
For one token, where the final build gives them no GPU, they still wake for every CPU step, and the total is
\CoFinalSleepAOneCores{} cores.
On our host the CPU experts run on 120 of 256 cores (Section~\ref{sec:e2e}), so even the spinning designs leave
most cores free; what the helpers cost is mostly cores that other work on the host could use.

\paragraph{The simpler deliveries in detail.}
Session Y runs early reduction with the proxy alone and with one sleeping helper per other GPU (Table~\ref{tab:alt}).
In the first simpler delivery, rank~0's GPU reads $c$ from host memory as today's add does, and a second all-reduce, the collective
SGLang records into its graphs on XPU, broadcasts it.
That puts a collective back after the CPU step: with the CPU step longer it saved \AltBcastSaveMin{} to
\AltBcastSaveMax\us{} per layer against today's order, that is nothing, and with the GPU branch longer it was
\AltBcastGpuLongMin--\AltBcastGpuLongMax\us{} slower, since its second all-reduce then adds to the GPUs' time.
A dedicated broadcast would keep that structure, a wait and a hop between GPUs after the CPU step.
In the second, a pull, every GPU waits for $c$ in host memory and reads it itself after the early all-reduce, so the
host writes $c$ once whatever the number of GPUs.
Our prototype lets a kernel read host memory only through the driver's host allocations, which belong to one
process, so we emulate the pull: every rank runs its own stand-in CPU step, and its GPU reads $c$ from its own process's host memory
with today's wait and add.
Both arms passed the element-wise check of Section~\ref{sec:micro} on two GPUs, in graph and eager execution, and no
GPU wait timed out in the session.
That is a lower bound on a pull, since it leaves out getting $c$ from the CPU-expert process to the others; it beat
early reduction with the proxy alone by \AltPullOverEarlyOneMin{} to \AltPullOverEarlyOneMax\us{} per layer for one token, and by
\AltTwoSixteenPullOverEarly, \AltFourSixteenPullOverEarly{} and \AltSixSixteenPullOverEarly\us{} for 16 tokens on two,
four and six GPUs, where the proxy's writes grow with both.
Here the missing step is a copy by a thread in each other rank's process, and on the CPU alone that copy, from the
release of $c$ to the last copier's word, took \AltCopyOneMin--\AltCopyOneMax\us{} for one token and
\AltCopySixteenMin--\AltCopySixteenMax\us{} for 16 (the cheaper of a cached and a non-temporal writer; one copier
on the writer's socket took \AltCopySameSocketOne{} and \AltCopySameSocketSixteen\us), most of it moving the lines
$c$ was just written to between cores and sockets.
With that copy a pull beat the better of the two pushes in \AltPullCopyWinsHelp{} of the nine configurations; with 16
tokens the sleeping helpers saved \AltFourSixteenHelpSave{} and \AltSixSixteenHelpSave\us{} per layer on four and six
GPUs, close to the pull bound's \AltFourSixteenPullSave{} and \AltSixSixteenPullSave\us.
In our prototype, then, the host's stores are the cheaper delivery, with the proxy alone at the batch sizes where early
reduction gains end to end and with helpers for 16 tokens.
A run without the stand-in attention all-reduce gave the same picture: the broadcast saved \AltNoAttnBcastSaveMin{} to
\AltNoAttnBcastSaveMax\us{}, and the pull bound beat the proxy alone by \AltNoAttnPullOverEarlyOneMin--\AltNoAttnPullOverEarlyOneMax\us{}
for one token.

\section{Microbenchmark details}
\label{app:micro}

\begin{table*}[t]\centering\small\setlength{\tabcolsep}{4.5pt}
\caption{Recorded graphs, 48 layers, \us{} per layer (mean of two mirrored repetitions of the median of 100
replays, all modes in one session). $t_c$: CPU step, never shorter than the stand-in's write of its output (\StandOne, \StandFour{} and \StandSixteen\us{} for 1, 4 and 16 tokens); GPU work: stand-in matrix product ($n=8192$) or none.
Best AR: the faster of hand-off + oneCCL and hand-off + symm. Early: the faster of the two early reductions.
Bold, early: its CPU branch is the longer one ($t_c+t_o\ge t_g+t_a$); host: host reduction, bold: the CPU branch also hides the
host's sum ($t_c+t_o\ge t_g+\max(t_a,t_r)$); terms of Section~\ref{sec:model} from this session, $t_o$ from each
configuration's early run, $t_d$ from Table~\ref{tab:model}.}
\label{tab:grid}
\begin{tabular}{@{}rrlrrrrrrrrr@{}}
\toprule
 & & & & & \multicolumn{2}{c}{today's order} & \multicolumn{2}{c}{early} & & \multicolumn{2}{c}{vs best AR}\\
\cmidrule(lr){6-7}\cmidrule(lr){8-9}\cmidrule(l){11-12}
tokens & $t_c$ & GPU work & floor & hand-off only & oneCCL & symm & oneCCL & symm & host & early & host\\
\midrule
1 & 0 & none & 1.9 & 11.0 & 19.2 & 18.6 & 16.9 & 15.9 & 18.9 & $-$15\% & $+$1\%\\
1 & 0 & yes & 80.7 & 88.4 & 98.4 & 96.9 & 97.9 & 96.6 & 98.7 & $-$0.4\% & $+$2\%\\
1 & 25 & none & 1.9 & 34.5 & 42.7 & 41.9 & 35.6 & 35.5 & 35.4 & \textbf{$-$15\%} & \textbf{$-$15\%}\\
1 & 25 & yes & 80.8 & 88.3 & 98.4 & 96.9 & 98.0 & 96.5 & 98.8 & $-$0.4\% & $+$2\%\\
1 & 100 & none & 1.9 & 109.5 & 117.8 & 117.0 & 110.6 & 110.5 & 110.4 & \textbf{$-$6\%} & \textbf{$-$6\%}\\
1 & 100 & yes & 80.6 & 109.6 & 118.7 & 118.3 & 110.8 & 110.7 & 111.4 & \textbf{$-$6\%} & \textbf{$-$6\%}\\
\addlinespace
4 & 0 & none & 1.9 & 22.1 & 31.4 & 30.4 & 24.3 & 23.3 & 33.6 & $-$23\% & $+$11\%\\
4 & 0 & yes & 81.3 & 96.5 & 107.6 & 106.2 & 106.2 & 104.8 & 119.8 & $-$1\% & $+$13\%\\
4 & 25 & none & 1.9 & 41.3 & 50.5 & 49.9 & 42.2 & 43.3 & 41.7 & \textbf{$-$15\%} & \textbf{$-$16\%}\\
4 & 25 & yes & 81.4 & 96.5 & 107.6 & 105.8 & 105.9 & 104.7 & 120.1 & $-$1\% & $+$13\%\\
4 & 100 & none & 1.9 & 117.2 & 126.4 & 125.6 & 119.4 & 119.4 & 119.2 & \textbf{$-$5\%} & \textbf{$-$5\%}\\
4 & 100 & yes & 81.1 & 117.3 & 127.6 & 126.6 & 119.7 & 119.6 & 120.4 & \textbf{$-$6\%} & $-$5\%\\
\addlinespace
16 & 0 & none & 2.1 & 68.5 & 79.5 & 79.6 & 71.7 & 71.5 & 105.4 & \textbf{$-$10\%} & $+$33\%\\
16 & 0 & yes & 87.1 & 131.0 & 145.2 & 144.2 & 140.4 & 140.6 & 192.9 & $-$3\% & $+$34\%\\
16 & 25 & none & 2.0 & 70.6 & 81.5 & 81.8 & 73.9 & 73.6 & 105.5 & \textbf{$-$10\%} & $+$29\%\\
16 & 25 & yes & 87.1 & 131.0 & 145.2 & 144.1 & 140.1 & 140.6 & 192.9 & $-$3\% & $+$34\%\\
16 & 100 & none & 2.0 & 145.5 & 156.5 & 158.1 & 148.9 & 148.8 & 148.6 & \textbf{$-$5\%} & \textbf{$-$5\%}\\
16 & 100 & yes & 87.1 & 145.6 & 157.8 & 159.2 & 149.1 & 149.3 & 192.8 & \textbf{$-$6\%} & $+$22\%\\
\bottomrule
\end{tabular}
\end{table*}

\begin{table}[t]\centering\small\setlength{\tabcolsep}{4pt}
\caption{The all-reduce alone: 48 layers with no CPU step and no stand-in GPU work, \us{} per layer (median of
100 graph replays or 25 eager runs, mean of two repetitions). Floor: no hand-off and no communication.}
\label{tab:floor}
\begin{tabular}{@{}lrrrrrr@{}}
\toprule
 & \multicolumn{3}{c}{graph} & \multicolumn{3}{c}{eager}\\
\cmidrule(lr){2-4}\cmidrule(l){5-7}
tokens & 1 & 4 & 16 & 1 & 4 & 16\\
\midrule
floor & 1.9 & 1.9 & 2.1 & 15.0 & 13.3 & 13.3\\
oneCCL & 10.2 & 11.5 & 13.2 & 36.6 & 36.3 & 33.4\\
symm. & 9.9 & 9.9 & 13.2 & 62.3 & 61.3 & 57.8\\
\bottomrule
\end{tabular}
\end{table}

\begin{table}[t]\centering\small\setlength{\tabcolsep}{4pt}
\caption{Sweep of Figure~\ref{fig:cross} for 1, 4 and 16 tokens (8192-column stand-in GPU work, \us; $t_g$: floor with it minus floor without it).
Host reduction: its crossover with today's order, predicted ($t_g+t_r-t_a-t_d$, $t_d$ from Table~\ref{tab:model}) and measured (between the last swept CPU step at which the
host reduction is slower than the better all-reduce and the first at which it is faster; linear interpolation in parentheses).
Early: its gain over the
better all-reduce, the smallest over the sweep and the range at $t_c\ge150$.}
\label{tab:cross}
\begin{tabular}{@{}rrrrrrr@{}}
\toprule
 & & & \multicolumn{2}{c}{host-reduction crossover} & \multicolumn{2}{c}{early}\\
\cmidrule(lr){4-5}\cmidrule(l){6-7}
tokens & $t_g$ & $t_r$ & predicted & measured & least & $t_c\ge150$\\
\midrule
1 & 79 & 11 & 81 & 75--90 (77) & 0.1 & 7.3--7.6\\
4 & 79 & 25 & 93 & 90--100 (93) & 1.2 & 7.5--7.7\\
16 & 85 & 67 & 136 & 125--150 (139) & 3.0 & 3.0--8.8\\
\bottomrule
\end{tabular}
\end{table}

\paragraph{The crossover's 16-token anomaly.}
With 16 tokens and the longest CPU step of the sweep of Figure~\ref{fig:cross}, \CrossBehindCpu\us, host reduction was
\CrossBehindUs\us{} ahead of early reduction, in this session and in an earlier one.
The proxy's statistics place the difference in early reduction's writes of the CPU output, which took
\CrossBehindWriteUs\us{} at this point against \CrossNormWriteMin--\CrossNormWriteMax\us{} at every other point of
the 16-token sweep, while host reduction's writes took \CrossJoinWriteUs\us; we have not identified the cause.

\begin{table}[t]\centering\footnotesize\setlength{\tabcolsep}{3pt}
\caption{The two kernels' copy widths switched apart: two GPUs on one socket, 16 tokens, 100\us{} CPU step,
recorded graphs, oneCCL, \us{} per layer, eight sessions in mirrored order. Today's order: its layer, mean over the
GPU work; writes of $c$: the proxy's writes of the CPU output in early reduction; saving: early reduction's over
today's order, range over the GPU work.}
\label{tab:vd}
\begin{tabular}{@{}lrrr@{}}
\toprule
16-byte copies in & today's order & writes of $c$ & saving\\
\midrule
neither & \VdTodayE & \VdWrE & \VdSaveEMin--\VdSaveEMax\\
dispatch kernel only & \VdTodayD & \VdWrD & \VdSaveDMin--\VdSaveDMax\\
today's add only & \VdTodayA & \VdWrA & \VdSaveAMin--\VdSaveAMax\\
both & \VdTodayV & \VdWrV & \VdSaveVMin--\VdSaveVMax\\
\bottomrule
\end{tabular}
\end{table}

\paragraph{The hand-off's copies: sessions and kernels.}\label{app:copies}
The 16-byte build of Table~\ref{tab:vc} is otherwise the final build.
In its four sessions the same configuration differed between the two sessions of a build by a median of
\VcRepMed\us{} and at most \VcRepMax\us.
The 16-byte build passed \VcCheck{} checked layer results for 4 and 16 tokens, none wrong.
Eight more sessions in mirrored order, with a build that switches the two kernels apart, place both effects in the
dispatch kernel (Table~\ref{tab:vd}); the same configuration differed between the two sessions of a setting by a
median of \VdRepMed\us{} and at most \VdRepMax\us.
With 16-byte copies in the dispatch kernel alone, today's layer, the proxy's writes and early reduction's saving
are as with both kernels; with them in today's add alone, they are as element-wise.
Early reduction's add, which reads $c$ from device memory, stays element-wise, and the wider add of today's order
leaves $t_d$ unchanged at this resolution: early reduction's smaller saving goes with the proxy's longer writes after
the wider dispatch kernel.

\paragraph{Claimed delivery in detail.}\label{app:delivery}
After the CPU step the proxy publishes $s$ and claims GPUs in ascending order from GPU~0; helper $w$ claims downwards
from GPU $R-1-w$, wrapping, and never GPU~0; a GPU goes to whichever thread first moves its claim word from $s-1$ to
$s$, with a plain load and, if the GPU is still free, one compare-and-exchange.
Before the next CPU step overwrites the CPU output in host memory, the proxy waits until every GPU of layer $s$ is
written.
A GPU that a helper has claimed waits for that helper, and concurrent writers slow each other
(Section~\ref{sec:model}).
A helper sleeps on a timer until a margin (15\us) before the CPU step's predicted end, from a moving average of its
length that the proxy keeps, and then waits on the sequence word with \code{umwait}~\cite{intelsdm}, so it is busy
only for the end of the CPU step, its share of the writes and its wake-ups.

\paragraph{Parallel delivery: the stand-in.}
Without an attention block, rank~0 runs ahead as soon as its own GPU has $c$, which the proxy writes first.
And since the stand-in times its CPU step from the request, the proxy's wait for the helpers' writes of the previous
layer falls inside the next stand-in step, where the real CPU experts would follow it.
On six GPUs, with the first claimed build, one spinning helper then saved as much as five
(\CoNoAttnSpinOneSixteenMin--\CoNoAttnSpinOneSixteenMax{} against
\CoNoAttnSpinASixteenMin--\CoNoAttnSpinASixteenMax\us{} for 16 tokens).

\paragraph{Parallel delivery: repetitions and cores.}
The repetitions differed by a median of \CoRepMed\us{} per layer (90th percentile \CoRepPninety\us); the largest
differences, up to \CoRepMax\us, are at 16 tokens with a 170\us{} CPU step.
Every mode has its own proxy core on socket~0: cores 20--52 for the helper variants, 102 for today's order, 114 for
the proxy alone and 118 for static owners on the GPUs' sockets.
Differences between modes of about 1\us{} with 100\us{} steps, and up to \CoPlTodayLongMax\us{} with 170\us{} steps,
may therefore include the core.
Another session on the final build moved the proxy alone to core 20 and today's proxy to core 29, among the helper
variants' cores.
With a 100\us{} CPU step the proxy alone stayed within \CoPlSerialMax\us{} of its run on core 114 in the same session,
and today's order within \CoPlTodayMax\us{} of its run on core 102 in another session for 16 tokens, while the proxy
alone, on core 114 in both sessions, differed between them by up to \CoPlAnchorMax\us{} (\CoPlSerialLongMax,
\CoPlTodayLongMax{} and \CoPlAnchorLongMax\us{} with a 170\us{} step).
With a 100\us{} step the core accounts for about 1\us{} at most.

\paragraph{Parallel delivery: checks.}
With the checks of the scaling sessions and the attention stand-in, the delivery variants passed \CoCheckDeliv{}
layer results on six GPUs for 4 tokens, the final build \CoCheckFinal{} with claimed delivery for one token, and,
for 16 tokens, \CoCheckSixteen{} with today's order, the proxy alone and claimed delivery with spinning and sleeping
helpers on all ranks (recorded graphs and eager execution, CPU steps of 0 and 50\us).
The stand-in, like the attention block of Qwen3-MoE, keeps every GPU within a layer of rank~0, so these checks do
not reach the cross-layer case of Section~\ref{sec:design}; it can arise only where no collective separates two MoE
layers.
Without the stand-in, where a GPU may still wait for layer $s$ when rank~0's proxy publishes $s+1$, the final build's
claimed delivery, spinning and sleeping, and the proxy alone passed \CoCheckNoAttn{} layer results on four GPUs for
4 and 16 tokens, in recorded graphs and eager execution with CPU steps of 0 and 50\us.
Repeated on a build that counts the GPU waits that find a later layer's completion word, \CoAheadNoAttnSixteen{} of
about \CoAheadWaits{} waits did for 16 tokens and \CoAheadNoAttnFour{} for 4 tokens without the stand-in
(\CoAheadClaimed{} of them with claimed delivery), and none did with it.
These checks therefore put GPUs a layer behind, as the cross-layer case needs; we did not record whether the two
layers' writers differed.
None was wrong and no wait timed out.

\paragraph{Parallel delivery: claiming for one token.}
The first claimed build fenced after each GPU's output and took a locked compare-and-exchange per GPU, which drains
the write-combining buffers like a fence; for one token claimed delivery then saved up to \CoFenceOneLossMax\us{}
per layer less than the proxy alone.
One fence per thread did not remove the loss (up to \CoLockOneLossMax\us{} less, in the session of
Table~\ref{tab:cost}), since the locked claims remained.
The delivery build already kept the helpers out below two tokens but still claimed every GPU with a locked
compare-and-exchange; the final build lets the proxy write there as it does alone, and its one-token result in
Section~\ref{sec:scale} comes from a separate session.

\paragraph{Host writes after 170\us{} steps.}\label{app:anomalies}
Table~\ref{tab:cost} uses a 100\us{} CPU step; its sessions also ran 170\us{} steps, after which the proxy's writes
for 4 tokens on six GPUs were unchanged (\CoSixWrFour\us).
Early reduction with the proxy alone was \CoSixSerialSixteenLongLossMin--\CoSixSerialSixteenLongLossMax\us{} per layer
slower than today's order for 16 tokens on six GPUs and \CoFourSerialSixteenLongLossMin--%
\CoFourSerialSixteenLongLossMax\us{} on four, while one sleeping helper per other GPU saved
\CoSixSleepASixteenLongMin--\CoSixSleepASixteenLongMax{} and \CoFourSleepASixteenLongMin--%
\CoFourSleepASixteenLongMax\us.
Four more repetitions on the final build, \CoRpSixRuns{} runs per GPU count over the two GPU work sizes, repeat the
longer writes, with a larger effect on six GPUs (Table~\ref{tab:anom}).
After 170\us{} steps early reduction with the proxy alone was slower than today's order in every run, by
\CoRpSixSerialLongLossMin--\CoRpSixSerialLongLossMax{} on six GPUs and
\CoRpFourSerialLongLossMin--\CoRpFourSerialLongLossMax\us{} on four, and one sleeping helper per other GPU saved
\CoRpSixSleepALongMin--\CoRpSixSleepALongMax{} and \CoRpFourSleepALongMin--\CoRpFourSleepALongMax\us{} in every run.
With 100\us{} steps the same runs saved \CoRpSixSerialMin--\CoRpSixSerialMax\us{} with the proxy alone and
\CoRpSixSleepAMin--\CoRpSixSleepAMax\us{} with sleeping helpers on six GPUs, as in Table~\ref{tab:cost}.
In these runs the helpers still took the five other GPUs (at least 4.99 per layer), but after the longer steps their
writes took \CoRpSixHelpWrLong{} instead of \CoRpSixHelpWr\us{} from the end of the CPU step and the proxy's own
share \CoRpSixWrSleepLong{} instead of \CoRpSixWrSleep\us: the longer writes reach every writer.
On four GPUs the helpers also took every other GPU, and their writes took \CoRpFourHelpWrLong{} and
\CoRpFourHelpWr\us{} and the proxy's share \CoRpFourWrSleepLong{} and \CoRpFourWrSleep\us.
A stand-in in which the proxy's core also reads one byte of each 4\,KiB page of a 1\,GiB buffer while it waits left
the writes unchanged (\CoStTouchWrSixteenLong{} against \CoStSpinWrSixteenLong\us{} with the plain stand-in, in one
session), so an idle proxy core does not appear to explain them.
At batch size 1 the writes are short; Section~\ref{sec:e2e} gives the end-to-end effect with 16 requests.

\paragraph{Host writes with 16-byte copies.}
Four sessions on four GPUs, two per socket, with the stand-in attention all-reduce and in ABBA order, repeat the
16-token comparison with the 16-byte copies of Section~\ref{sec:micro}; the same configuration differed between the
two sessions of one kernel width by a median of \CoVqRepMed\us{} and at most \CoVqRepMax\us.
Today's order then takes \CoVqVTodaySixteen{} instead of \CoVqETodaySixteen\us{} per layer for 16 tokens with a
100\us{} CPU step, and the proxy alone no longer saves: it is \CoVqVSerialSixteenLossMin--%
\CoVqVSerialSixteenLossMax\us{} slower than today's order, against a saving of
\CoVqESerialSixteenMin--\CoVqESerialSixteenMax\us{} with the element-wise kernels.
One sleeping helper per other GPU still saves \CoVqVSleepASixteenMin--\CoVqVSleepASixteenMax\us{} (spinning,
\CoVqVSpinASixteenMin--\CoVqVSpinASixteenMax), against \CoVqESleepASixteenMin--\CoVqESleepASixteenMax\us{}
element-wise, and \CoVqVSleepASixteenLongMin--\CoVqVSleepASixteenLongMax{} against
\CoVqESleepASixteenLongMin--\CoVqESleepASixteenLongMax\us{} after 170\us{} steps.
For 4 tokens the proxy alone saves \CoVqVSerialFourMin--\CoVqVSerialFourMax\us{} with 16-byte copies and
\CoVqESerialFourMin--\CoVqESerialFourMax\us{} element-wise.

\end{document}